\documentclass[11pt]{article}
\usepackage{amsmath,amssymb,amsthm,bm,mathtools}
\usepackage[margin=1in]{geometry}
\usepackage{natbib}
\usepackage{graphicx,booktabs,array,xcolor}
\usepackage[hidelinks]{hyperref}

\providecommand{\diag}{\operatorname{diag}}
\providecommand{\func}[1]{\operatorname{#1}}

\newtheorem{assumption}{Assumption}
\newtheorem{theorem}{Theorem}
\newtheorem{proposition}{Proposition}
\newtheorem{corollary}{Corollary}
\newtheorem{lemma}{Lemma}
\newtheorem{remark}{Remark}
\newcommand{\E}{\mathbb E}
\newcommand{\Var}{\mathop{\rm Var}}
\newcommand{\Cov}{\mathop{\rm Cov}}
\newcommand{\N}{\mathcal N}
\newcommand{\R}{\mathbb R}
\newcommand{\KL}{\mathop{\rm KL}}
\title{Autoregressive proposals based upon Laplace approximations}
\author{Michael K. Pitt\\King's College London}
\date{December 2026}
\begin{document}
\maketitle

\begin{abstract}
An independent Metropolis--Hastings sampler based on a Laplace approximation
can mix poorly as the number of parameters grows. We study a Gaussian
autoregressive proposal that moves all parameters together and requires no
further likelihood gradients once the approximation has been fitted.
A key focus is the design and tuning of parameter proposals for particle
Metropolis--Hastings (PMH).
Under conditions allowing the dimension to grow as the square root of the
sample size, we derive a Gaussian approximation to the log Metropolis ratio.
A jump-chain representation gives an upper bound on integrated autocorrelation
time (IACT) for summaries of a fixed parameter block. Minimising this bound
selects the proposal persistence. Occasional independent proposals with
heavier tails safeguard the chain. Under explicit tail conditions we show
that the IACT approximation for this chain is uniform in the proposal
persistence. For PMH, we use a Gaussian model for the log-likelihood error
and account for the cost of likelihood estimation to choose the persistence
and particle count jointly.
Logistic and Poisson regressions
illustrate the acceptance and mixing predictions. The particle applications
include a dynamic logistic model and a factor stochastic volatility model
with 199 parameters fitted to daily stock returns.
\end{abstract}
\section{Introduction}

\label{sec:introduction}

This paper examines the use of Laplace proposals, with a heavier-tailed
safeguard, when the number of parameters $d$ and the number of observations $%
n$ are large.\footnote{\label{fn:conference-feedback}Michael Pitt would like
to thank the organisers and participants of the CFE--CMStatistics
conference, Birkbeck College, London, December 2025, and the COST meeting, 
Athens, October 2025, for their feedback on an earlier version of this work.
The author acknowledges the assistance of ChatGPT and Codex with proofs,
programming and manuscript preparation.}
In particular, we consider $d=O(n^\alpha)$ with $0<\alpha\leq1/2$, under the
regularity and scaling conditions stated below. Whilst independent
Metropolis--Hastings (IMH) based upon a Laplace proposal can work very well
when $d$ is fixed and small relative to $n$, we demonstrate that it can
perform poorly as $d$ rises. We use a Crank--Nicolson AR(1) proposal whose
invariant distribution is the Gaussian Laplace approximation. We call this
the AR--Laplace proposal and study how to choose its persistence $\rho$. Once the reference has been constructed, the parameter proposal
requires no new gradient evaluations during Markov chain Monte Carlo (MCMC).
This is particularly advantageous when likelihood gradients are expensive to
compute or unavailable in closed form. The one-off construction of the
Gaussian reference remains part of the computational cost.

Gaussian-reference-preserving Crank--Nicolson proposals are well
established; see \citet{cotteretal2013}. Our focus is their tuning when the
reference discrepancy remains appreciable in growing dimension, and the tail
control needed to justify an integrated autocorrelation time (IACT)
criterion.

To guide the choice of $\rho$, we develop a bound on IACT. The analysis
focuses on $Z$, the difference between the log normalised posterior and the
log Gaussian reference density, evaluated at the parameter $\theta$. Section~%
\ref{sec:normalised-independent-error} derives its limiting distributions
under the reference and under the posterior, and the independent-proposal
log acceptance ratio $W=Z^{\prime }-Z$. A synthetic logistic example
illustrates these approximations. Further results for logistic and Poisson
regression, with full simulation details, are in Appendix~\ref%
{app:v18-synthetic-glms}.

Section~\ref{sec:v10-rho-log-error} introduces the correlated proposal, $%
\rho>0$. Because it is reversible with respect to the Gaussian reference, $W$
is again the log Metropolis ratio. We derive its marginal law and, under
additional regularity, its conditional law given the current error $Z$.
Increasing $\rho$ reduces the scale of the proposed log-error change, but
also reduces movement in the parameter vector. The proposed log-error
persistence need not equal $\rho$; its relationship to $\rho$ is part of the
analysis. Histograms of $W$ and acceptance probabilities over a grid of $\rho
$ illustrate the theoretical predictions for logistic regression.

The main results for selecting $\rho$ are in Section~\ref{sec:v12-jump-iact}%
. We consider a fixed-dimensional subset of parameters and give conditions
under which its Gaussian proposal innovations become independent of those
driving the log error. A jump-chain representation then gives upper bounds
on IACT as a function of $\rho$. We add occasional independent Metropolis
refreshes from a reference with heavier tails and establish conditions under
which the bounds transfer to the safeguarded chain. The resulting criterion
optimises an IACT bound, not the exact IACT of every posterior summary. The
known-likelihood logistic and Poisson examples use dimensions proportional
to $\sqrt n$; at $n=16{,}000$ their dimensions are 320 and 540,
respectively. Appendix~\ref{app:v18-synthetic-glms} compares their
acceptance probabilities and recorded IACTs over a grid of $\rho$ with the
Gaussian predictions.

For particle Metropolis--Hastings (PMH), \citet{schmonetal2021} let the
sample size $n$ increase at fixed parameter dimension $d$. Their limiting
chain has a Gaussian parameter target and homogeneous Gaussian
log-likelihood noise. They use this limit to tune the random-walk
Metropolis (RWM) scale $\ell$ and estimator precision jointly, and choose
the number $N$ of Monte Carlo draws to attain that precision. Their
implementation requires a preliminary estimate $\widehat\Sigma$ of the
posterior covariance to precondition the random walk.
\citet{sherlocketal2015} analyse pseudo-marginal RWM as $d$ grows. Their
product-target diffusion limit, for targets with independent and
identically distributed components, gives a coordinate decorrelation
time scale of order $d$. After fitting the proposal or preconditioner,
the PMH implementations of IMH, RWM and our Gaussian AR(1) proposal each
compute a fresh likelihood estimate at the proposed parameter and reuse
the estimate at the current state. The parameter moves require no
marginal-score evaluation during sampling.
\citet{nemethetal2016} use estimated marginal scores to construct particle
Langevin proposals. Accurate scores can substantially reduce IACT by
adapting proposals to local posterior geometry. The cost of estimating
the score can, however, be substantial.

Section~\ref{sec:v13-pmh} uses an IACT bound to tune the AR(1) persistence
$\rho$ and the log-likelihood estimator variance $\sigma_P^2$ jointly.
With cost proportional to $N$ and the leading-order relation
$\sigma_P^2\simeq\gamma^2/N$, the criterion bounds cost per effective draw
in the Gaussian experiment up to a common factor. The analysis allows
dimension to grow with sample size and accounts for a posterior-to-reference
discrepancy that can remain appreciable. For fixed tuning,
Proposition~\ref{prop:v21-pmh-safe-transfer} gives a finite limiting IACT
for fixed-block summaries of the safeguarded chain under the stated block
and tail conditions, convergence of the error parameters and
parameter-independent Gaussian log-likelihood noise.

Two non-Gaussian state-space examples illustrate this extension: a synthetic
dynamic-logistic model with $n=4{,}000$ and $d=160$ (Appendix~\ref%
{app:g3-dynamic-logistic}), and a factor stochastic-volatility model fitted
to $n=4{,}000$ daily observations on 49 S\&P 500 stocks, with $d=199$
(Appendix~\ref{app:g4-factor-sv}). We compare observed acceptance rates and IACTs
with the predictions and bounds of Section~\ref{sec:v13-pmh}. The dynamic-logistic
example also gives tuning and cost profiles.

\section{Normalised log errors and the independent Gaussian proposal}

\label{sec:normalised-independent-error}

We first study independence proposals. The resulting laws of the posterior
log error and the log acceptance ratio provide the starting point for
correlated proposals in Section~\ref{sec:v10-rho-log-error}. Related
Gaussian log-error experiments arise in pseudo-marginal methods %
\citep{pittetal2012,doucetetal2015}; here the error is the deterministic log
target-to-reference density ratio.

\subsection{The Gaussian reference and its log error}

Let $\pi _{n}(\theta )\propto e^{\ell _{n}(\theta )}$ be a proper target
density on $\mathbb{R}^{d_{n}}$, where $n$ is the number of observations and 
$d_{n}$ the parameter dimension. Write $\widehat{\theta }_{n}$ for its mode
and define the Gaussian Laplace proposal by 
\begin{equation*}
H_{n}=-\nabla ^{2}\ell _{n}(\widehat{\theta }_{n})\succ 0,\qquad q_{n}=%
\mathcal{N}(\widehat{\theta }_{n},H_{n}^{-1}).
\end{equation*}%
Here $\ell _{n}$ is the unnormalised log target density. Write $\widetilde\pi_n(\theta)=e^{\ell_n(\theta)}$ for the unnormalised target density. Assume that the
target and proposal have the same null sets, and put 
\begin{equation}
z_{n}(\theta )=\log \frac{\pi _{n}(\theta )}{q_{n}(\theta )}.
\label{eq:v8-z-def}
\end{equation}%
At stationarity for an independence proposal, 
\begin{equation}
\Theta _{n}\sim \pi _{n},\qquad \Theta _{n}^{\prime }\sim q_{n},\qquad
\Theta _{n}\ \hbox{independent of}\ \Theta _{n}^{\prime },
\label{eq:v8-stationary-pair}
\end{equation}%
and 
\begin{equation}
Z_{n}=z_{n}(\Theta _{n}),\qquad Z_{n}^{\prime }=z_{n}(\Theta _{n}^{\prime
}),\qquad W_{n}=Z_{n}^{\prime }-Z_{n}.  \label{eq:v8-Z-Zprime-W}
\end{equation}%
Thus $Z_{n}$ is the current posterior log error, $Z_{n}^{\prime }$ the
proposed reference log error, and the proposal is accepted with probability $%
1\wedge e^{W_{n}}$. Assuming $\mathbb{E}_{q_{n}}|z_{n}|<\infty $, define its
reference mean $m_{n}$ and standard deviation $\sigma _{n}$ by 
\begin{align}
m_{n}& =\mathbb{E}_{q_{n}}[z_{n}],  \label{eq:v11-m} \\
\sigma _{n}^{2}& =\mathop{\rm Var}_{q_{n}}(z_{n})=\mathop{\rm Var}%
(Z_{n}^{\prime }),  \label{eq:v8-m-sigma}
\end{align}%
when the variance is finite. Exact normalisation gives $\mathbb{E}%
_{q_{n}}[e^{z_{n}}]=\mathbb{E}_{\pi _{n}}[e^{-z_{n}}]=1$.

Let $G_{n}\sim \mathcal{N}(0,I_{d_{n}})$, where $I_{d_{n}}$ is the identity
matrix. The whitened parameter coordinates are
$g=H_n^{1/2}(\theta-\widehat\theta_n)$, with inverse
$\theta=\widehat\theta_n+H_n^{-1/2}g$. Thus
$\widehat\theta_n+H_n^{-1/2}G_n\sim q_n$.

Define $S_{n}=z_{n}(\widehat{\theta }_{n}+H_{n}^{-1/2}G_{n})-m_{n}$. The
leading Taylor contribution is cubic: for $u,v,w\in \mathbb{R}^{d_{n}}$,
define 
\begin{align}
T_{n}(G_{n})& =\tfrac{1}{6}\kappa _{n}[G_{n},G_{n},G_{n}],
\label{eq:v8-cubic} \\
\kappa _{n}[u,v,w]& =\nabla ^{3}\ell _{n}(\widehat{\theta }%
_{n})[H_{n}^{-1/2}u,H_{n}^{-1/2}v,H_{n}^{-1/2}w].  \label{eq:v8-kappa}
\end{align}%
Writing $(\kappa _{n})_{ijk}$ for the tensor components, put $%
(D_{n})_{k}=\sum_{j}(\kappa _{n})_{jjk}$, 
\begin{equation}
v_{n}^{2}:=\mathop{\rm Var}\{T_{n}(G_{n})\}=\tfrac{1}{4}\Vert D_{n}\Vert
^{2}+\tfrac{1}{6}\Vert \kappa _{n}\Vert _{F}^{2}.
\label{eq:v8-cubic-variance}
\end{equation}%
All indices run from $1$ to $d_{n}$; $\Vert \cdot \Vert $ and $\Vert \cdot
\Vert _{F}$ are the Euclidean and Frobenius norms. For functions of $G_{n}$,
expectations are under its standard Gaussian law and $\Vert X\Vert _{2}=(%
\mathbb{E}X^{2})^{1/2}$. Define the positive semidefinite matrix 
\begin{equation}
(M_{n})_{ab}=\sum_{j,k}(\kappa _{n})_{ajk}(\kappa _{n})_{bjk},
\label{eq:v14-cubic-matrix}
\end{equation}%
and write $\lambda _{\max }(M_{n})$ for its largest eigenvalue. The
following central limit theorem (CLT) gives the reference log-error law.

\begin{theorem}[Centred Gaussian-reference limit]
\label{thm:v8-reference-clt} Suppose $\ell_n$ is three times differentiable
at its mode, $v_n>0$ eventually, and 
\begin{align}
\lambda_{\max}(M_n)/v_n^2&\longrightarrow0,  \label{eq:v8-no-dominance} \\
\|S_n-T_n(G_n)\|_2&=o(v_n).  \label{eq:v8-centred-remainder}
\end{align}
Then $\sigma_n>0$ eventually and 
\begin{equation}
\sigma_n/v_n\longrightarrow1,\qquad (Z_n^{\prime
}-m_n)/\sigma_n\Longrightarrow\mathcal{N}(0,1).
\label{eq:v8-Zprime-centred-clt}
\end{equation}
\end{theorem}

The proof, normalising-constant calculation and metric conventions are in
Appendix~\ref{app:v9-proof-reference-clt}.

The first condition prevents a single direction in the whitened coordinates
from making a dominant non-Gaussian contribution to the cubic term $T_{n}$.
The second ensures that the centred contribution from terms in $%
S_{n}=z_{n}-m_{n}$ (under $q_{n}$) beyond third order is negligible compared
with $T_{n}$. Thus $T_{n}$ captures the leading fluctuations of the log
error and provides the starting point for the approximations developed
throughout the paper.

For Gaussian-prior logistic and Poisson regression, let $x_{i}\in \mathbb{R}%
^{d_{n}}$ be the covariate vector for observation $i$. The balanced-leverage
condition $\max_{i}\Vert H_{n}^{-1/2}x_{i}\Vert ^{2}=O(d_{n}/n)$ and
nondegenerate cubic scale $v_{n}^{2}\asymp d_{n}^{2}/n$ verify the theorem
when $d_{n}\rightarrow \infty $ and $d_{n}/n\rightarrow 0$ (Appendix~\ref%
{app:v8-glm-verification}). Under this scaling, $\sigma _{n}^{2}\asymp
d_{n}^{2}/n$ is bounded when 
\begin{equation}
d_{n}=O(n^{\alpha }),\qquad 0<\alpha \leq \tfrac{1}{2}.
\label{eq:v8-dimension-range}
\end{equation}%
More general dimension bounds are given in Appendix~\ref%
{app:v14-dimension-proofs}.

\subsection{Posterior and conditional log-error laws}

Define the standardised log error and the target-to-reference density ratio
by 
\begin{equation}
Y_{n}(\theta )=\frac{z_{n}(\theta )-m_{n}}{\sigma _{n}},\qquad L_{n}(\theta
)=e^{z_{n}(\theta )}.  \label{eq:v8-Y-L}
\end{equation}%
We assume stationary-scale overlap: $\{L_{n}\}$ is uniformly integrable
under $q_{n}$, that is, 
\begin{equation*}
\lim_{C\rightarrow \infty }\sup_{n}\mathbb{E}_{q_{n}}\{L_{n};L_{n}>C\}=0.
\end{equation*}%
This prevents posterior mass from escaping into tails missed by the
reference Gaussian limit. Appendices~\ref{app:v9-proof-overlap} and~\ref%
{app:v8-glm-verification} give equivalent formulations and sufficient conditions for overlap.

\begin{theorem}[Independent-proposal Gaussian experiment]
\label{thm:v8-independent-experiment} Suppose $\sigma _{n}\rightarrow \sigma
\in (0,\infty )$, the centred reference limit $(z_{n}-m_{n})/\sigma
_{n}\Longrightarrow \mathcal{N}(0,1)$ holds under $q_{n}$, and
stationary-scale overlap holds. Then $m_{n}+\sigma _{n}^{2}/2\rightarrow 0$
and 
\begin{align}
Z_{n}^{\prime }& \ \dot{\sim}\ \mathcal{N}(-\sigma _{n}^{2}/2,\sigma
_{n}^{2}),\quad Z_{n}\ \dot{\sim}\ \mathcal{N}(+\sigma _{n}^{2}/2,\sigma
_{n}^{2}),  \label{eq:v8-relative-qpi-moving} \\
W_{n}& \ \dot{\sim}\ \mathcal{N}(-\sigma _{n}^{2},2\sigma _{n}^{2}).
\label{eq:v8-W-moving}
\end{align}%
Moreover, independence gives the conditional law 
\begin{equation}
W_{n}\mid Z_{n}=z\ \dot{\sim}\ \mathcal{N}(-z-\sigma _{n}^{2}/2,\sigma
_{n}^{2}).  \label{eq:v21-independent-conditional-W}
\end{equation}%
Here $\dot{\sim}$ means convergence after the displayed centring and
scaling. The standardised conditional law is the same for every $z$.
\end{theorem}

\begin{proof}
Proposition~\ref{prop:independent-bounded-scale} gives
$m_n+\sigma_n^2/2\to0$ and the jointly standardised limits centred at
$m_n$ and $m_n+\sigma_n^2$. Since $\sigma_n\to\sigma>0$,
$(m_n+\sigma_n^2/2)/\sigma_n\to0$, giving the displayed limits.
Independence gives
$\mathcal L(W_n+z\mid Z_n=z)=\mathcal L(Z_n')$,
which proves the conditional assertion.
\end{proof}

This is closely related to the Gaussian log-noise formulations used to study
the efficiency and scaling of pseudo-marginal Metropolis--Hastings %
\citep{pittetal2012,doucetetal2015,sherlocketal2015}. Those papers concern
unbiased likelihood estimators within Metropolis--Hastings. The conditional
and marginal acceptance formulas and the IMH integrated autocorrelation time
(IACT) benchmark below have the same Gaussian structure.

The proof uses exponential tilting and overlap to retain total probability
(Appendix~\ref{app:v9-proof-independent-experiment}). When $\sigma_n\to0$,
the general formulation retains the Gaussian centres $m_n$ and $%
m_n+\sigma_n^2$ for $Z_n^{\prime }$ and $Z_n$, and $m_n-z$ for $W_n\mid
Z_n=z $; the marginal approximation for $W_n$ is unchanged. Proposition~\ref%
{prop:independent-bounded-scale} gives this bounded-scale extension.
Relative location calibration is discussed in Appendix~\ref%
{app:v14-calibration}.

\subsection{Acceptance and the Gaussian IMH benchmark}

Write $\Phi$ and $\varphi$ for the standard normal distribution function and
density. In the Gaussian IMH experiment $W\mid Z=z\sim\mathcal{N}%
(-z-\sigma^2/2,\sigma^2)$, the conditional acceptance probability given $Z=z$
is the established formula of \citet[Lemma~3(i)]{pittetal2012} and %
\citet[Corollary~3]{doucetetal2015}: 
\begin{equation}
a_{\sigma }(z)=\Phi \!\left( -\frac{z+\sigma ^{2}/2}{\sigma }\right)
+e^{-z}\Phi \!\left( \frac{z-\sigma ^{2}/2}{\sigma }\right) .
\label{eq:v21-independent-conditional-acceptance}
\end{equation}

\begin{corollary}[Conditional and marginal acceptance]
\label{cor:v21-independent-acceptance} Under Theorem~\ref%
{thm:v8-independent-experiment}, or more generally the bounded-scale
hypotheses of Proposition~\ref{prop:independent-bounded-scale}, let $A$
denote acceptance, and define $a_{n}(z)=\mathbb{E}_{q_{n}}\{1\wedge
e^{Z_{n}^{\prime }-z}\}$ and $p_{A,n}=\Pr (A)$. Then 
\begin{equation}
\sup_{z\in \mathbb{R}}|a_{n}(z)-a_{\sigma _{n}}(z)|\longrightarrow 0,
\label{eq:v21-independent-acceptance-uniform}
\end{equation}%
and 
\begin{equation}
p_{A,n}-2\Phi (-\sigma _{n}/\sqrt{2})\longrightarrow 0.
\label{eq:v8-acceptance-moving}
\end{equation}
\end{corollary}

A short argument transferring these formulas to the present setting is in
Appendix~\ref{app:v9-proof-independent-experiment}.

The marginal Gaussian acceptance formula is given in %
\citet[Lemma~3(ii)]{pittetal2012} and \citet[Corollary~3]{doucetetal2015}.

The same conditional acceptance gives an IMH IACT benchmark. In the product
Gaussian experiment of Section~\ref{sec:v12-jump-iact}, the parameter block
is independent of $Z\sim \mathcal{N}(\sigma ^{2}/2,\sigma ^{2})$. For any
nonconstant square-integrable centred summary of that block, 
\begin{equation}
\func{IACT}_{\mathrm{IMH}}(\sigma )=2\int_{\mathbb{R}}\frac{\varphi (u)}{%
a_{\sigma }(\sigma ^{2}/2+\sigma u)}\,du-1,
\label{eq:v21-independent-iact-benchmark}
\end{equation}%
where $\varphi $ is a standard univariate Gaussian density.
Equation~\eqref{eq:v21-independent-iact-benchmark} is exact in this Gaussian
experiment. Its rapid growth
motivates the correlated proposals below. Transferring IACT to the original
chain additionally requires the block and tail conditions of Section~\ref%
{sec:v12-jump-iact}. We note that

\begin{equation*}
a_{\sigma }(\sigma ^{2}/2+\sigma u)=\Phi \!\{-(u+\sigma )\}+\exp (-\sigma
^{2}/2-\sigma u)\Phi \!\left( u\right) .
\end{equation*}%
The $\func{IACT}_{\mathrm{IMH}}(\sigma )$ calculation is shown in Table 1 in
the right column for varying $\sigma $. As $\sigma $ becomes large this is
well approximated by $2e^{\sigma ^{2}}-1$, as in \cite{pittetal2012}. Recall
that typically $\sigma ^{2}=O(d_{n}^{2}/n)$ where we are assuming $d_{n}$ is 
$O(n^{\alpha })$ and $\alpha \leq 1/2$. The performance of this IMH\ is
quite different from, for example a RWM\ for which the IACT is typically
rising at $O(d_{n})$. The computational burden, once a suitable pre-conditioning
has been done, prior to MCMC, is light. It is pretty apparent from the table
that values of $\sigma >2.5$ leads to very large IACTs, which is what
motivates the approach of Section 3 and 4.

It is interesting to note that under the distributions for $Z_{n}^{\prime }$
and $Z_{n}$, from $q_{n}$ and $\pi _{n}$ respectively, the Kullback--Leibler
(KL) divergence is given, in the limiting Gaussian experiment, by 
\begin{equation}
KL(q_{n}||\pi _{n})=\mathbb{E}_{q_{n}}[\log q_{n}/\pi _{n}]=-\mathbb{E}%
_{q_{n}}\mathbb{[}Z_{n}^{\prime }]\simeq \sigma _{n}^{2}/2,
\label{KL_qandpi}
\end{equation}%
Thus, in the limiting Gaussian case, $\sigma _{n}^{2}$ is a measure of
discrepancy between the posterior and the Laplace approximation. 
\begin{figure}[tbh]
\centering
\includegraphics[width=.613%
\textwidth]{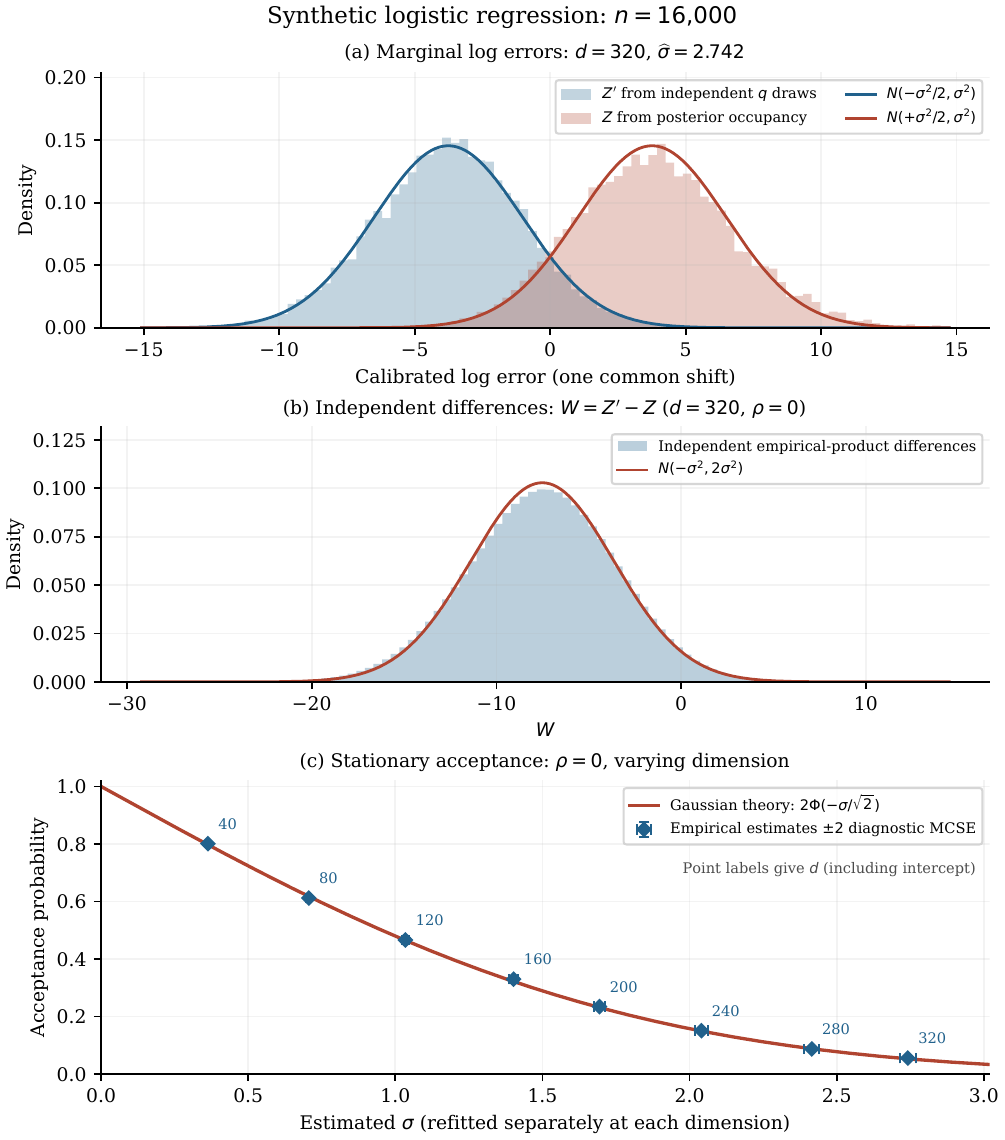}
\caption{Synthetic logistic regression ($n=16{,}000$). Independent proposal (%
$\protect\rho =0$). Top and middle: $d_{n}=320$. Top: log errors $Z^{\prime
} $ from 20,000 independent reference $q(\cdot )$ draws and $Z$ from 100,000
retained posterior draws. Middle: independent differences $W=Z^{\prime }-Z$,
with the Gaussian approximation. Bottom: acceptance proportion and
theoretical probability of acceptance against $\protect\sigma $. Varying $%
d_{n}$ gives different $\protect\sigma $ values while $n$ remains fixed.}
\label{fig:v17-logistic-independent}
\end{figure}

\paragraph{Logistic illustration.}

Figure~\ref{fig:v17-logistic-independent} compares the Gaussian experiment
with synthetic logistic regression for $n=16{,}000$. The covariates and
parameters are generated as described in Appendix~\ref%
{app:v18-synthetic-glms} so that the probability of success is approximately 
$12\%$. The two distribution panels (top of figure) show the case where $%
d_{n}=320$ example, for which $\widehat{\sigma }=2.742$ (under $q$) and
estimated independent-proposal acceptance is $0.0551$, compared with the
value predicted from theory of $0.0525$. There are two technical aspects to
note. Firstly, we actually calculate $\widetilde{Z}^{\prime }=c+Z^{\prime }$
and $\widetilde{Z}=c+Z$, where $c$ is an unknown constant as we do not know
the normalising term for $\pi (\theta )$. So this offset is estimated as $%
\widehat{c}=m_{q}+\widehat{\sigma }^{2}/2$, where $m_{q}$ is the average of
the $\widetilde{Z}^{\prime }$ draws. This common shift $\widehat{c}$ is
subtracted to produce both histograms for the top panel of Figure~\ref%
{fig:v17-logistic-independent}. For the middle panel $W=\widetilde{Z}%
^{\prime }-\widetilde{Z}=Z^{\prime }-Z$ and so the offset is not necessary.
The top and middle panels use $20,000$ independent reference draws (from $q$%
) and $100,000$ retained posterior states to show the marginal log-error
histograms and independent differences $W=\widetilde{Z}^{\prime }-\widetilde{%
Z}$, with Gaussian comparators.

The retained posterior values $\widetilde{Z}$ are calculated using a more
efficient MCMC sampler by choosing $\rho =0.75$ (see Sections 3 and 4). The
acceptance probabilities (bottom panel) are calculated by reusing the 20,000
reference draws across the retained posterior states. This is described in
detail in Appendix~\ref{app:v18-synthetic-glms} along with similar results
for a Poisson example. The acceptance rates are shown in the bottom panel of
Figure~\ref{fig:v17-logistic-independent} for 8 dimensions, $%
d_{n}=40,80,120,160,200,240,280$ and $320$, with the Gaussian reference ($q$%
) refitted and $\sigma _{n}$ estimated separately at each dimension. All
eight filled markers are empirical stationary acceptance estimates for the
IMH scheme, labelled by dimension and compared with $2\Phi (-\sigma /\sqrt{2}%
)$. Horizontal and vertical bars are $\pm 2$ diagnostic Monte Carlo standard
errors. The theoretical and emprical acceptance curves against $\sigma _{n}$
are virtually indistinguishable.

\section{Autoregressive Gaussian proposals and the conditional log-ratio
experiment}

\label{sec:v10-rho-log-error}

It is clear that the Laplace IMH proposal of Section 2 can be very costly in
terms of IACT as $\sigma _{n}$ becomes even moderately large. Under the
limiting results of Section 2, $\sigma _{n}^{2}$ relates very closely to the
Kullback--Leibler (KL) divergence between the proposal $q_{n}$ and the
target $\pi _{n}$. Gaussian autoregressive proposals correlate the current
and proposed log errors, as in the correlated pseudomarginal construction of %
\citet{deligiannidisetal2018}. In this Section and in Section 4, we consider
the introduction of a very simple scalar correlation term $\rho \in \lbrack
0,1)$. This allows the proposed $\theta ^{\prime }$ to be correlated with
the current $\theta $ and so in turn reduces the variability of the
difference term $W=Z^{\prime }-Z$. In Section 4 we consider the choice of $%
\rho $ given $\sigma _{n}^{2}=\mathop{\rm Var}_{q}(Z)$. The method to do
this is to obtain an upper bound on the IACT associated with a fixed subset,
satisfying the conditions in Section 4, of the parameters. This upper bound
is then minimised with respect to $\rho $. In the limiting Gaussian
experiment, the proposal for this subset and the log-error proposal $%
Z^{\prime }$ are independent conditional on the current state. In order to
obtain this bound, we require the results which are set out in this Section.

Firstly, the joint distribution of normalised versions of the pair $%
Z^{\prime },Z$ (where $Z$ comes from $\pi $) are considered. The joint
Gaussian law is established in Theorem \ref%
{thm:v10-rho-stationary-experiment}. The marginal distribution of $W$, which
also drives the average acceptance probability is also provided. The
limiting conditional distribution for $W$ given $Z$ (where $Z$ comes from $%
\pi $) is derived in Theorem \ref{thm:v15-scalar-conditional} in
Appendix~\ref{app:v15-sobolev-conditional-proof}. The limiting
forms of the marginal and conditional acceptance probability are provided in
Corollary \ref{cor:v10-rho-acceptance}. The marginal log-error and
acceptance approximations for synthetic logistic regression are considered
at the end of this Section. The marginal acceptance probabilities, for
differing $\rho $, are compared with the theory, with very close
correspdonce apparent from Figure \ref{fig:v18-logistic-correlated}. More
detail on the MCMC\ results for the logistic and Poisson models, with a
large number of covariates, is provided in Appendix \ref%
{app:v18-synthetic-glms}.

The results again rely heavily on the third order term $T_{n}$ driving the
variability of $Z$ in the limiting case. So this third order term dominates.
In the Gaussian approximation, the correlation between the $Z^{\prime },Z$ (effectively $T_{n}^{\prime }$
and $T_{n}$) is not quite $\rho $ but is shown to be given by 
\begin{equation*}
\beta _{n}(\rho )=\omega _{n}\rho +(1-\omega _{n})\rho ^{3},
\end{equation*}
where $\omega_n$ is the fraction of the cubic variance contributed by its
linear Hermite component.
Appendix \ref{app:v8-glm-verification} gives sufficient design conditions
for trace dominance, where $\omega _{n}$ $\rightarrow 1$, in GLMs. This
condition of trace dominance (in the third order term) is addressed in
Corollary \ref{cor:v10-trace-conditional} and also discussed in Section 4 as
it is relevant for the selection or tuning of $\rho $.

\subsection{The reversible proposal pair}

In whitened coordinates, write $\theta =\widehat{\theta }_{n}+H_{n}^{-1/2}g$%
. Given $g$, draw $\varepsilon \sim \mathcal{N}(0,I_{d_{n}})$ independently
and set 
\begin{equation}
g^{\prime }=\rho g+\sqrt{1-\rho ^{2}}\,\varepsilon ,\qquad \theta ^{\prime }=%
\widehat{\theta }_{n}+H_{n}^{-1/2}g^{\prime }.  \label{eq:v10-rho-proposal}
\end{equation}%
The proposal kernel $K_{n,\rho }$ is reversible with respect to $q_{n}$. For
the stationary target--proposal pair 
\begin{equation}
\theta \sim \pi _{n},\qquad \theta ^{\prime }\mid \theta \sim K_{n,\rho
}(\theta ,\cdot ),  \label{eq:v10-target-proposal-pair}
\end{equation}%
put 
\begin{equation}
Z_{n}=z_{n}(\theta ),\qquad Z_{n}^{\prime }=z_{n}(\theta ^{\prime }),\qquad
W_{n}=Z_{n}^{\prime }-Z_{n}.  \label{eq:v10-rho-Z-W}
\end{equation}%
Reversibility makes $W_{n}$ exactly the log Metropolis--Hastings ratio. When 
$\rho >0$, the proposed state in \eqref{eq:v10-target-proposal-pair} does
not have marginal law $q_{n}$. The exact identity $\mathbb{E}_{\pi
_{n},K_{n,\rho }}[e^{W_{n}}]=1$ still holds. The fluctuation, divergence and
acceptance identities, with their short reversible-pair proof, are collected
in Lemma~\ref{lem:v24-reversible-pair} in Appendix~\ref{app:v24-common-tools}%
.

\subsection{The joint and marginal Gaussian experiment}

Recall the standardisation of the error $Y_{n}(\theta )=\{z_{n}(\theta
)-m_{n}\}/\sigma _{n}$, as in (\ref{eq:v8-Y-L}), where $m_{n}$ and $\sigma
_{n}$ are the mean and standard deviation of $z_{n}$ under $q_{n}$. For the
reference pair, take $\widetilde{\theta }\sim q_{n}$ and $\widetilde{\theta }%
^{\prime }\mid \widetilde{\theta }\sim K_{n,\rho }(\widetilde{\theta },\cdot
)$, and write 
\begin{equation}
\mathcal{Y}_{n}=Y_{n}(\widetilde{\theta }),\qquad \mathcal{Y}_{n}^{\prime
}=Y_{n}(\widetilde{\theta }^{\prime }),\qquad \Sigma (b)=%
\begin{pmatrix}
1 & b \\ 
b & 1%
\end{pmatrix}%
.  \label{eq:v10-reference-pair}
\end{equation}%
The cubic polynomial in Section~\ref{sec:normalised-independent-error}
decomposes as $T_{n}=C_{1n}+C_{3n}$, where $C_{1n}(g)=D_{n}^{\top }g/2$ is
linear and $C_{3n}$ is its orthogonal third-order Hermite component. Their
variances are 
\begin{equation}
V_{1n}=\tfrac{1}{4}\Vert D_{n}\Vert ^{2},\qquad V_{3n}=\tfrac{1}{6}\Vert
\kappa _{n}\Vert _{F}^{2},\qquad v_{n}^{2}=V_{1n}+V_{3n}.
\label{eq:v10-chaos-variances}
\end{equation}%
Define 
\begin{equation}
\beta _{n}(\rho )=\frac{\rho V_{1n}+\rho ^{3}V_{3n}}{v_{n}^{2}}.
\label{eq:v10-beta-rho}
\end{equation}

\begin{proposition}[Reference-pair persistence]
\label{prop:v10-reference-persistence} Under Theorem~\ref%
{thm:v8-reference-clt}, for every fixed $\rho<1$, 
\begin{equation}
d_{\mathrm{BL}}\!\left[ \mathcal{L}_{q_nK_{n,\rho}}(\mathcal{Y}_n,\mathcal{Y}%
^{\prime}_n), \mathcal{N}_2\{0,\Sigma(\beta_n(\rho))\}\right]%
\longrightarrow0.  \label{eq:v10-reference-pair-clt}
\end{equation}
If $V_{1n}/v_n^2\to\omega\in[0,1]$, then 
\begin{equation}
\beta_n(\rho)\longrightarrow \beta(\rho)=\omega\rho+(1-\omega)\rho^3.
\label{eq:v10-beta-limit}
\end{equation}
\end{proposition}

\begin{proof}
Under the reference pair, orthogonality of the Hermite components gives
covariance $\rho V_{1n}+\rho^3V_{3n}$ for the two cubic terms, so their
standardised correlation is $\beta_n(\rho)$. Lemma~\ref{lem:v24-finite-chaos}
in Appendix~\ref{app:v24-common-tools}, applied to the two Gaussian
embeddings, gives their joint Gaussian limit. Since both reference
endpoints have law $q_n$, the $L^2$ remainder bound and
$\sigma_n/v_n\to1$ transfer this limit to
$(\mathcal Y_n,\mathcal Y_n')$. The final assertion follows from
$V_{1n}/v_n^2\to\omega$.
\end{proof}

Thus Section~2 already supplies the joint reference CLT. For fixed $0<\rho
<1 $, $\beta _{n}(\rho )\rightarrow \rho $ if and only if $%
V_{3n}/v_{n}^{2}\rightarrow 0$.

\begin{theorem}[Stationary Gaussian experiment]
\label{thm:v10-rho-stationary-experiment} Assume Proposition~\ref%
{prop:v10-reference-persistence}, $0<\sigma_n\leq M$, and the same
stationary-scale overlap as in Section~2: 
\begin{equation}
\{L_n=e^{z_n}:n\geq1\}\quad\hbox{is uniformly integrable under }q_n.
\label{eq:v10-rho-overlap}
\end{equation}
For the stationary pair, define 
\begin{equation}
U_n=\frac{Z_n-m_n-\sigma_n^2}{\sigma_n},\qquad Q^{\prime}_n =\frac{%
Z^{\prime}_n-m_n-\beta_n(\rho)\sigma_n^2}{\sigma_n}.
\label{eq:v10-rho-U-Qprime}
\end{equation}
Then 
\begin{equation}
d_{\mathrm{BL}}\!\left[ \mathcal{L}_{\pi_nK_{n,\rho}}(U_n,Q^{\prime}_n), 
\mathcal{N}_2\{0,\Sigma(\beta_n(\rho))\}\right]\longrightarrow0.
\label{eq:v10-target-pair-clt}
\end{equation}
In particular, 
\begin{equation}
\frac{W_n+(1-\beta_n(\rho))\sigma_n^2} {\sigma_n\sqrt{2(1-\beta_n(\rho))}}
\Longrightarrow\mathcal{N}(0,1).  \label{eq:v10-rho-W-clt}
\end{equation}
\end{theorem}

\begin{proof}
The stationary pair is obtained by weighting the reference pair by
\[
 L_n(\theta)=e^{z_n(\theta)}
          =\exp\{m_n+\sigma_nY_n(\theta)\}.
\]
Proposition~\ref{prop:v10-reference-persistence} and
Lemma~\ref{lem:v24-gaussian-tilt} in Appendix~\ref{app:v24-common-tools},
with tilt $(\sigma_n,0)^T$, give the Gaussian centre
$(\sigma_n,\beta_n(\rho)\sigma_n)$ and unchanged covariance. This proves
the joint limit for $(U_n,Q_n')$. Finally,
\[
 \frac{W_n+(1-\beta_n(\rho))\sigma_n^2}
      {\sigma_n\sqrt{2(1-\beta_n(\rho))}}
 =\frac{Q_n'-U_n}{\sqrt{2(1-\beta_n(\rho))}},
\]
and $1-\beta_n(\rho)\ge1-\rho>0$ gives the marginal limit.
\end{proof}

If $\sigma _{n}\rightarrow \sigma >0$ and $\beta _{n}(\rho )\rightarrow
\beta (\rho )$, overlap also gives $m_{n}\rightarrow -\sigma ^{2}/2$, and
hence 
\begin{equation*}
Z_{n}\Longrightarrow \mathcal{N}(\sigma ^{2}/2,\sigma ^{2}),\qquad
W_{n}\Longrightarrow \mathcal{N}\{-(1-\beta (\rho ))\sigma ^{2},\,2(1-\beta
(\rho ))\sigma ^{2}\}.
\end{equation*}

\subsection{Scalar and full-state conditional laws}

We now consider the conditional distribution of $W_{n}\mid Z_{n}=z$, where $%
\theta \sim \pi _{n},$ $\theta ^{\prime }\mid \theta \sim K_{n,\rho }(\theta
,\cdot )$. This gives the conditional probability of acceptance for the MH
scheme considered below. Section~4 uses a separate full-state argument.
To obtain scalar conditional convergence for fixed $\rho<1$, a small
remainder in function value must also be sufficiently regular. The precise condition and result
are given in Assumption~\ref{ass:v15-sobolev-remainder} and
Theorem~\ref{thm:v15-scalar-conditional} in
Appendix~\ref{app:v15-sobolev-conditional-proof}.

This is convergence averaged over the stationary current error, not a
pointwise assertion for every prescribed $z$. In particular it proves the
moving conditional approximation 
\begin{equation*}
W_{n}\mid Z_{n}=z\ \dot{\sim}\ \mathcal{N}\{-(1-\beta _{n}(\rho
))(z-m_{n}),\,\sigma _{n}^{2}(1-\beta _{n}(\rho )^{2})\}.
\end{equation*}%
If $\sigma _{n}\rightarrow \sigma >0$ and $\beta _{n}(\rho )\rightarrow
\beta (\rho )$, its location becomes $-(1-\beta (\rho ))(z+\sigma ^{2}/2)$.
For the Gaussian-prior logistic and Poisson models, the reference conditions
also imply $\Vert \nabla ^{2}r_{n}\Vert _{2}=o(v_{n})$ so no further design
or trace condition is needed (Appendix~\ref{app:v10-rho-glm-verification}).

Under trace dominance, so $\omega_n \longrightarrow 1$ and $\beta_n (\rho
)\longrightarrow \rho $ in (\ref{eq:v10-beta-limit}), the following result
gives a Gaussian approximation conditional on the full current parameter.

\begin{corollary}[Trace dominance and full-state conditioning]
\label{cor:v10-trace-conditional} Under Theorem~\ref%
{thm:v10-rho-stationary-experiment}, suppose 
\begin{equation}
V_{1n}>0\ \hbox{eventually},\qquad V_{3n}/V_{1n}\longrightarrow0.
\label{eq:v10-trace-dominance}
\end{equation}
Uniformly for $0\leq\rho<1$, 
\begin{equation}
\sup_{0\leq\rho<1}\int d_{\mathrm{BL}}\!\left[ \mathcal{L}%
_{K_{n,\rho}(\theta,\cdot)}\left(\frac{W_n}{\sigma_n}\right), \mathcal{N}%
\{-(1-\rho)Y_n(\theta),1-\rho^2\}\right] \pi_n(d\theta)\longrightarrow0.
\label{eq:v10-full-state-conditional}
\end{equation}
It also holds conditional on $Z_n$, averaged over its stationary law.
\end{corollary}

The proof is in Appendix~\ref{app:v10-trace-conditional-proof}.

Proofs, quantitative conditional bounds, and the distinction between scalar
and full-state conditioning are in Appendix~\ref{app:v10-section3-proofs}.
For GLMs, Proposition~\ref{prop:v21-glm-trace-design} gives a sufficient
design condition for $V_{3n}/V_{1n}=O(d_{n}/n+\varepsilon _{n})\rightarrow 0$%
, and so $\beta_n (\rho )\longrightarrow \rho $, using pairwise design
geometry and an explicit trace projection. Poisson regression with an
intercept and logistic regression with nonvanishing fitted signal provide
simple specialised examples.
Remark~\ref{rem:glm-overlap-trace} in Appendix~\ref{app:v8-glm-verification}
also shows that the GLM overlap conditions already give uniform convergence
of $\beta_n(\rho)$ to $\rho$ when $v_n^2\asymp d_n^2/n$ or
$\liminf_n\sigma_n>0$.

\subsection{Acceptance and the scope of the approximation}

The marginal and conditional acceptance probabilities in the limiting
Gaussian experiment are now straightforwardly calculated. Denote, for
simplicity, $\beta (\rho )$ as $\beta $. For $0\leq \beta <1$, $\sigma >0$
and let $u=(z-\sigma ^{2}/2)/\sigma $, standardised under $\pi $. In
addition define $r_{\beta }=(1-\beta )^{\frac{1}{2}}/(1+\beta )^{\frac{1}{2}}
$ and $\delta _{\beta }=1-\beta $. Then 
\begin{equation*}
W\text{ }|\text{ }U=u\sim \mathcal{N}\{-\delta _{\beta }\sigma (\sigma
+u),\,\sigma ^{2}(1-\beta ^{2})\}.
\end{equation*}%
So the conditional acceptance in the Metropolis scheme, given $z$ (or
equivalently $u$) is 
\begin{align}
a_{\beta ,\sigma }(u)& =\Phi \{-r_{\beta }(u+\sigma )\}  \notag \\
& \quad +\exp \{-\delta _{\beta }\sigma u-\tfrac{1}{2}\delta _{\beta
}^{2}\sigma ^{2}\}\Phi \{r_{\beta }(u-\beta \sigma )\}.
\label{eq:v10-conditional-acceptance}
\end{align}%
Set $a_{\beta ,0}\equiv 1$ (for when $\sigma =0$) by continuity.

\begin{corollary}[Conditional and marginal acceptance]
\label{cor:v10-rho-acceptance} Under Theorem~\ref%
{thm:v10-rho-stationary-experiment}, 
\begin{equation}
p_{A,n}(\rho )-2\Phi \left\{ -\sigma _{n}\sqrt{\frac{1-\beta _{n}(\rho )}{2}}%
\right\} \longrightarrow 0.  \label{eq:v10-rho-mean-acceptance}
\end{equation}%
Under the same assumptions, this convergence is uniform over $0\leq\rho<1$.
Under Theorem~\ref{thm:v15-scalar-conditional} and overlap, 
\begin{equation}
\mathbb{E}_{\pi _{n}}\left\vert \mathbb{E}(1\wedge e^{W_{n}}\mid
Z_{n})-a_{\beta _{n}(\rho ),\sigma _{n}}(U_{n})\right\vert \longrightarrow 0.
\label{eq:v10-conditional-acceptance-convergence}
\end{equation}%
Under trace dominance, the full-state analogue holds with $\beta =\rho $.
\end{corollary}

The proof is in Appendix~\ref{app:v10-conditional-acceptance-proof}.

\begin{figure}[!htb]
\centering
\includegraphics[width=.85%
\textwidth]{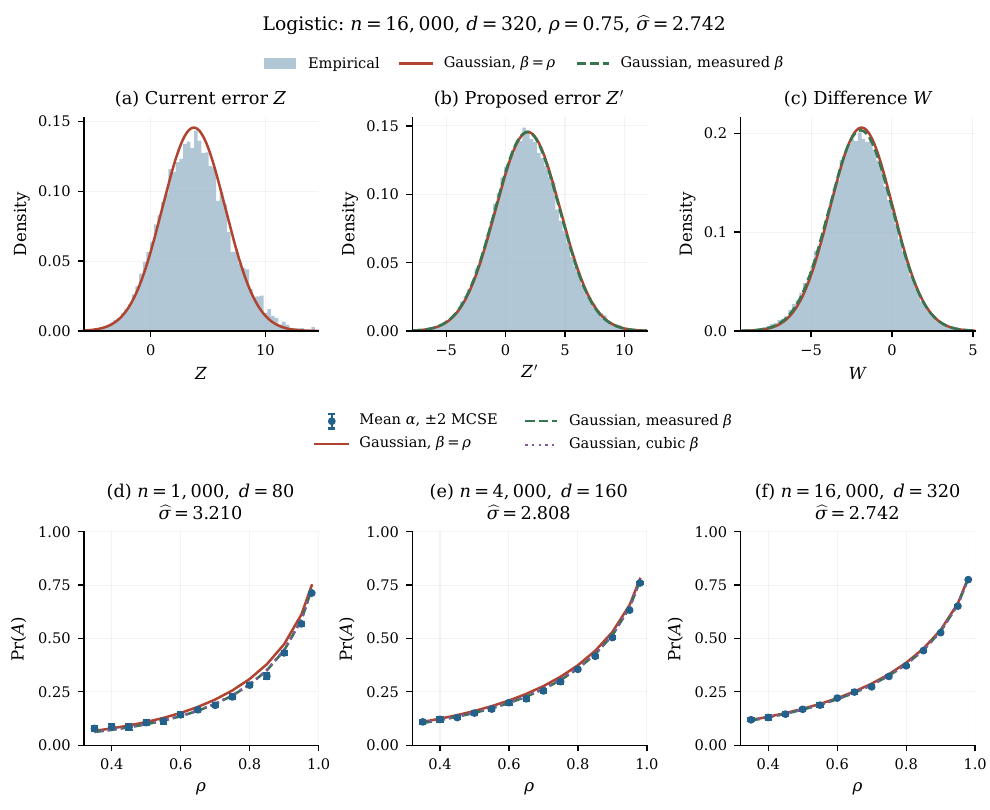}
\caption{Synthetic logistic regression with correlated proposals. Top:
current log error $Z$, proposed log error $Z^{\prime }$, and $W=Z^{\prime
}-Z $ for $n=16{,}000$, $d_n=320$ and $\protect\rho=0.75$. Bottom: mean
attempted acceptance probability against $\protect\rho$ for the three
logistic datasets (with different $d_n$ and $n$), with Gaussian predictions
from \eqref{eq:v10-rho-mean-acceptance} using $\protect\beta=\protect\rho$,
measured $\protect\beta$, and the cubic approximation to $\protect\beta$. }
\label{fig:v18-logistic-correlated}
\end{figure}

Figure~\ref{fig:v18-logistic-correlated}  extends the logistic illustration
of Section 2 to correlated Gaussian proposals. The upper panels use $n=16,000
$, $d_{n}=320$ resulting in $\widehat{\sigma }=2.742$ (under $q$). We select 
$\rho =0.75$, in line with the tuning guidance of Section 4. They show the
current log error $Z$, the proposed log error $Z^{\prime }$, and their
difference $W=Z^{\prime }-Z$. The same calibration shift $\widehat{c}$
described at the end of Section 2 is subtracted from both log-error
histograms and cancels from $W$. Proposed values are recorded before the
accept/reject decision, including proposals that are subsequently rejected.

The lower panels compare acceptance probabilities across $14$ values of $%
\rho $ for the three logistic datasets, with $(n,d_{n})=(1000,80),(4000,160)$
and $(16000,320)$. Each point averages the MH acceptance probability over
100,000 retained draws following 20,000 burn-in iterations. The Gaussian
predictions, given by (\ref{eq:v10-rho-mean-acceptance}), use each dataset's
fixed estimate $\widehat{\sigma }$, together with either $\beta =\rho $, the
measured reference-pair correlation, or the cubic approximation to that
correlation. The predictions follow the empirical acceptance curves closely.
The predicted acceptance probabilities and observed rates are closest for
the large dataset $(n,d_{n})=(16000,320)$. 

The difference between using $\beta =\rho $ or the cubic term $\beta (\rho
)=\omega \rho +(1-\omega )\rho ^{3}$ is slight. Table \ref%
{tab:v18-synthetic-calibration}, Appendix G.1, shows the estimated values
for $\omega _{n}$ for each of the 3 datasets. It is clear that the linear
weight $\omega _{n}$ is high and gets closer to $1$ as $n$ increases. The
results for the Poisson example are also shown in the Appendix. 

\section{Fixed parameter blocks, jump chains and IACT bounds}

\label{sec:v12-jump-iact}

Section~\ref{sec:v10-rho-log-error} gives the limiting law of the log
Metropolis ratio. We now choose the persistence $\rho$ by minimising an
upper bound on the IACT for functions of a fixed block of $c$ parameters.
Under the regularity and block-loading conditions below, the block and
the log error at a stationary draw are asymptotically independent as
$d_n$ grows. The Gaussian approximation has independent proposal
innovations for the block and the error. A common Metropolis decision
couples their paths.

To control long holding times, we introduce a small fixed probability
$\eta$ of an independent Metropolis--Hastings refresh. Its proposal has a
Gaussian core and heavier radial tails. Under the assumptions below the
safeguard gives finite IACT at each dimension and uniform control of the
autocorrelation tail as $d_n$ grows. The latter allows us to pass from
the Gaussian approximation at fixed lags to an approximation of the IACT.

\subsection{The fixed-block regime}

For fixed $c\geq1$ and $d_n\to\infty$, let $\mathsf{S}_n$ be a
$c\times d_n$ selection matrix for the chosen
parameter block, and define 
\begin{equation}
G_n=H_n^{1/2}(\Theta_n-\widehat\theta_n),\quad \Gamma_n=\mathsf{S}_nH_n^{-1}%
\mathsf{S}_n^T,\quad C_n=\Gamma_n^{-1/2}\mathsf{S}_nH_n^{-1/2},\quad
B_n=C_nG_n.  \label{eq:v12-block-definition}
\end{equation}
Thus $B_n$ is the normalised version of the selected parameter block,
centred at the mode and standardised using its covariance under $q_n$. Here $%
\Theta_n\sim\pi_n$ is a stationary target state. The random whitened
parameter is $G_n$, and $g$ denotes a coordinate value; $G_n$ has a standard
Gaussian law under $q_n$, but not generally under $\pi_n$. Thus $C_nC_n^T=I_c
$. The Gaussian reference marginal covariance is $(H_n^{-1})_{ss}$, not $%
(H_{n,ss})^{-1}$.

\begin{assumption}[Fixed-block regime]
\label{ass:v12-block-regime} The no-dominance condition %
\eqref{eq:v8-no-dominance}, the centred remainder condition %
\eqref{eq:v8-centred-remainder}, and stationary-scale overlap hold, with $%
0<\sigma_n\leq M<\infty$. The selected block satisfies 
\begin{equation}
\|C_nD_n\|/(2\sigma_n)\longrightarrow0.
\label{eq:v12-trace-block-assumptions}
\end{equation}
The persistence $\rho$ is fixed for the run and may be chosen in a pilot run.
\end{assumption}

The loading condition says that the selected block carries a negligible
fraction of the first-chaos fluctuation at the total log-error scale.
Neither fixed block dimension nor trace dominance alone implies it. For $%
0\leq\omega\leq1$, define the variance-share vector and matrices 
\begin{equation}
\begin{gathered} \mathbf p_\omega=(\omega,1-\omega)^T,\qquad
\Omega_\omega=\diag(\omega,1-\omega),\qquad D_\rho=\diag(\rho,\rho^3),\\
\omega_n=V_{1n}/v_n^2,\qquad \mathbf
A_n=\{C_{1n}(G_n),C_{3n}(G_n)\}^T/v_n,\qquad \mathbf U_n=\mathbf A_n-v_n
\mathbf p_{\omega_n}. \end{gathered}  \label{eq:v23-error-coordinates}
\end{equation}
Write $\mathbf{1}=(1,1)^T$. Here $\mathbf{U}_n$ is the two-component
log-error vector, with centring chosen for its Gaussian approximation under $%
\pi_n$. The parameter block is $B_n$; the scalar log error $%
U_n=Y_n(\Theta_n)-\sigma_n$ is defined in Section~\ref{sec:v10-rho-log-error}%
. Both components of $\mathbf{U}_n$ use the total cubic scale $v_n$; their
Gaussian approximation has component variances $\omega_n$ and $1-\omega_n$.
Neither component is divided by its own standard deviation, so $\omega_n\to0$
or $1$ causes no singular normalisation. The Section~2 assumptions give $%
\sigma_n/v_n\to1$, and overlap gives 
\begin{equation}
m_n+\sigma_n^2/2\longrightarrow0.  \label{eq:v12-calibration}
\end{equation}
This is an unscaled calibration; no $o(\sigma_n)$ location error is assumed
when $\sigma_n\to0$.

Under the reference $q_n$, the standardised block $B_n$ has law
$\gamma_c=\mathcal N_c(0,I_c)$. Under the posterior,
Proposition~\ref{prop:v12-block-limit} in Appendix~\ref{app:v12-block-proof}
approximates the joint law of $(B_n,\mathbf U_n)$ by
$\gamma_c\otimes\mathcal N_2(0,\Omega_{\omega_n})$. It also gives the
proposal approximation conditional on the full current parameter,
uniformly in $0\le\rho<1$. The proof also bounds the mean absolute error
in the acceptance probability uniformly over this range, yielding the
Gaussian experiment in \eqref{eq:v21-standard-experiment}.
Appendix~\ref{app:v12-block-glm} gives the loading condition
in terms of the fitted GLM design.

Under trace dominance $\omega_n\to1$, the second component disappears and $%
\beta_n(\rho)-\rho\to0$ uniformly in $\rho$; the scalar experiment is
recovered. If $\omega_n\to0$, scalar error persistence is instead $\rho^3$.
For an interior variance share both components must generally be retained.

Appendix~\ref{app:v12-block-subcritical} also shows that $\sigma
_{n}\rightarrow 0$ implies $\Vert \pi _{n}-q_{n}\Vert _{\mathrm{TV}%
}\rightarrow 0$. Thus a full Laplace approximation holds in the subcritical
regime $\sigma _{n}^{2}=O(d_{n}^{2}/n)$, $d_{n}=O(n^{\alpha })$, $\alpha
<1/2 $; independence from the normalised error still requires the loading
condition.

\subsection{The radial refresh and its tail bounds}

Keep the Gaussian reference $q_n$ and $z_n=\log(\pi_n/q_n)$ from Section~2.
Recall $g=H_n^{1/2}(\theta-\widehat\theta_n)$, with inverse $%
\theta=\widehat\theta_n+H_n^{-1/2}g$. Write $\pi_n^G$ for the posterior
density in these coordinates, and recall that $\widetilde\pi_n(\theta)=e^{%
\ell_n(\theta)}$ is the unnormalised target density. For fixed $L>1$, set
the safeguard radius $R_{*,n}=L\sqrt{d_n}$ and define 
\begin{equation}
\begin{gathered} \psi_{R_{*,n}}(r)= \begin{cases}r^2/2,&0\leq r\leq
R_{*,n},\\ R_{*,n}r-R_{*,n}^2/2,&r>R_{*,n},\end{cases} \\ s_n^G(g)=
\frac{(2\pi)^{-d_n/2}e^{-\psi_{R_{*,n}}(\|g\|)}} {\mathcal Z_{d_n,R_{*,n}}},
\qquad s_n(\theta)=|H_n|^{1/2}s_n^G(g). \end{gathered}
\label{eq:v16-radial-reference}
\end{equation}
This radial Huber reference has a Gaussian core and exponential radial
tails. \citet{karurietal2006} used radial Huber proposals for importance
sampling of posterior integrals. Independent sampling uses a uniform direction and a mixture of
truncated $\chi_{d_n}$ and gamma radii (Appendix~\ref%
{app:v16-radial-sampling}).

Let $P_{n,\rho}^L$ be the Gaussian OU--MH kernel and let $J_n^s$ be
independent MH with proposal $s_n$. For fixed $0<\eta<1$, use 
\begin{equation}
P_{n,\rho}^{\mathrm{safe}}=(1-\eta)P_{n,\rho}^L+\eta J_n^s.
\label{eq:v16-safe-kernel}
\end{equation}
Choose the branch independently at each iteration. The OU branch retains
acceptance $1\wedge e^{z_n(\theta^{\prime })-z_n(\theta)}$; the refresh
branch draws $\theta^{\prime }\sim s_n$ and accepts with $%
1\wedge\{\widetilde\pi_n(\theta^{\prime })s_n(\theta)/
[\widetilde\pi_n(\theta)s_n(\theta^{\prime })]\}$. Each branch is separately
reversible for $\pi_n$, so their mixture is reversible. Its probabilities do
not enter either MH ratio, and no derivatives are needed during sampling.

\begin{assumption}[Convexity, a local gradient bound and a Gaussian envelope]
\label{ass:v16-convex-core} In whitened coordinates, let $\mathcal{V}%
_n(g)=\ell_n(\widehat\theta_n) -\ell_n(\widehat\theta_n+H_n^{-1/2}g)$, and
write $R_n(g)=\|g\|^2/2-\mathcal{V}_n(g)$. The potential $\mathcal{V}_n$ is
globally convex and differentiable on a neighbourhood of $\{\|g\|\leq
R_{*,n}\}$. For fixed $K<\infty$, 
\begin{equation}
\sup_{\|g\|\leq R_{*,n}}\|\nabla R_n(g)\|\leq K.
\label{eq:v16-core-gradient}
\end{equation}
For each $n$, there exist $C_n^{\mathrm{env}}<\infty$ and $F_n\succ0$ with $%
\pi_n^G(g)\leq C_n^{\mathrm{env}}\exp(-g^TF_ng/2)$.
\end{assumption}

The convex-core condition supplies overlap by Lemma~\ref%
{lem:v14-convex-core-overlap}. Proposition~\ref{prop:v14-glm-overlap}
verifies its gradient bound for the stated logistic and Poisson designs when 
$d_n^2/n=O(1)$, subject to its additional directional-moment condition. A
concave log likelihood and proper Gaussian prior supply the envelope,
without a uniform lower eigenvalue bound on $F_n$.

Proposition~\ref{prop:v16-radial-certificate} in Appendix~\ref%
{app:v16-radial-proof} proves that $s_n$ approaches $q_n$ in total
variation, while the safe weights $\pi_n/s_n$ and polynomially bounded block
summaries have uniformly bounded fixed-order moments. At each finite $n$ the
safeguarded chain is uniformly ergodic, although its minorisation constant
need not be dimension-uniform. The moment bounds provide the long-run
control used below. The safeguard does not redefine $z_n$ or its central
scale $\sigma_n$.

\subsection{Approximating the IACT of the safeguarded chain}

Recall that $B_n$ is the centred and standardised parameter block and
$\mathbf U_n$ contains the linear and third-chaos components of the cubic
approximation to $\log(\pi_n/q_n)$, scaled by $v_n$ and centred as in
\eqref{eq:v23-error-coordinates}. We write $P_{\rho,\sigma,\omega}^G$
for the Markov kernel of their Gaussian approximation. Its state is
$(b,u)$ and its stationary law is
$\mu_\omega=\gamma_c\otimes\mathcal N_2(0,\Omega_\omega)$, where
$\gamma_c=\mathcal N_c(0,I_c)$. For $0\le\rho<1$, $0\le\sigma<\infty$
and $0\le\omega\le1$, the two proposals are conditionally independent
given $(b,u)$ and take the form
\begin{equation}
\begin{split}
B^{\prime }&=\rho b+\sqrt{1-\rho^2}\,\xi, \\
\mathbf{U}^{\prime }&=D_\rho u-\sigma(I_2-D_\rho)\mathbf{p}_\omega
+\{\Omega_\omega(I_2-D_\rho^2)\}^{1/2}\varepsilon, \qquad \alpha=1\wedge
e^{\sigma\mathbf{1}^T(\mathbf{U}^{\prime }-u)},
\end{split}
\label{eq:v21-standard-experiment}
\end{equation}
where $\xi\sim\gamma_c$ and $\varepsilon\sim\mathcal{N}_2(0,I_2)$ are
independent. Accept or reject the whole state together. The error proposal
is reversible for $\nu_{\sigma,\omega}=\mathcal{N}_2(-\sigma \mathbf{p}%
_\omega,\Omega_\omega)$; on its support, $\frac{d\mathcal{N}%
_2(0,\Omega_\omega)}{d\nu_{\sigma,\omega}}(u) =\exp\{\sigma\mathbf{1}%
^Tu+\sigma^2/2\}$. Thus $Z=\sigma^2/2+\sigma\mathbf{1}^T\mathbf{U}$ has the
correct stationary law $\mathcal{N}(\sigma^2/2,\sigma^2)$, but is generally
not itself Markov.

At $\omega=1$, delete the zero third-chaos coordinate and write $%
P_{\rho,\sigma}^G=P_{\rho,\sigma,1}^G$. The scalar log-error version is 
\begin{equation}
\begin{split}
Q_\rho(b,\cdot)&=\mathcal{N}_c\{\rho b,(1-\rho^2)I_c\}, \\
R_{\rho,\sigma}(z,\cdot) &=\mathcal{N}\{\rho
z-(1-\rho)\sigma^2/2,(1-\rho^2)\sigma^2\}.
\end{split}
\label{eq:v21-main-product-proposal}
\end{equation}
The same convention suppresses $\omega=1$ in the scalar quantities $%
a_{\rho,\sigma}$, $A_{\rho,\sigma}$ and $\mathcal{B}_m(\rho,\sigma)$. At $%
\sigma=0$ the $Z$ coordinate is identically zero and all proposals are
accepted. Write 
\begin{equation}
P_{\rho,\sigma,\omega}^{G,\eta} =(1-\eta)P_{\rho,\sigma,\omega}^G+\eta
P_{0,\sigma,\omega}^G.  \label{eq:v16-safe-limit-kernel}
\end{equation}
A refresh is an independence-MH step, with its own accept/reject decision.
Define $\func{IACT}=1+2\sum_{k\geq1} \func{Corr}\{h(B_0),h(B_k)\}$, counting
all iterations.

\begin{theorem}[Uniform safeguarded IACT approximation]
\label{thm:v16-safe-iact} Suppose Assumptions~\ref{ass:v12-block-regime}
and~\ref{ass:v16-convex-core} hold, with fixed $\eta\in(0,1)$. Let $f:\mathbb{R}^c\to%
\mathbb{R}$ be continuous and polynomially bounded, with $\mathop{\rm Var}%
_{\gamma_c}f>0$, and set $h_n=f(B_n)-\mathbb{E}_{\pi_n}f(B_n)$ and $%
h=f-\gamma_c(f)$. Without requiring either $\sigma_n$ or $\omega_n$ to
converge, 
\begin{equation}
\sup_{0\leq\rho<1}\left| \func{IACT}(h_n,P_{n,\rho}^{\mathrm{safe}}) -\func{%
IACT}(h,P_{\rho,\sigma_n,\omega_n}^{G,\eta})\right| \longrightarrow0.
\label{eq:v21-moving-iact}
\end{equation}
The Gaussian IACT extends continuously to $\rho=1$ and is jointly
continuous in $(\rho,\sigma,\omega)$. Thus if
$(\sigma_n,\omega_n)\to(\sigma,\omega)\in[0,M]\times[0,1]$,
\eqref{eq:v21-moving-iact} also holds with the fixed limiting values
$(\sigma,\omega)$ in the Gaussian kernel.
\end{theorem}

The proof is in Appendix~\ref{app:v16-safe-transfer}. It uses full-state
transition convergence and fourth moments of the refresh weights and
summaries. A stationary coupling bounds the covariances by a common multiple
of $(1+k)^{-3/2}$, independently of the OU persistence. It also gives an
abstract moment-based transfer principle for other refresh proposals.

\paragraph{Choice of safeguard.}

The radial construction is sufficient rather than essential. Keeping the
central and block assumptions above, fixed $\eta\in(0,1)$ and the same
summaries, the transfer argument applies to any independent-MH refresh
density $s_n$ with $\pi_n\ll s_n$, $\|s_n-q_n\|_{\mathrm{TV}}\to0$, and
uniformly bounded fourth moments of $\pi_n/s_n$ under $s_n$ and of the
centred summaries under $\pi_n$; see Appendix~\ref{app:v16-safe-transfer}.
We retain the radial construction as our main recommendation because it
verifies these conditions, preserves the Gaussian core and permits exact
independent sampling.

\subsection{Computable bounds and tuning}

We first calculate acceptance probabilities and holding times for the unrefreshed Gaussian chain.
Put $\beta_\rho=\omega\rho+(1-\omega)\rho^3$ and recall that
\[
 W=Z'-Z=\sigma\mathbf 1^\top(\mathbf U'-\mathbf U).
\]
The Gaussian proposal in \eqref{eq:v21-standard-experiment} then gives
\begin{equation}
\begin{gathered} \kappa=\sigma^2(1-\beta_\rho),\qquad
\upsilon=\sigma^2\{\omega(1-\rho)^2+(1-\omega)(1-\rho^3)^2\},\qquad
\tau^2=2\kappa-\upsilon,\\ W\mid\mathbf U=u\sim \mathcal
N\{-\kappa-\sigma\mathbf1^T(I_2-D_\rho)u,\tau^2\}. \end{gathered}
\label{eq:v23-conditional-W}
\end{equation}
The stationary marginal remains $\mathcal{N}(-\kappa,2\kappa)$, so $%
P_A=2\Phi(-\sqrt{\kappa/2})$, as in Section~\ref{sec:v10-rho-log-error}.

Each rejection leaves the parameter block and the current error unchanged.
In the unrefreshed Gaussian chain the conditional acceptance probability is
$a_{\rho,\sigma,\omega}(u)=\mathbb E[1\wedge e^W\mid\mathbf U=u]$.
Starting from $u$, the number of proposals up to and including the next
accepted move is therefore geometric with mean $1/a_{\rho,\sigma,\omega}(u)$.
The jump-chain identity \eqref{eq:v21-main-jump-identity} combines these
holding times with correlations across accepted moves. For any nonzero
linear block contrast it gives $\func{IACT}_{\mathrm{lin}}$, which bounds
the IACT of every nonconstant square-integrable block summary, including
nonlinear ones (Theorem~\ref{thm:v12-jump-iact}).

For $X\sim\mathcal N(m,t^2)$, write $F(m,t)=\mathbb E(1\wedge e^X)$.
For $t>0$ this gives
\begin{equation}
F(m,t)=\Phi(m/t)+e^{m+t^2/2}\Phi\{-(m+t^2)/t\}, \qquad F(m,0)=1\wedge e^m.
\label{eq:v23-gaussian-acceptance}
\end{equation}
Then $a_{\rho,\sigma,\omega}(u)=F\{-\kappa-\sigma\mathbf 1^T(I_2-D_\rho)u,\tau\}$.
The current-state projection is Gaussian with variance $\upsilon$, so the
mean waiting time from a stationary iteration is
\begin{equation}
A_{\rho,\sigma,\omega}
=\int\frac{\mathcal N_2(du;0,\Omega_\omega)}{a_{\rho,\sigma,\omega}(u)}
=\int_{\mathbb R}\frac{\varphi(x)\,dx}
 {F(-\kappa+\sqrt{\upsilon}\,x,\sqrt{2\kappa-\upsilon})}.
\label{eq:v23-general-A-integral}
\end{equation}
This integral is finite for finite $\sigma$. At fixed $\sigma$, $\beta_\rho$
determines marginal acceptance, while conditional acceptance weights the
current linear and third-chaos errors by $1-\rho$ and $1-\rho^3$,
respectively, through the mean in \eqref{eq:v23-conditional-W}.

Along the accepted-move chain $Q_\rho\otimes J$, a linear block contrast
has lag-$k$ correlation $\rho^k$. Write $a=a_{\rho,\sigma,\omega}$ and
$r(u)=1/a(u)$ for the mean waiting time at $u$. Let
$(\widetilde{\mathbf U}_k)_{k\geq0}$ be the error jump chain with kernel $J$,
started in its stationary law $a(u)\mathcal N_2(du;0,\Omega_\omega)/P_A$.
The jump-chain variance identity of \citet[Proposition~2]{doucetetal2015}
gives the IACT over all iterations,
\begin{equation}
\func{IACT}_{\mathrm{lin}}
=2A_{\rho,\sigma,\omega}\left(1+\sum_{k\geq1}\rho^k\phi_k\right)-1,
\qquad
\phi_k=\frac{\mathbb E\{r(\widetilde{\mathbf U}_0)r(\widetilde{\mathbf U}_k)\}}
                 {\mathbb E\{r(\widetilde{\mathbf U}_0)^2\}}.
\label{eq:v21-main-jump-identity}
\end{equation}
Thus $\phi_k$ is the normalised, uncentred product moment of the mean
waiting times $k$ accepted moves apart. Since $0\leq\phi_k\leq1$,
bounding each term by $\rho^k$ and summing the geometric series gives
\[
\func{IACT}_{\mathrm{lin}}\leq\mathcal B_0(\rho,\sigma,\omega)
:=\frac{2A_{\rho,\sigma,\omega}}{1-\rho}-1,\qquad 0\leq\rho<1.
\]
This bound requires only the one-dimensional integral \eqref{eq:v23-general-A-integral}
and is exact at $\rho=0$, giving $2A_{0,\sigma}-1$.
Retaining successive $\phi_k$ gives decreasing bounds $\mathcal B_m$
converging to $\func{IACT}_{\mathrm{lin}}$ (Theorem~\ref{thm:v12-jump-iact}
and Corollary~\ref{cor:v12-iact-bounds}, proved in
Appendix~\ref{app:v12-iact-proof}). The error kernel used for each
refinement has dimension two, or one at $\omega=0$ or $1$, for every lag.

\begin{corollary}[Safeguarded bounds]
\label{cor:v16-refresh-bound} Fix $0<\eta<1$. For every nonzero
$h\in L_0^2(\gamma_c)$, $0\le\rho<1$, $0\le\omega\le1$ and $0\le\sigma<\infty$,
\begin{equation}
\begin{split}
\func{IACT}(h,P_{\rho,\sigma,\omega}^{G,\eta}) &\leq\mathcal{B}_{\mathrm{mix}%
}(\rho,\sigma,\omega,\eta) \\
&:=2\int\frac{\mathcal{N}_2(du;0,\Omega_\omega)} {(1-\eta)(1-\rho)a_{\rho,%
\sigma,\omega}(u) +\eta a_{0,\sigma,\omega}(u)}-1.
\end{split}
\label{eq:v16-refresh-aware-bound}
\end{equation}
For every finite $m\geq0$, also 
\begin{equation}
\func{IACT}(h,P_{\rho,\sigma,\omega}^{G,\eta}) \leq\mathcal{B}_m^{\mathrm{%
safe}} :=\frac{\mathcal{B}_m(\rho,\sigma,\omega)+\eta}{1-\eta}, \qquad 
\mathcal{B}_{\mathrm{mix}}\leq\mathcal{B}_0^{\mathrm{safe}}.
\label{eq:v16-safe-bound}
\end{equation}
At $\rho=0$ the refresh-aware bound is exact for every such $h$ and equals
$2A_{0,\sigma}-1$. At $\sigma=0$ every proposal is accepted in
\eqref{eq:v16-safe-limit-kernel}, so a linear contrast has lag-$k$
correlation $\{(1-\eta)\rho\}^k$ and attains the refresh-aware bound.
For each fixed summary $f$
satisfying Theorem~\ref{thm:v16-safe-iact}, the same upper bounds,
evaluated at $(\sigma_n,\omega_n)$, apply to the stationary IACT of $h_n$
for $P_{n,\rho}^{\mathrm{safe}}$ up to an additive $o(1)$, uniformly in
$0\le\rho<1$.
\end{corollary}

Appendix~\ref{app:v16-safe-bound-proof} gives the proof. The comparison uses the unrefreshed Gaussian experiment
and allows the unrefreshed finite-dimensional chain to have infinite IACT.
For fixed $\eta$, the affine transformation preserves the minimisers of
the bound, so
\begin{equation}
\mathop{\rm arg\,min}_{0\leq\rho<1}\mathcal{B}_m(\rho,\sigma,\omega) =%
\mathop{\rm arg\,min}_{0\leq\rho<1} \mathcal{B}_m^{\mathrm{safe}%
}(\rho,\sigma,\omega,\eta).  \label{eq:v12-optimisation}
\end{equation}
Over $0\leq\rho<1$, the refresh-aware bound $\mathcal B_{\mathrm{mix}}$ and the
affine bound can favour different values of $\rho$, and either choice may
differ from the one that minimises IACT. Evaluating $\mathcal B_{\mathrm{mix}}$
generally requires two-dimensional quadrature. Appendix~\ref{app:v12-computation}
gives numerical details and comparisons for the trace-dominant case.

\paragraph{Practical trace-based tuning.}

\begin{figure}[tbp]
\centering
\includegraphics[width=\textwidth]{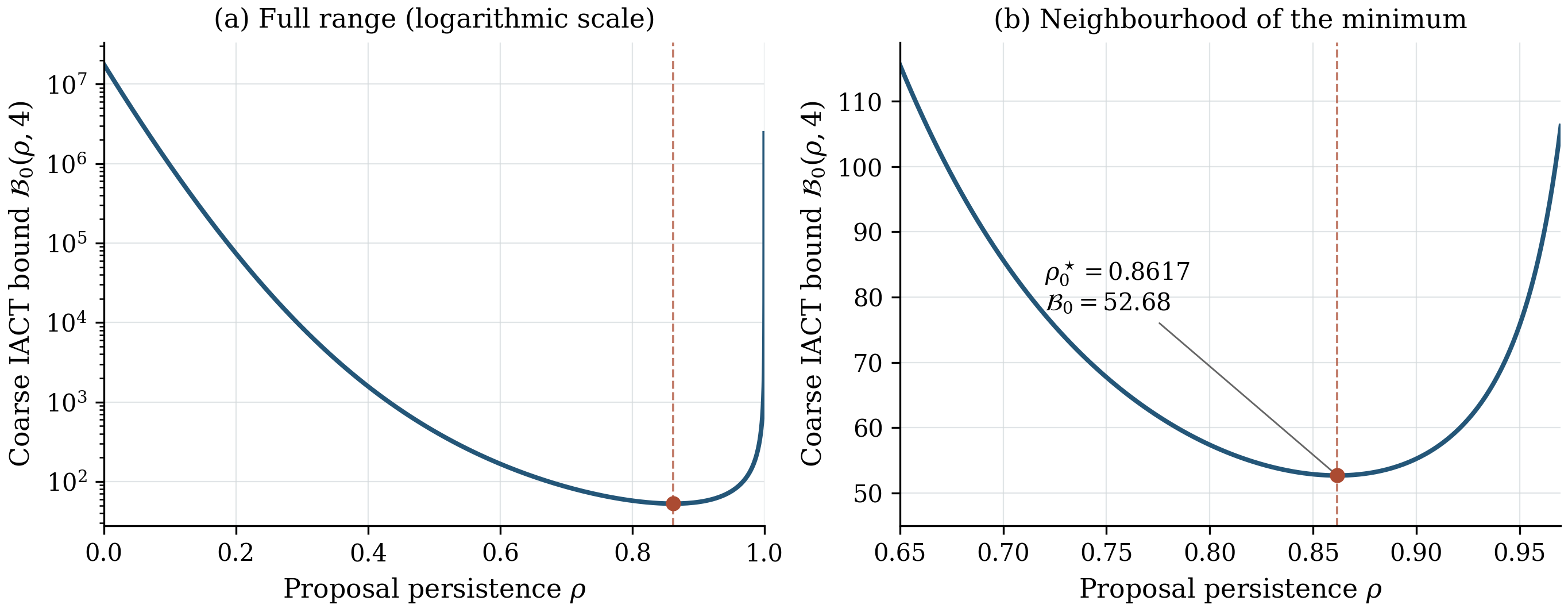}
\caption{The trace-based Gaussian IACT bound $\mathcal{B}_0(\protect\rho,%
\protect\sigma=4,\protect\omega=1)$. Left: the full range on a logarithmic
scale. Right: the neighbourhood of its numerical minimum. The safeguarded
criterion $(\mathcal{B}_0+\protect\eta)/(1-\protect\eta)$ has the same
minimiser for fixed $\protect\eta$.}
\label{fig:v12-coarse-bound}
\end{figure}

Table~\ref{tab:v12-coarse-optima} and Figure~\ref{fig:v12-coarse-bound}
use $\mathcal B_0(\rho,\sigma,1)$ to tune $\rho$ at fixed $\sigma$.
When the linear Hermite component accounts for most of the cubic variance,
$\omega$ is close to one, so $\beta_\rho=\omega\rho+(1-\omega)\rho^3\approx\rho$.
Remark~\ref{rem:glm-overlap-trace} gives sufficient conditions for trace
dominance in Gaussian-prior GLMs. The fitted trace shares in the logistic
and Poisson examples are close to one at the largest sample size
(Appendix~\ref{app:v18-synthetic-glms}). If the approximation is doubtful,
estimate $\beta_\rho$ from Gaussian reference pairs at $0<\rho<1$ and use
$\widehat\omega=(\widehat\beta_\rho-\rho^3)/(\rho-\rho^3)$ in
\eqref{eq:v23-general-A-integral}.

For large $\sigma$ in this trace-dominant Gaussian experiment, the IMH IACT
grows as $2e^{\sigma^2}$. The minimiser of $\mathcal B_0$ satisfies
$1-\rho_0^\star\simeq 2.8351/\sigma^2$, giving a bound of approximately
$3.0172\sigma^2$ and a limiting acceptance probability of $0.2338$
(Appendix~\ref{app:v21-large-sigma}). For fixed $\eta$, the affine safeguard
preserves this tuning and multiplies the leading term by $1/(1-\eta)$.

Figure~\ref{fig:g1-iact-two-variances} compares the median estimated IACT
of three slope coefficients with the Gaussian $\mathcal B_0$ curves across
$\rho$ for the logistic datasets of Figure~\ref{fig:v18-logistic-correlated}
and three Poisson datasets. For $\sigma^2$ we use either the sample variance
of $Z$ from independent draws under the Laplace reference $q_n$ or its sample
variance from posterior MCMC draws under $\pi_n$. Agreement with the empirical
IACTs appears closer as $n$ increases, particularly for logistic regression.
For Poisson regression the curves are already close near the minimum at the
smallest sample size. At $n=16{,}000$, both models show a broad region
of low IACT around the value suggested by the bound, roughly
$0.6\leq\rho\leq0.8$ for logistic regression and $0.5\leq\rho\leq0.8$
for Poisson regression.

\begin{table}[tbp]
\centering
{\small 
\begin{tabular}{rrrrr}
\toprule $\sigma$ & $\rho_0^\star$ & $\mathcal{B}_0(\rho_0^\star,\sigma)$ & $%
P_A(\rho_0^\star,\sigma)$ & $\func{IACT}_{\mathrm{IMH}}(\sigma)$ \\ 
\midrule 1.0 & 0.20191 & 5.037 & 0.5276 & 5.428 \\ 
1.5 & 0.48037 & 9.615 & 0.4445 & 20.269 \\ 
2.0 & 0.62973 & 15.450 & 0.3895 & 115.228 \\ 
2.5 & 0.72274 & 22.627 & 0.3519 & 1066.0 \\ 
3.0 & 0.78531 & 31.202 & 0.3257 & $1.641\times10^{4}$ \\ 
4.0 & 0.86172 & 52.676 & 0.2929 & $1.780\times10^{7}$ \\ 
5.0 & 0.90447 & 80.034 & 0.2745 & $1.440\times10^{11}$ \\ 
10.0 & 0.97299 & 306.652 & 0.2452 & $5.376\times10^{43}$ \\ 
15.0 & 0.98768 & 683.873 & 0.2390 & $1.041\times10^{98}$ \\ 
\bottomrule &  &  &  & 
\end{tabular}
}
\caption{The trace-based bound $\mathcal{B}_0$ ($\protect\omega=1$)
minimised over $\protect\rho$ at each fixed $\protect\sigma$, with the
corresponding marginal acceptance probability and the exact IMH IACT in the
reduced Gaussian theory. For fixed refresh probability, the same
persistences ($\protect\rho$) minimise $(\mathcal{B}_0+\protect\eta)/(1-%
\protect\eta)$.}
\label{tab:v12-coarse-optima}
\end{table}

\section{Pseudo-marginal sampling and joint tuning}
\label{sec:v13-pmh}

Pseudo-marginal Metropolis--Hastings uses a non-negative unbiased estimate
of the likelihood and preserves the posterior as the marginal distribution
of the parameters \citep{andrieuroberts2009}. The idea has antecedents in
physics \citep{linetal2000}. In Bayesian applications, the likelihood
estimate can be obtained by importance sampling, as in \citet{beaumont2003},
or by a particle filter for state-space models \citep{andrieuetal2010}.
For fixed $d$ and a growing number of observations, \citet{schmonetal2021}
showed that the rescaled stationary chain converges weakly to a
pseudo-marginal chain with a Gaussian target and parameter-independent
Gaussian log-likelihood error.
As in the preceding sections, we allow the parameter dimension to grow
with the sample size $n$ as $d_n=O(n^\alpha)$, where
$0<\alpha\leq 1/2$. A larger particle count usually gives a
more precise likelihood estimate at greater cost per iteration. We extend
the IACT bound of Section~\ref{sec:v12-jump-iact} to account for this
trade-off and use it to choose the proposal persistence $\rho$ and the
particle count $N$ jointly.

\subsection{Estimator error and the Gaussian experiment}

Let $f$ be an unnormalised posterior density, with normalised density
$\pi$, and let $\widehat f_N(\theta,U)>0$ be unbiased for $f(\theta)$
under $U\sim m_{\theta,N}$.

Here $U$ collects all the random inputs used to compute the likelihood
estimate at $\theta$. In importance sampling, for example, $U$ may consist
of the independent standard Gaussian vectors used to generate the $N$
importance samples. In a particle filter, $N$ is the number of particles
and $U$ includes the draws used to initialise, propagate and resample them.

Define
\begin{equation}
 Z_P(\theta,U)=\log\widehat f_N(\theta,U)-\log f(\theta),
 \qquad \E_{m_{\theta,N}}e^{Z_P(\theta,U)}=1.
 \label{eq:v13-pf-error}
\end{equation}
The unknown posterior normalising constant is not needed. A fresh
estimator is generated at each proposed parameter. On rejection the
current parameter and its estimator are both retained.

\begin{assumption}[Homogeneous Gaussian estimator error]
\label{ass:v13-pf-noise}
Conditional on the data, the log error of a freshly generated estimator
is modelled by the common law
\begin{equation}
 q_P=\N(-\sigma_P^2/2,\sigma_P^2),\qquad \sigma_P^2>0,
 \label{eq:v13-pf-reference}
\end{equation}
independent of the parameter at which it is evaluated. Estimator
randomness is fresh and independent of the parameter-proposal randomness.
\end{assumption}

This working model follows
\citet{pittetal2012,doucetetal2015,sherlocketal2015}.
\citet{schmonetal2021} justify it in a fixed-dimensional asymptotic
framework. We do not assert a particle-filter CLT in growing dimension.
Unlike \citet{deligiannidisetal2018}, we use fresh estimator randomness:
$\rho$ controls only the parameter proposal.

Exponential tilting gives the stationary estimator-error law
\[
 \pi_P(dz_P)=e^{z_P}q_P(dz_P),\qquad
 \pi_P=\N(\sigma_P^2/2,\sigma_P^2).
\]
Thus the reduced stationary target and proposal are
\begin{align}
 \mu_{\rm PM}&=\gamma_c\otimes\mathcal{N}_2(0,\Omega_\omega)\otimes\pi_P,\nonumber\\
 (B',\mathbf U',Z_P')\mid(b,u,z_P)
 &\sim Q_\rho(b,\cdot)\otimes R_{\rho,\sigma,\omega}(u,\cdot)\otimes q_P.
 \label{eq:v13-pmh-experiment}
\end{align}
The block and error proposals are those in \eqref{eq:v21-standard-experiment},
with $Z=\sigma^2/2+\sigma\mathbf1^T\mathbf U$. We augment the current
state by $Z_P$ and draw $Z_P'\sim q_P$ independently at each proposal.
We write $P_{\rho,\sigma,\omega,\sigma_P^2}^{P,G}$ for the resulting MH
kernel and allow the Gaussian-target benchmark $\sigma=0$.

\subsection{Acceptance and the IACT bound}

The log acceptance ratio and acceptance probability are
\begin{equation}
 W_P=(Z'-Z)+(Z_P'-Z_P),\qquad \alpha_P=1\wedge e^{W_P}.
 \label{eq:v13-pmh-ratio}
\end{equation}
At stationarity the retained and fresh estimator errors are independent,
with respective means $\sigma_P^2/2$ and $-\sigma_P^2/2$ and common
variance $\sigma_P^2$. Their contribution adds $\sigma_P^2$ to each of
$\kappa$, $\upsilon$ and $\tau^2$ in \eqref{eq:v23-conditional-W}.
Conditional on the current errors,
\begin{align}
 W_P\mid(u,z_P)&\sim\N\{\mu_P(u,z_P),\tau_P^2\},\nonumber\\
 \mu_P(u,z_P)&=-z_P-\sigma_P^2/2-\kappa
                  -\sigma\mathbf1^T(I-D_\rho)u,\nonumber\\
 \kappa_P&=\kappa+\sigma_P^2,\qquad
  \upsilon_P=\upsilon+\sigma_P^2,\qquad \tau_P^2=\tau^2+\sigma_P^2.
 \label{eq:v13-pmh-conditional}
\end{align}
With the Gaussian acceptance function in
\eqref{eq:v23-gaussian-acceptance},
\begin{equation}
 a_P(u,z_P)=F\{\mu_P(u,z_P),\tau_P\}.
 \label{eq:v13-pmh-acceptance}
\end{equation}
The stationary marginal is
\begin{equation}
 W_P\sim\N(-\kappa_P,2\kappa_P),\qquad
 P_{A,P}=2\Phi\{-\sqrt{\kappa_P/2}\},\qquad \E e^{W_P}=1.
 \label{eq:v13-pmh-marginal}
\end{equation}

Let $A_P(\rho,\sigma,\omega,\sigma_P^2)$ denote the stationary mean of the
reciprocal conditional acceptance probability. With $s_P=\sqrt{\upsilon_P}$,
\begin{equation}
 A_P=\E_{\mathcal{N}_2(0,\Omega_\omega)\otimes\pi_P}\{a_P(\mathbf U,Z_P)^{-1}\}
 =\int_{\R}\frac{\varphi(t)}{F(-\kappa_P+s_Pt,\tau_P)}\,dt,
 \label{eq:v13-pmh-A}
\end{equation}
where $\varphi$ is the standard normal density. Thus $A_P$ requires only
one-dimensional quadrature.

\begin{theorem}[Pseudo-marginal jump-chain bound]
\label{thm:v13-pmh-bound}
In experiment \eqref{eq:v13-pmh-experiment}, for finite $\sigma\geq0$,
$\omega\in[0,1]$, $\sigma_P^2>0$ and $0\leq\rho<1$, every nonzero
$h\in L_0^2(\gamma_c)$ has finite IACT and
\begin{equation}
 \operatorname{IACT}^{P}_h
 \leq\operatorname{IACT}^{P}_{\rm lin}
 \leq\mathcal B^P_0(\rho,\sigma,\omega,\sigma_P^2)
 :=\frac{2A_P}{1-\rho}-1.
 \label{eq:v13-pmh-bound}
\end{equation}
At $\rho=0$ both inequalities are equalities for every such $h$.
For $0<\rho<1$ the second inequality is strict.
\end{theorem}

The proof, including the equality and strictness cases, is in
Appendix~\ref{app:v13-pmh-bound-proof}.

At $\rho=0$ the exact IACT is $2A_P(0,\sigma,\omega,\sigma_P^2)-1$.
Here $\kappa_P=\upsilon_P=\tau_P^2=\sigma^2+\sigma_P^2$, so the integral
in \eqref{eq:v13-pmh-A} depends only on the combined standard deviation
$\sqrt{\sigma^2+\sigma_P^2}$ and is the same for every $\omega$.
Setting $\sigma_P^2=0$ recovers Section~4. When both errors vanish,
the linear-contrast IACT is $(1+\rho)/(1-\rho)$.

\paragraph{Original-chain transfer with a safeguard.}
Use the Section~4 refresh probability $\eta\in(0,1)$ and radial proposal
$s_n$, drawing fresh auxiliaries in both branches and retaining them on
rejection. The refresh is independence MH on the extended state, with
reference and importance weight
\begin{equation}
 \mathsf Q_n^{s}(d\theta,du)=s_n(d\theta)m_{\theta,N_n}(du),\qquad
 w_n^P(\theta,u)=\frac{\pi_n(\theta)}{s_n(\theta)}e^{Z_{P,n}(\theta,u)}.
 \label{eq:v21-pmh-safe-reference}
\end{equation}
Thus parameter-tail control must be supplemented by estimator-weight
control. Uniform fourth moments of $w_n^P$ under $\mathsf Q_n^{s}$ and of
the summary under the extended target, together with stationary
fixed-lag moment convergence, suffice by the coupling argument in
Appendix~\ref{app:v16-safe-transfer}.

\begin{proposition}[IACT convergence under Gaussian log-likelihood noise]
\label{prop:v21-pmh-safe-transfer}
Suppose the fixed-block and tail conditions of Section~\ref{sec:v12-jump-iact}
(Assumptions~\ref{ass:v12-block-regime} and~\ref{ass:v16-convex-core}) hold, with
$\sigma_n\to\sigma\in[0,M]$ and
$\omega_n=V_{1n}/v_n^2\to\omega\in[0,1]$.
Suppose the fresh estimator error has exactly the
parameter-independent law
$\N(-\sigma_{P,n}^2/2,\sigma_{P,n}^2)$, where
$\sigma_{P,n}^2\to\sigma_P^2>0$. For continuous polynomially bounded
$f$ with $\Var_{\gamma_c}f>0$, set
$h_n=f(B_n)-\pi_nf(B_n)$ and $h=f-\gamma_cf$. Then, for fixed $0\leq\rho<1$,
\begin{equation}
 \begin{split}
 \operatorname{IACT}(h_n,P_{n,\rho}^{P,\mathrm{safe}})
 &\longrightarrow\operatorname{IACT}(h,P_{\rho,\sigma,\omega,\sigma_P^2}^{P,G,\eta})\\
 &\leq\frac{\mathcal B_0^P(\rho,\sigma,\omega,\sigma_P^2)+\eta}{1-\eta},
 \end{split}
 \label{eq:v21-pmh-safe-transfer}
\end{equation}
where $P^{P,G,\eta}=(1-\eta)P_\rho^{P,G}+\eta P_0^{P,G}$ mixes the
Gaussian PMH kernels. At $\rho=0$ its IACT is exactly $2A_P-1$.
\end{proposition}

The proof is in Appendix~\ref{app:v21-pmh-safe-transfer}.

\subsection{Joint tuning and a numerical summary}

\begin{figure}[!htbp]
 \centering
 \includegraphics[width=.85\textwidth]{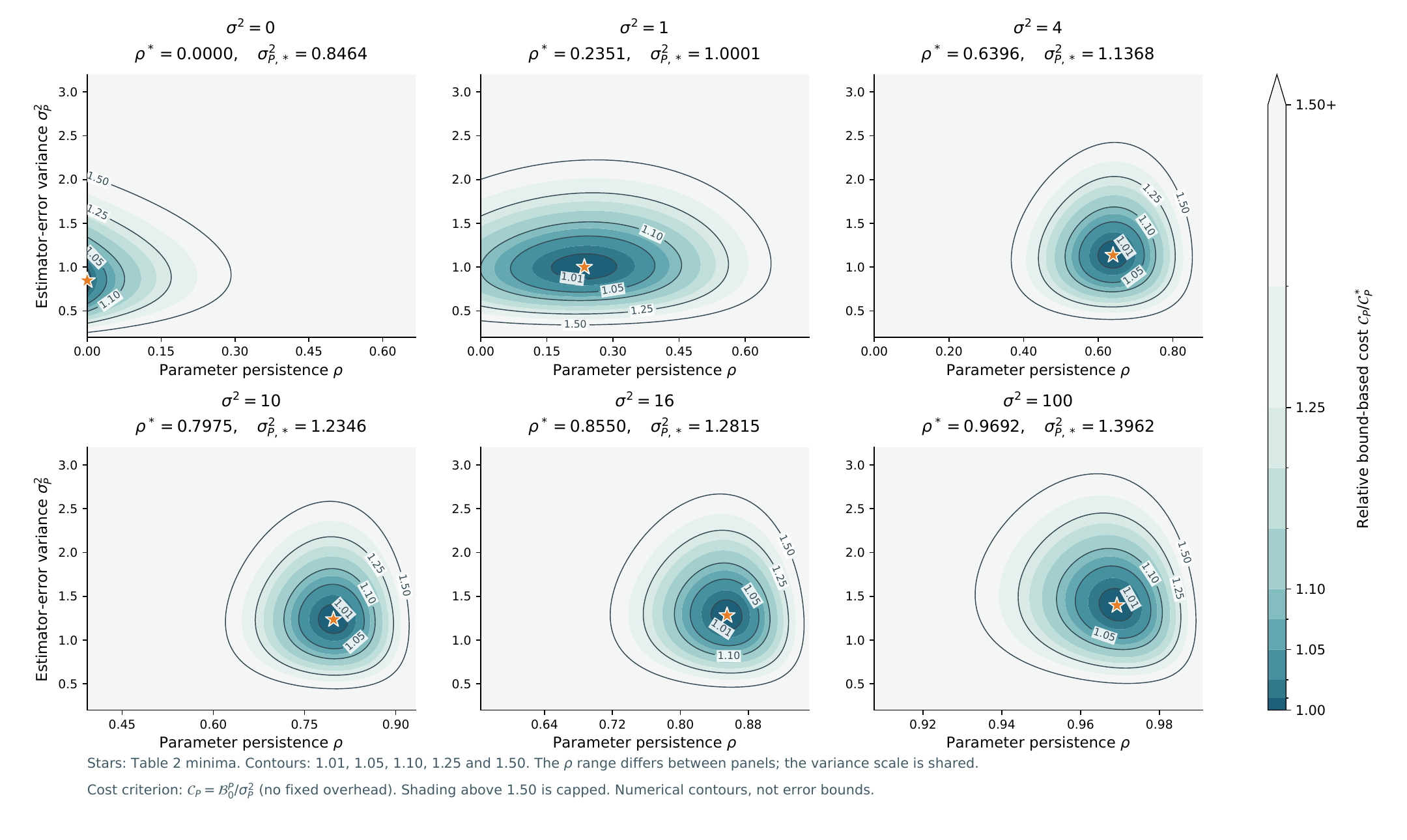}
 \caption{Relative unrefreshed IACT-bound cost, with $\omega=1$,
 $\mathcal C_P(\rho,\sigma_P^2;\sigma)/\mathcal C_P^*$ for the six mismatch
 variances $\sigma^2$ in Table~\ref{tab:v13-pmh-optima}. Stars mark the
 numerical minima. A contour of 1.10 means 10\% higher bound-based cost,
 relative to the minimum.}
 \label{fig:v20-pmh-cost-contours}
\end{figure}

Proposition~\ref{prop:v21-pmh-safe-transfer} gives IACT convergence at
fixed tuning. To choose the particle count $N$, we use the leading-order calibration
$\sigma_P^2\simeq\gamma^2/N$, where $\gamma^2$ depends on the data and
the estimator. For fixed estimated $(\sigma,\omega)$ and cost per iteration
proportional to $N$, we minimise the cost bound in the Gaussian experiment,
\begin{equation}
 \mathcal C_P(\rho,\sigma_P^2;\sigma,\omega)
 =\frac{\mathcal B^P_0(\rho,\sigma,\omega,\sigma_P^2)}{\sigma_P^2},
 \qquad
 (\rho^*,\sigma_{P,*}^2)\in
 \mathop{\rm arg\,min}_{0\leq\rho<1,\ \sigma_P^2>0}\mathcal C_P.
 \label{eq:v13-pmh-cost}
\end{equation}
Table~\ref{tab:v13-pmh-optima} gives the numerical minima of the
unrefreshed cost criterion ($\eta=0$) under the trace approximation
$\omega=1$. Figure~\ref{fig:v20-pmh-cost-contours} shows the cost
relative to each minimum. The two tuning choices interact weakly near the
five interior minima. Raising or lowering $\sigma_{P,*}^2$ by $20\%$
changes the cost-minimising $\rho$ by less than $0.006$ in each case.
Suppressing $\omega$ in numerical formulas
below denotes this specialisation. A pilot showing an appreciable
third-chaos share instead calls for the general scalar integral
\eqref{eq:v13-pmh-A}. For the affine safeguard
bound the cost becomes
\begin{equation}
 \mathcal C_P^{\mathrm{safe}}
 =\frac{\mathcal B_0^P+\eta}{(1-\eta)\sigma_P^2}
 =\frac{\mathcal C_P+\eta/\sigma_P^2}{1-\eta}.
 \label{eq:v21-pmh-safe-cost}
\end{equation}
Its persistence minimiser is unchanged at fixed $\sigma_P^2$, but its
joint minimiser can change.
The $\sigma=0$ benchmark has $\rho^*=0$ and
$\sigma_{P,*}\simeq0.920$ (variance approximately $0.846$), recovering the
exact independent-proposal calculation of \citet{pittetal2012}.

\begin{table}[!htbp]
\centering
\caption{Joint numerical tuning (for $\sigma_P$ and $\rho$) of the cost
criterion based on the pseudo-marginal coarse bound with $\omega=1$.
The columns report
the fixed log-density discrepancy variance $\sigma^2$, parameter persistence,
estimator-error variance, mean acceptance, IACT bound and cost criterion
at the numerical minimiser.}
\label{tab:v13-pmh-optima}
\begin{tabular}{rrrrrr}
\toprule
$\sigma^2$ & $\rho^*$ & $\sigma_{P,*}^2$ & $P_{A,P}$
 & $\mathcal B^P_0$ & $\mathcal C_P$ \\
\midrule
0   & 0.0000 & 0.8464 & 0.5154 & 4.543   & 5.367 \\
1   & 0.2351 & 1.0001 & 0.3475 & 14.308  & 14.307 \\
4   & 0.6396 & 1.1368 & 0.2562 & 40.771  & 35.864 \\
10  & 0.7975 & 1.2346 & 0.2017 & 88.242  & 71.473 \\
16  & 0.8550 & 1.2815 & 0.1796 & 134.700 & 105.112 \\
100 & 0.9692 & 1.3962 & 0.1347 & 780.948 & 559.323 \\
\bottomrule
\end{tabular}
\end{table}

A pilot can estimate $\gamma^2$ from repeated independent likelihood
estimates at several representative fixed parameters and assess noise
homogeneity. Under the working model,
\begin{equation}
 \Var_{\Theta\sim q,\,U\sim m_{\Theta,N}}
 \{\log\widehat f_N(\Theta,U)-\log q(\Theta)\}
 =\sigma^2+\sigma_P^2
 \label{eq:v13-pmh-pilot}
\end{equation}
gives a variance-subtraction estimate of $\sigma^2$. Set
$N^*\simeq\gamma^2/\sigma_{P,*}^2$, compare neighbouring feasible integer
counts, and freeze the tuning choices. Parameter-dependent log-estimator
bias invalidates this simple subtraction identity.

\subsection{State-space illustrations and practical scope}

Appendices~\ref{app:g3-dynamic-logistic} and \ref{app:g4-factor-sv}
give the models, calibration and complete results. For dynamic logistic
regression with $n=4{,}000$ and $d=160$, the setting
$(\rho,N)=(0.6580,3)$ has measured $\sigma_P^2=0.9808$, acceptance
25.04\% and median slope IACT 34.7. The independent-reference estimate
$\widehat\sigma^2=4.3727$ predicts 26.58\% acceptance. A post-hoc midpoint
of reference and posterior variance estimates gives
$\widehat\sigma_{\rm eff}^2=5.0529$, predicting 24.45\% and the Gaussian
IACT upper bound 42.48. This midpoint comparison is descriptive, not
independent validation of the calibration. Increasing $\rho$ to .98
raises acceptance to 47.43\% but also raises median slope IACT to 217.1.
The profiles therefore illustrate why acceptance alone is not a tuning
criterion. Fixed computational overhead is also appreciable: at the
main persistence, recorded CPU cost per effective slope draw is 3.61
seconds at $N=3$ and 3.69 seconds at $N=16$.

The factor-SV example has $n=4{,}000$, $d=199$ and three latent state
coordinates. Six chains at $(\rho,N)=(.85,400)$ give 19.97\% acceptance
and a median coordinate IACT of 87.1, using the within-chain summaries
defined in Appendix~\ref{app:g4-factor-sv}. With $\sigma_P^2=1.36$ and
$\beta_\rho=\rho$, the reference-based estimate of $\sigma^2$ predicts
21.74\% acceptance and an IACT bound of 110.4. The posterior-based
estimate gives 19.46\% and 124.2, respectively
(Table~\ref{tab:sv-theory-main}). Noise variances vary across
posterior locations, and the maximum rank-normalised $\widehat R$ is
1.0355. A separate sweep over $\rho$ measured one-step acceptance.

Both applications use the Gaussian parameter branch. The defensive
mixture inside their particle filter is distinct from the parameter
refresh in \eqref{eq:v21-pmh-safe-reference}. Bounded conditional filter
weights do not verify its uniform extended-weight condition. Accordingly,
the comparisons assess the central Gaussian tuning approximation, not
the full tail-transfer theorem. For a non-log-concave parameter posterior,
the abstract moment criterion in Lemma~\ref{lem:v21-pmh-moment-transfer}
remains applicable, but its verification is model-specific.

\clearpage
\section{Conclusions}
\label{sec:conclusions}

A Laplace approximation can remain useful as a proposal even when an
independent Metropolis sampler based on it mixes poorly. Increasing the
proposal persistence $\rho$ reduces the variation in the log Metropolis
ratio $Z'-Z$, at the cost of a shorter move in the parameters. The IACT
bound gives a practical way to balance these effects. In the Gaussian
experiment under trace dominance, the IACT for an independent proposal
is asymptotic to $2\exp(\sigma^2)$ for large $\sigma$. Minimising the
upper bound $\mathcal B_0$ over $\rho$ gives a bound of approximately
$3.02\sigma^2$ in the same regime.

The analysis allows dependence between parameters as $d$ grows with $n$.
A Gaussian approximation to the log discrepancy and its increment can
describe acceptance even when the posterior remains a positive distance
from its Laplace approximation in total variation. For IACT, rare visits
to regions where the posterior-to-reference density ratio is large also
matter. Under the block and tail conditions of
Section~\ref{sec:v12-jump-iact}, independent refreshes from a heavier-tailed
reference at a fixed positive probability control long holding times. With bounded
log-discrepancy variance, the safeguarded chain has bounded IACT for the
specified fixed-block summaries as $d$ grows, and the Gaussian IACT
approximation is uniform over $0\leq\rho<1$. Under standard product-target
scaling, random-walk Metropolis has a coordinate decorrelation time scale
of order $d$ \citep{sherlocketal2015}.

In the logistic and Poisson regressions, the bound identified a broad range
of persistence values with low empirical IACT. For particle
Metropolis--Hastings, the corresponding cost criterion guides the joint
choice of $\rho$ and the particle count $N$. Both state-space examples used
the Gaussian parameter proposal throughout. In the factor stochastic
volatility example, 199 parameters were updated jointly without estimating
parameter-likelihood gradients during the run, with acceptance close to
20\% and a median estimated coordinate IACT of 87. A matched-cost
comparison with other parameter proposals remains open
(Appendix~\ref{app:g4-factor-sv}).

When accurate gradients are inexpensive, as in many GLMs, Langevin
proposals may yield a lower cost per effective draw. In the ten-parameter
mixture of autoregressive experts studied by
\citet[Section~4.3 and Table~1]{nemethetal2016}, particle random walk
produced more effective draws per minute than particle Langevin using a
score estimator quadratic in the particle count. Their linear-cost
particle Langevin implementation was the most efficient in that example.

A Gaussian variational approximation is also a promising reference. Its effect
on IACT depends on both the variance of $Z$ and the correlation between
$Z$ and $Z'$, and its fitting cost matters for the overall comparison.

After fitting the reference or preconditioner, AR--Laplace and a
preconditioned random walk have comparable proposal costs and require one
new likelihood evaluation or unbiased estimate per iteration. When gradients
are expensive, noisy or unavailable, AR--Laplace offers a simple way to tune
joint moves in all parameters using the estimated variation in the log
posterior-to-reference ratio.

\label{main-text-end}
\clearpage
\appendix
\section{Shared change-of-measure and Gaussian tools}
\label{app:v24-common-tools}

All output dimensions are fixed; the underlying Gaussian dimension may
increase. The bounded-Lipschitz metric is defined in
\eqref{eq:v11-BL-definition}; total variation uses the convention
$\|\mu-\nu\|_{\rm TV}=\sup_A|\mu(A)-\nu(A)|$.

\subsection{Reversible pairs and change of measure}

\begin{lemma}[Reversible-pair identities]
\label{lem:v24-reversible-pair}
Let $\pi$ and $q$ be equivalent probability measures and
$K$ a $q$-reversible kernel.  Put $z=\log(d\pi/dq)$ and
\[
 Q(dx,dy)=q(dx)K(x,dy),\qquad P(dx,dy)=\pi(dx)K(x,dy).
\]
Set $W=z(Y)-z(X)$ and let $P^{\rm R}$ reverse the ordered pair.  Then
\[
 \frac{dP^{\rm R}}{dP}=e^W,\qquad
 \E_P e^W=1,\qquad
 \E_P h(-W)=\E_P\{e^Wh(W)\}.
\]
The last identity holds for non-negative or bounded measurable $h$.
Consequently
\[
 \E_P(1\wedge e^W)=2P(W>0)+P(W=0),\qquad
 \E_P W=-\KL(P\Vert P^{\rm R})
\]
when the divergence is finite. These are unconditional identities; $\E(e^W\mid z(X))=1$ is not implied.
\end{lemma}
\begin{proof}
The symmetric law $Q$ has $dP/dQ=e^{z(X)}$ and
$dP^{\rm R}/dQ=e^{z(Y)}$. Reversing the pair, splitting at $W=0$
and taking logarithms give the assertions.
\end{proof}

\paragraph{Bounded-error transfer.}
If $dP_n=L_n\,dQ_n$, $\E_{Q_n}L_n=1$, $(L_n)$ is uniformly
integrable and $0\le D_n\le C$, truncation gives
\begin{equation}
 \E_{P_n}D_n\le A\E_{Q_n}D_n+
 C\E_{Q_n}\{L_n;L_n>A\},\qquad A>0.
 \label{eq:v24-bounded-transfer}
\end{equation}
Thus $D_n\to0$ in $Q_n$-probability implies
$\E_{P_n}D_n\to0$: first let $n\to\infty$, then $A\to\infty$.
The same bound applies to pair laws tilted through the current state,
uniformly over an index when $\sup\E_{Q_n}D_n\to0$.

\begin{lemma}[Bounded-scale Gaussian tilting]
\label{lem:v24-gaussian-tilt}
Under $Q_n$, suppose
$d_{\rm BL}\{\mathcal L(X_n),\N_k(0,\Sigma_n)\}\to0$, where
$\Sigma_n$ is positive semidefinite and bounded.  Let $t_n$ be bounded,
$R_n\to0$ in $Q_n$-probability, and
\[
 L_n=\exp\{m_n+t_n^TX_n+R_n\},\qquad \E_{Q_n}L_n=1.
\]
If $(L_n)$ is uniformly integrable, then
\[
 m_n+\tfrac12t_n^T\Sigma_nt_n\to0,\qquad
 d_{\rm BL}\{\mathcal L_{P_n}(X_n-\Sigma_nt_n),
                    \N_k(0,\Sigma_n)\}\to0,
 \quad dP_n=L_n\,dQ_n.
\]
Singular covariance limits and vanishing scales are allowed.
\end{lemma}
\begin{proof}
Tightness of $t_n^TX_n+R_n$ and $\E L_n=1$ exclude $m_n\to+\infty$;
uniform integrability excludes $m_n\to-\infty$. Thus $m_n$ is bounded.
On any convergent subsequence $(m_n,t_n,\Sigma_n)\to(m,t,\Sigma)$,
joint convergence and uniform integrability give
$1=e^{m+t^T\Sigma t/2}$ and transfer bounded tests to the Gaussian
tilt $\N_k(\Sigma t,\Sigma)$. The subsequence principle proves both
claims, including singular limits. This argument does not establish
convergence of moments.
\end{proof}

\subsection{Finite Gaussian families and conditioning}

\begin{lemma}[Finite-family Gaussian-chaos limit]
\label{lem:v24-finite-chaos}
Consider a fixed finite collection of first- and third-order Gaussian
integrals $I_1(a_{jn})$ and $I_3(f_{jn})$ on a common, possibly growing,
Gaussian space.  Suppose their variances are bounded and
\[
 \|f_{jn}\otimes_r f_{jn}\|_F\longrightarrow0,\qquad r=1,2.
\]
Then the vector is asymptotically Gaussian in bounded-Lipschitz distance
with its own covariance matrix.  The conclusion remains valid after
bounded deterministic linear maps, with moving or singular covariance
matrices.  In particular it applies to any fixed number of isometric
Gaussian embeddings of the first and third chaoses in
\eqref{eq:v8-Hermite-decomposition}, divided by $v_n$, under
\eqref{eq:v8-no-dominance}.
\end{lemma}
\begin{proof}
Along subsequences with convergent component variances, discard those
vanishing in $L^2$ and apply \citet[Theorem~3]{peccati2007} to the
remaining components, whose kernel norms are bounded below. Restore
the discarded coordinates by $L^2$ coupling; the subsequence principle
and bounded maps give the result. Isometries preserve contractions,
whose decay is verified before \eqref{eq:v14-reference-error}.
\end{proof}

\begin{lemma}[Two replicas imply an integrated conditional limit]
\label{lem:v24-replica-conditional}
Given a sigma-field $\mathcal F_n$, let $X_{n1},X_{n2}$ be conditionally
independent with common conditional law $K_n$.  Let $\mu_n$ be a tight
sequence of probability measures on $\R^k$.  If
\[
 d_{\rm BL}\{\mathcal L(X_{n1},X_{n2}),\mu_n\otimes\mu_n\}\to0,
\]
then $\E d_{\rm BL}(K_n,\mu_n)\to0$.
\end{lemma}
\begin{proof}
Take a subsequence with $\mu_n\Rightarrow\mu$. For bounded Lipschitz
$h$, conditional independence gives
$\E K_n(h)\to\mu(h)$ and
$\E K_n(h)^2=\E\{h(X_{n1})h(X_{n2})\}\to\mu(h)^2$, hence
$K_n(h)\to\mu(h)$ in $L^2$. A finite uniform net for the BL unit ball
on a compact ball, followed by tightness of the marginals, proves the
expected BL convergence. The subsequence argument also gives uniformity
when the hypothesis holds along every index sequence; merely
conditioning a joint weak limit is insufficient.
\end{proof}

\section{Proofs and supplementary material for Section~\ref{sec:normalised-independent-error}}
\label{app:v9-section2-proofs}

This appendix gives the exact change-of-measure identities, the proofs of
the reference and stationary limits, and the additional arguments needed
for shrinking-scale calibration.

\subsection{Exact normalisation and reversible-pair identities}
\label{app:v14-exact-identities}

For the independent stationary pair, Lemma~\ref{lem:v24-reversible-pair}
with $K_n(x,dy)=q_n(dy)$ gives
$\E_{q_n}e^{z_n}=\E_{\pi_n}e^{-z_n}
=\E_{\pi_n\otimes q_n}e^{W_n}=1$ and its fluctuation and acceptance
identities. When finite, $\E_{q_n}z_n=-\KL(q_n\Vert\pi_n)$,
$\E_{\pi_n}z_n=\KL(\pi_n\Vert q_n)$, and independence gives
$\E W_n=-\{\KL(q_n\Vert\pi_n)+\KL(\pi_n\Vert q_n)\}$.

\subsection{The Gaussian-reference limit and a quantitative bound}
\label{app:v9-proof-reference-clt}

\paragraph{Normalisation and metric conventions.}
With the notation of Section~\ref{sec:normalised-independent-error},
define the remainder after the quadratic Laplace term by
\begin{equation}
 R_n(g)=\ell_n(\widehat\theta_n+H_n^{-1/2}g)
       -\ell_n(\widehat\theta_n)+\tfrac12\|g\|^2,
 \label{eq:v8-R-def}
\end{equation}
for $g\in\R^{d_n}$. Assuming $\E|R_n(G_n)|<\infty$, exact centring
and normalisation give
\begin{align}
 S_n&=R_n(G_n)-\E R_n(G_n),\qquad m_n=-\log\E e^{S_n},
 \label{eq:v8-S-K-def}\\
 z_n(\widehat\theta_n+H_n^{-1/2}G_n)&=S_n+m_n,\qquad
 \sigma_n^2=\Var(S_n).
 \label{eq:v8-z-S-K}
\end{align}
This $S_n$ is the centred log error of the main text; exact centring
removes deterministic higher-order contributions without assuming their
uncentred means vanish. The cubic variance \eqref{eq:v8-cubic-variance}
also arises in high-dimensional Laplace analysis
\citep[Lemma~2.11]{katsevich2024}.

For probability measures $\mu,\nu$ on a common Euclidean space, define
\begin{equation}
 d_{\rm BL}(\mu,\nu)
 =\sup_{\substack{\|h\|_\infty\leq1\\{\rm Lip}(h)\leq1}}
       \left|\int h\,d\mu-\int h\,d\nu\right|.
 \label{eq:v11-BL-definition}
\end{equation}
Here $\|h\|_\infty$ is the supremum norm and $\mathrm{Lip}(h)$ the
Lipschitz constant. For random data or design, the reference theorem
holds conditionally in probability when its two error ratios vanish
in probability and $v_n>0$ with probability tending to one.

Let $f_n=\kappa_n/6$, and let $I_j$ denote the Gaussian multiple integral
of order $j$, with $\E I_j(f)^2=j!\lVert f\rVert_F^2$ for symmetric
$f$.  The cubic polynomial has the Hermite decomposition
\begin{equation}
 T_n(G_n)=I_1(D_n/2)+I_3(f_n).
 \label{eq:v8-Hermite-decomposition}
\end{equation}
Orthogonality gives \eqref{eq:v8-cubic-variance}.

For the raw-tensor Gram matrix $M_n$ in
\eqref{eq:v14-cubic-matrix},
\[
 \operatorname{tr}(M_n)=\lVert\kappa_n\rVert_F^2,
 \qquad
 \lVert f_n\otimes_1f_n\rVert_F^2
 =\lVert f_n\otimes_2f_n\rVert_F^2
 =\frac{\operatorname{tr}(M_n^2)}{36^2}.
\]
These identities follow by summing the paired tensor indices, or by
viewing $\kappa_n$ as a matrix with rows indexed by $i$ and columns
indexed by $(j,k)$. Since
\[
 \lambda_{\max}(M_n)^2\leq\operatorname{tr}(M_n^2)
 \leq\lambda_{\max}(M_n)\operatorname{tr}(M_n),
 \qquad \operatorname{tr}(M_n)\leq6v_n^2,
\]
condition \eqref{eq:v8-no-dominance} is equivalent to
$\lVert f_n\otimes_r f_n\rVert_F/v_n^2\to0$, $r=1,2$.

The Gram-matrix condition \eqref{eq:v8-no-dominance} is rotation invariant
and holds automatically when $V_{3n}/v_n^2\to0$, since
$\lambda_{\max}(M_n)\le6V_{3n}$.
Coordinatewise small influence alone does not imply this condition.

We prove the reference theorem through a quantitative bound that also
controls the interaction between the linear and cubic terms.  Define
the Wasserstein distance by
$d_W(X,Y)=\sup_{{\rm Lip}(h)\leq1}|\E h(X)-\E h(Y)|$ for variables
with finite first moments.  If $v_n,\sigma_n>0$, put
\[
 \epsilon_n=\frac{\lVert S_n-T_n\rVert_2}{v_n},
 \qquad a_n=\frac{\lambda_{\max}(M_n)}{v_n^2}.
\]
Then
\begin{equation}
 d_W\{S_n/\sigma_n,\N(0,1)\}
 \leq2\epsilon_n+\sqrt{\frac{11}{3}a_n}.
 \label{eq:v14-reference-error}
\end{equation}

\begin{proof}[Proof of Theorem~\ref{thm:v8-reference-clt} and
\eqref{eq:v14-reference-error}]
First, $|\sigma_n-v_n|\leq\|S_n-T_n\|_2=o(v_n)$, so
$\sigma_n>0$ eventually and $\sigma_n/v_n\to1$.
Suppress $n$.  For the Gaussian Ornstein--Uhlenbeck generator
$\mathcal L=\Delta-g^T\nabla$, set
$F=T/v$ and $U=(T+D^TG)/(3v)$.  Decomposition
\eqref{eq:v8-Hermite-decomposition} gives $-\mathcal L U=F$.
Gaussian integration by parts therefore gives
$\E\{F\psi(F)\}=\E\{\psi'(F)\Gamma\}$ with
$\Gamma=\nabla F^T\nabla U$ and $\E\Gamma=1$.
The usual Gaussian Stein bound is
$d_W(F,\N(0,1))\leq\E|1-\Gamma|
\leq\sqrt{\Var(\Gamma)}$ \citep{nourdinpeccati2012}.

Write $C_{jk}=\sum_a\kappa_{ajk}D_a$.  The Gaussian product formula,
applied to $\partial_aT=\frac12\sum_{jk}\kappa_{ajk}G_jG_k$, gives
\[
 \Gamma-1=
 \frac{I_4\{\operatorname{sym}(\kappa\otimes_1\kappa)\}}{12v^2}
 +\frac{I_2(M+C)}{3v^2}.
\]
In particular the mixed term $C$ cannot be discarded merely because the
first and third chaoses in $T$ are orthogonal.  Orthogonality between
orders two and four, contraction identities, and
$\lVert M+C\rVert_F^2\leq2\lVert M\rVert_F^2+2\lVert C\rVert_F^2$
give
\begin{align*}
 \Var(\Gamma)
 &\leq\frac{(11/18)\operatorname{tr}(M^2)+(4/9)D^TMD}{v^4}\\
 &\leq\frac{\lambda_{\max}(M)}{v^4}
       \left\{\frac{11}{18}\lVert\kappa\rVert_F^2
                        +\frac49\lVert D\rVert^2\right\}
 \leq\frac{11}{3}\frac{\lambda_{\max}(M)}{v^2}.
\end{align*}
Finally,
\[
 \E\left|\frac{S}{\sigma}-\frac{T}{v}\right|
 \leq\frac{|\sigma-v|}{v}\frac{\E|S|}{\sigma}
      +\frac{\E|S-T|}{v}
 \leq2\epsilon.
\]
The triangle inequality proves \eqref{eq:v14-reference-error}; its
right-hand side vanishes under the theorem's assumptions.  This proves
the centred CLT without an upper bound on $v_n$.
\end{proof}

\subsection{Equivalent forms of overlap}
\label{app:v9-proof-overlap}

For $L_n=d\pi_n/dq_n$, stationary-scale overlap is equivalent to
contiguity of $\pi_n$ with respect to $q_n$: $q_n(A_n)\to0$ implies
$\pi_n(A_n)\to0$ for every sequence of measurable sets $A_n$.
Indeed, $\pi_n(A_n)\le Cq_n(A_n)+\E_{q_n}\{L_n;L_n>C\}$ proves one
direction. Failure of uniform integrability supplies $C_j\to\infty$
and $n_j\to\infty$ with $\pi_{n_j}(L_{n_j}>C_j)$ bounded away from
zero while $q_{n_j}(L_{n_j}>C_j)\le1/C_j\to0$, proving the converse.

\subsection{Proof of the independent-proposal Gaussian experiment}
\label{app:v9-proof-independent-experiment}

\begin{proposition}[Bounded-scale independence experiment]
\label{prop:independent-bounded-scale}
Suppose $0<\sigma_n\le M<\infty$, $(z_n-m_n)/\sigma_n\Rightarrow\N(0,1)$
under $q_n$, and stationary-scale overlap holds. Then
$m_n+\sigma_n^2/2\to0$, and for independent standard normal $G',G$,
\begin{equation}
 \left(\frac{Z_n'-m_n}{\sigma_n},
       \frac{Z_n-m_n-\sigma_n^2}{\sigma_n}\right)
 \Longrightarrow(G',G).
 \label{eq:v8-joint-independent-limit}
\end{equation}
Consequently $(W_n+\sigma_n^2)/(\sqrt2\,\sigma_n)\Rightarrow\N(0,1)$.
No convergence of $\sigma_n$ is required; in particular
$\sigma_n\to0$ is allowed.
\end{proposition}

\begin{proof}[Proof of Proposition~\ref{prop:independent-bounded-scale}]
For $Y_n=(z_n-m_n)/\sigma_n$, the exact likelihood ratio is
$L_n=\exp\{m_n+\sigma_nY_n\}$.
Lemma~\ref{lem:v24-gaussian-tilt}, with $X_n=Y_n$, $\Sigma_n=1$ and
$t_n=\sigma_n$, gives the calibration and
$Y_n-\sigma_n\Rightarrow\N(0,1)$ under $\pi_n$.
Independence gives \eqref{eq:v8-joint-independent-limit}; subtraction
and division by $\sqrt2$ give the $W_n$ limit.
\end{proof}

If $\sigma_n\to0$, the proposition gives $z_n\to0$ in $q_n$-probability,
so bounded convergence in probability yields
\[
 \lVert\pi_n-q_n\rVert_{\rm TV}
 =\E_{q_n}(1-e^{z_n})_+\longrightarrow0.
\]

\paragraph{Conditional and marginal acceptance.}
\begin{proof}[Proof of Corollary~\ref{cor:v21-independent-acceptance}]
Use the Gaussian acceptance formulas in \citet[Lemma~3]{pittetal2012} and
\citet[Corollary~3]{doucetetal2015}. Put
$\mu_n=\mathcal L\{(Z_n'-m_n)/\sigma_n\}$ and
$\delta_n=m_n+\sigma_n^2/2$. Under
Proposition~\ref{prop:independent-bounded-scale}, bounded-Lipschitz
convergence and the 1-Lipschitz function $w\mapsto1\wedge e^w$ give
\[
 \sup_z|a_n(z)-a_{\sigma_n}(z)|
 \le(1\vee M)d_{\rm BL}(\mu_n,\N(0,1))+|\delta_n|\to0.
\]
The same argument applied to
$x\mapsto1\wedge e^{-\sigma_n^2+\sqrt2\sigma_nx}$ and the $W_n$ limit following from
\eqref{eq:v8-joint-independent-limit} proves the marginal claim,
including when $\sigma_n\to0$.
\end{proof}

\subsection{Location calibration}
\label{app:v14-calibration}
\label{app:v9-proof-W-moments}

\begin{remark}[Half-variance centring]
\label{rem:v8-location-calibration}
\label{cor:v8-marginal-calibration}
Under Proposition~\ref{prop:independent-bounded-scale}, if
$\sigma_n\to\sigma>0$, the centres $m_n$ and $m_n+\sigma_n^2$
may be replaced by $-\sigma_n^2/2$ and $\sigma_n^2/2$, as in
Theorem~\ref{thm:v8-independent-experiment}. When $\sigma_n\to0$,
retain the exact $m_n$ unless the additional calibration condition
\begin{equation}
 \Delta_n:=\frac{m_n+\sigma_n^2/2}{\sigma_n}\longrightarrow0
 \label{eq:v8-minimal-calibration}
\end{equation}
holds. Under this condition the same replacements follow by Slutsky's
theorem. Reference weak convergence alone does not establish
stationary-scale overlap: exponential tilting can amplify rare tails.
Even with overlap, shrinking-scale centring requires
\eqref{eq:v8-minimal-calibration}, and convergence of means or
variances requires separate moment control.
\end{remark}

\subsection{Dimension and the log-error scale}
\label{app:v14-dimension-proofs}

Let $\tau_{3,n}=\sup_{\|u\|=\|v\|=\|w\|=1}|\kappa_n[u,v,w]|$
and put $c_{3,n}=\sqrt n\,\tau_{3,n}$; this rescaled norm records the
local third-derivative geometry.  Since
$\|\kappa_n[e_i,e_j,\cdot]\|\leq\tau_{3,n}$ for each pair of basis
vectors and $\|D_n\|\leq d_n\tau_{3,n}$, the variance identity gives
\begin{equation}
 v_n^2\leq\frac5{12}d_n^2\tau_{3,n}^2
       =\frac5{12}\frac{c_{3,n}^2d_n^2}{n}.
 \label{eq:v8-cubic-operator-bound}
\end{equation}
If $v_n>0$ eventually and \eqref{eq:v8-centred-remainder} holds, then
$|\sigma_n-v_n|\leq\|S_n-T_n\|_2=o(v_n)$, so the same upper bound
holds for $\sigma_n^2$ up to a factor $1+o(1)$.
Thus bounded $c_{3,n}d_n/\sqrt n$ ensures bounded $\sigma_n$, while
$c_{3,n}d_n/\sqrt n\to0$ ensures $\sigma_n\to0$.
In particular, when $c_{3,n}=O(1)$, $d_n=O(\sqrt n)$ is sufficient for
bounded error and $d_n=o(\sqrt n)$ gives vanishing error.

These are sufficient upper bounds, not necessary dimension thresholds;
a positive limiting error scale requires additional lower control.
The no-dominance and overlap conditions must still be checked separately.
For related Laplace bounds and expansions, see
\citet{katsevich2024,katsevich2025,katsevichkatsevich2026}.

\section{Proofs and supplementary material for
Section~\ref{sec:v10-rho-log-error}}
\label{app:v10-section3-proofs}

Put $\mathsf Q_{n,\rho}(dx,dy)=q_n(dx)K_{n,\rho}(x,dy)$ and
$\mathsf P_{n,\rho}(dx,dy)=\pi_n(dx)K_{n,\rho}(x,dy)$.
\label{app:v10-rho-exact-proof}
Reference reversibility and
$d\mathsf P_{n,\rho}/d\mathsf Q_{n,\rho}=e^{z_n(x)}$ allow
Lemma~\ref{lem:v24-reversible-pair} to apply with $W=W_{n,\rho}$:
$\E_{\mathsf P_{n,\rho}}e^{W_{n,\rho}}=1$ and
$p_{A,n}(\rho)=\E_{\mathsf P_{n,\rho}}(1\wedge e^{W_{n,\rho}})$.
The GLM verification is in Appendix~\ref{app:v10-rho-glm-verification}.

\subsection{Sobolev regularity and scalar conditional convergence}
\label{app:v15-sobolev-conditional-proof}

Throughout this subsection $0\leq\rho<1$ is fixed. All derivatives are
with respect to whitened Gaussian coordinates, norms use the corresponding
standard Gaussian measure, and matrix and tensor derivatives use Frobenius norms.

\begin{assumption}[Second-derivative remainder bound]
\label{ass:v15-sobolev-remainder} For $r_n(g)=S_n(g)-T_n(g)$, 
\begin{equation}
r_n\in W^{2,2}(\gamma_{d_n}),\qquad \|\nabla^2r_n\|_{L^2(F)}=O(v_n).
\label{eq:v15-hessian-remainder}
\end{equation}
Here $W^{2,2}$ means that the function and its first two weak derivatives
are square integrable, and $F$ denotes the Frobenius norm.
\end{assumption}

Together with $\|r_n\|_2=o(v_n)$, this implies $\|\nabla r_n\|_2=o(v_n)$. It
is an analytical regularity condition, not a requirement to evaluate
derivatives at each MCMC step.

\begin{theorem}[Conditional law given the scalar error]
\label{thm:v15-scalar-conditional} Under Proposition~\ref%
{prop:v10-reference-persistence} and Assumption~\ref%
{ass:v15-sobolev-remainder}, the reference-pair convergence strengthens to
total variation: 
\begin{equation}
d_{\mathrm{TV}}\!\left[ \mathcal{L}_{q_nK_{n,\rho}}(\mathcal{Y}_n,\mathcal{Y}%
^{\prime}_n), \mathcal{N}_2\{0,\Sigma(\beta_n(\rho))\}\right]%
\longrightarrow0.  \label{eq:v15-reference-pair-TV}
\end{equation}
Here $d_{\mathrm{TV}}(\mu,\nu)=\sup_A|\mu(A)-\nu(A)|$. If stationary-scale
overlap also holds, then 
\begin{equation}
\begin{split}
\int d_{\mathrm{TV}}\bigg[ \mathcal{L}\left(\frac{W_n}{\sigma_n}\,\middle%
|\,Z_n=z\right), \mathcal{N}\left\{-(1-\beta_n(\rho))\frac{z-m_n}{\sigma_n},
1-\beta_n(\rho)^2\right\}\bigg]\, \mathcal{L}_{\pi_n}(Z_n)(dz)%
\longrightarrow0.
\end{split}
\label{eq:v15-scalar-conditional-TV}
\end{equation}
\end{theorem}

\paragraph{Gradient stability.}
For a Gaussian Hermite expansion with squared chaos norms $u_k$,
Parseval and differentiation give $\|r\|_2^2=\sum_k u_k$,
$\|\nabla r\|_2^2=\sum_k k u_k$ and
$\|\nabla^2r\|_2^2=\sum_k k(k-1)u_k$.
If $r_n\in W^{2,2}$, $\|r_n\|_2=o(v_n)$ and
$\|\nabla^2r_n\|_2=O(v_n)$, put
$x=\|\nabla r_n\|_2/v_n$, $e=\|r_n\|_2/v_n$ and
$h=\|\nabla^2r_n\|_2/v_n$.
Cauchy--Schwarz gives $x^2\le e\sqrt{h^2+x^2}$, hence
$x^2\le e^2+eh\to0$ and
\begin{equation}
 \|\nabla r_n\|_2=o(v_n).
 \label{eq:v15-gradient-remainder}
\end{equation}

We next give the regularization argument used to obtain total variation.
It is stated for a fixed output dimension; the dimension of the
underlying Gaussian vector may grow.  Related localized regularization
arguments are developed by \citet{ballyetal2019}; we give the required
special case explicitly.

\begin{lemma}[A localized Gaussian regularization argument]
\label{lem:v15-TV-regularization}
Let $F_n:\mathbb R^{m_n}\to\mathbb R^k$ have uniformly bounded
$W^{2,2}(\gamma_{m_n})$ norms, with fixed $k$.  Suppose
\[
 DF_n(DF_n)^T-Q_n\to0\quad\hbox{in probability},
\]
where the eigenvalues of the deterministic matrices $Q_n$ belong to a
fixed compact subset of $(0,\infty)$.  If
$d_{\rm BL}\{\mathcal L(F_n),\N_k(0,\Sigma_n)\}\to0$ and the
eigenvalues of $\Sigma_n$ are similarly bounded and bounded away from
zero, then the same convergence holds in total variation.
\end{lemma}
\begin{proof}
Write $J_n=DF_n$ and $G_n=J_nJ_n^T$. Choose a smooth cutoff
$\chi_n$ equal to one near $Q_n$, supported in a fixed compact set of
positive-definite matrices, with uniform derivative bounds. Then
$\E(1-\chi_n(G_n))\to0$. Set
\[
 V_{n,i}=\chi_n(G_n)\sum_j(G_n^{-1})_{ij}DF_{n,j},
\]
extending the cutoff inverse smoothly by zero. On its support the
inverse and $\|J_n\|_F^2=\operatorname{tr}(G_n)$ are bounded.
The Sobolev chain rule and Gaussian integration by parts, extended by
closure, therefore give
\[
 \E\{\delta(V_{n,i})^2\}
 \le\E\|V_{n,i}\|^2+\E\|DV_{n,i}\|_F^2\le C.
\]
Here $\delta$ is Gaussian divergence; $C$ depends on the fixed output
dimension, spectral bounds and Sobolev bounds, not on $m_n$.
For smooth bounded $h$,
$\E\{\chi_n(G_n)\partial_i h(F_n+tu)\}
=\E\{h(F_n+tu)\delta(V_{n,i})\}$.
Integration along $0\le t\le1$ yields
\[
 \left|\E\chi_n(G_n)\{h(F_n+u)-h(F_n)\}\right|
 \le C\|u\|\|h\|_\infty.
\]
Convolve $h$ with a smooth compactly supported probability density at
bandwidth $\epsilon$.
Removing the cutoff costs $o(1)\|h\|_\infty$; the preceding bound gives
regularization error $C\epsilon\|h\|_\infty$, and the smoothed test has
Lipschitz constant at most $C\|h\|_\infty/\epsilon$.
The comparison Gaussians have the same regularization bound uniformly,
so
\[
 d_{\rm TV}\{\mathcal L(F_n),\N_k(0,\Sigma_n)\}
 \le o(1)+C\epsilon+
 \frac C\epsilon d_{\rm BL}\{\mathcal L(F_n),\N_k(0,\Sigma_n)\}.
\]
Smooth bounded tests determine total variation for finite Borel measures.
Let $n\to\infty$, then $\epsilon\downarrow0$.
\end{proof}

\begin{proof}[Proof of Theorem~\ref{thm:v15-scalar-conditional}]
Let $P_n=(T_n(G),T_n(G'_{\rho}))/v_n$ and
$\omega_n=V_{1n}/v_n^2$.  Its derivative Gram matrix, with derivatives
taken in the joint Gaussian vector $(G,\varepsilon)$, has expectation
\begin{equation}
 Q_n=\begin{pmatrix}
 \omega_n+3(1-\omega_n)&\rho\omega_n+3\rho^3(1-\omega_n)\\
 \rho\omega_n+3\rho^3(1-\omega_n)&\omega_n+3(1-\omega_n)
 \end{pmatrix}.
 \label{eq:v15-derivative-Gram}
\end{equation}
The factor $3$ comes from the third-chaos component. The smallest
eigenvalue of $Q_n$ is at least $1-\rho$, and its largest is at most $6$.

The Gaussian product formula, as in Appendix B, gives a universal
constant $C$ such that
\[
 \Var\{\|\nabla T_n\|^2/v_n^2\}
 \le C\frac{\operatorname{tr}(M_n^2)+D_n^TM_nD_n}{v_n^4}
 \le C\frac{\lambda_{\max}(M_n)}{v_n^2}.
\]
For the off-diagonal entry, polarize using $T_n(G)\pm T_n(G'_\rho)$.
For $x\in\mathbb R^{d_n}$ define the isometries into $\mathbb R^{2d_n}$
by $Jx=(x,0)$ and $J_\rho x=(\rho x,\sqrt{1-\rho^2}\,x)$.
The corresponding tensors $\kappa_\pm=J^{\otimes3}\kappa_n
\pm J_\rho^{\otimes3}\kappa_n$ have Gram-matrix norm at most
$4\lambda_{\max}(M_n)$, tensor norm at most $2\|\kappa_n\|_F$
and trace norm at most $2\|D_n\|$.  Applying the same bound yields
\begin{equation}
 \E\|DP_n(DP_n)^T-Q_n\|_F^2
 \le C\lambda_{\max}(M_n)/v_n^2\to0.
 \label{eq:v15-Gram-concentration}
\end{equation}

Put $F_n=(S_n(G),S_n(G'_\rho))/\sigma_n$.
Assumption~\ref{ass:v15-sobolev-remainder} and
\eqref{eq:v15-gradient-remainder} give
$\|D(F_n-P_n)\|_2\to0$.  The reference-scale equivalence and the
polynomial identities
\[
 \E\|\nabla T_n\|^2=V_{1n}+3V_{3n},\qquad
 \E\|\nabla^2T_n\|_F^2=6V_{3n}
\]
show that $F_n$ has uniformly bounded $W^{2,2}$ norms.  Cauchy--Schwarz
then transfers \eqref{eq:v15-Gram-concentration} to its derivative
Gram matrix in probability.  Reference-pair weak convergence and
Lemma~\ref{lem:v15-TV-regularization} prove
\eqref{eq:v15-reference-pair-TV}.

For probability kernels on standard Borel spaces, if
$P(dx,dy)=\mu(dx)P_x(dy)$ and $Q(dx,dy)=\nu(dx)Q_x(dy)$, then
\begin{equation}
 \int d_{\rm TV}(P_x,Q_x)\mu(dx)
 =d_{\rm TV}(P,\mu Q)
 \le d_{\rm TV}(P,Q)+d_{\rm TV}(\mu,\nu)
 \le2d_{\rm TV}(P,Q).
 \label{eq:v15-TV-disintegration}
\end{equation}
Apply this with the Gaussian conditional kernel
$Q_y=\N(\beta_n(\rho)y,1-\beta_n(\rho)^2)$.  This proves the
reference scalar-conditional assertion.  Since $d\pi_n=e^{Z_n}dq_n$,
\begin{equation}
 \pi_n(d\theta\mid Z_n=z)=q_n(d\theta\mid Z_n=z)
 \quad\hbox{for almost every }z,
 \label{eq:v10-level-set-tilt}
\end{equation}
and the pair-law tilt, measurable given $Z_n$, leaves the conditional
proposal unchanged. Its total-variation error is at most one, and overlap
transfers its expectation by \eqref{eq:v24-bounded-transfer}, with $C=1$.
Subtracting the current $Y_n$ proves
\eqref{eq:v15-scalar-conditional-TV}.  Translation and nonzero scaling
preserve total variation exactly.  This proof is for fixed $\rho<1$;
its regularization constants are not asserted uniform as $\rho\uparrow1$.
\end{proof}

\subsection{Trace dominance and uniform full-state approximation}
\label{app:v10-trace-conditional-proof}

Put $a_n=D_n/2$, $s_\rho=\sqrt{1-\rho^2}$ and
\begin{equation}
 \delta_n=(C_{3n}+r_n)/\sigma_n,\qquad
 b_n=\|\delta_n\|_2\to0,\qquad
 \tau_n=\|a_n\|/\sigma_n\to1.
 \label{eq:v10-delta-tau}
\end{equation}
Trace dominance and the one-point remainder bound give these limits.
For $E_n=a_n^T\varepsilon/\|a_n\|\sim\N(0,1)$ independent of $G$,
the exact decomposition is
\begin{equation}
 Y_n(G'_\rho)=\rho Y_n(G)+s_\rho\tau_nE_n
                   +\delta_n(G'_\rho)-\rho\delta_n(G).
 \label{eq:v10-exact-conditional-decomposition}
\end{equation}
Let $D_{n,\rho}(g)$ be the conditional BL distance of $Y_n(G'_\rho)$
given $G=g$ from $\N\{\rho Y_n(g),1-\rho^2\}$.
The reference coupling error is at most
$(1+\rho)b_n+s_\rho\sqrt{2/\pi}|\tau_n-1|$.
Write $\Omega(A)=\sup_n\E_{q_n}\{L_n;L_n>A\}$.
Truncating the bounded coupling error before the variance correction
gives, for $A\ge1$,
\begin{equation}
 \sup_{0\le\rho<1}\E_{\pi_n}D_{n,\rho}
 \le2Ab_n+2\Omega(A)+\sqrt{2/\pi}|\tau_n-1|.
 \label{eq:v10-pi-kernel-bound}
\end{equation}
First take $n\to\infty$, then $A\to\infty$.
Subtracting the current $Y_n$ proves the uniform full-state claim;
averaging over its level sets proves the scalar version. No derivative
assumption or division by the vanishing innovation scale is used.

\subsection{Acceptance and its qualifications}
\label{app:v10-conditional-acceptance-proof}

For $X\sim\N(\mu,\tau^2)$, $\tau>0$, the Gaussian identity
\begin{equation}
 \E(1\wedge e^X)=\Phi(\mu/\tau)
       +e^{\mu+\tau^2/2}\Phi\{-(\mu+\tau^2)/\tau\}
 \label{eq:v10-normal-acceptance-identity}
\end{equation}
is \citet[Lemma~3(i)]{pittetal2012}, with
$(z',\sigma)=(-\mu,\tau)$ in their shifted convention;
see also \citet[Corollary~3]{doucetetal2015}.
Substitute $\mu=-s(1-b)(u+s)$ and $\tau=s\sqrt{1-b^2}$ to obtain
\eqref{eq:v10-conditional-acceptance}; $a_{b,0}=1$ follows by continuity.
The stationary Gaussian log ratio, with mean
$-(1-\beta_n(\rho))\sigma_n^2$ and variance
$2(1-\beta_n(\rho))\sigma_n^2$, gives
$2\Phi\{-\sigma_n\sqrt{(1-\beta_n(\rho))/2}\}$.
For every sequence $\rho_n\in[0,1]$,
Lemma~\ref{lem:v24-finite-chaos} applies to the moving isometric
embeddings of the two reference states. Both endpoints have law $q_n$,
so the $L^2$ remainder and $\sigma_n/v_n\to1$ transfer the Gaussian
approximation to their exact standardized errors. The exact tilt is
$L_n=\exp\{m_n+\sigma_nY_n(G)\}$.
Lemma~\ref{lem:v24-gaussian-tilt}, with tilt $(\sigma_n,0)^T$,
then gives the stationary approximation, also for singular covariance
limits and shrinking $\sigma_n$. The sequence principle yields
\[
 \sup_{0\le\rho<1}d_{\rm BL}\!\left[
 \mathcal L_{\pi_nK_{n,\rho}}(U_n,Q_n'),
 \N_2\{0,\Sigma(\beta_n(\rho))\}\right]\longrightarrow0.
\]
Exactly, $W_{n,\rho}=\sigma_n(Q_n'-U_n)
-(1-\beta_n(\rho))\sigma_n^2$.
As a function of $(U_n,Q_n')$, its acceptance is bounded by one and
Lipschitz with constant at most $\sqrt2M$. The preceding approximation
therefore proves uniform marginal acceptance convergence, without a
gradient remainder condition or trace dominance.
The scalar-conditional assertion follows from the integrated TV bound
of Theorem~\ref{thm:v15-scalar-conditional}.
For the trace full-state assertion use its conditional BL coupling:
$v\mapsto1\wedge e^{\sigma_nv}$ is bounded and has Lipschitz constant
at most $M$. This proves Corollary~\ref{cor:v10-rho-acceptance}.

\section{Gaussian-prior generalised linear models}
\label{app:v8-glm-verification}
\label{app:v10-rho-glm-verification}
\label{app:v10-glm-rho}

Consider independent canonical observations with log likelihood
$\sum_i\{y_ix_i^T\theta-b(x_i^T\theta)+c(y_i)\}$ and prior
$\N(\mu_{0,n},\Lambda_n^{-1})$, $\Lambda_n\succ0$. Assume a proper
posterior, $b\in C^4(\R)$, and fixed constants such that
\begin{equation}
 b''>0,\qquad |b'''|\le C_3b'',\qquad |b''''|\le C_4b''.
 \label{eq:v14-glm-relative-derivatives}
\end{equation}
Logistic and Poisson regression satisfy these bounds with $C_3=C_4=1$;
Poisson derivatives need not be bounded. At the posterior mode, put
$a_i=H_n^{-1/2}x_i$, $\widehat\eta_i=x_i^T\widehat\theta_n$,
$\omega_i=b''(\widehat\eta_i)$,
$\zeta_i=b'''(\widehat\eta_i)/\omega_i$, $h_i=\|a_i\|^2$,
$h_*=\max_i h_i$, and $c_{ij}=a_i^Ta_j$. With $A_n$ having columns
$\sqrt{\omega_i}a_i$, the Gaussian prior gives
\begin{equation}
 A_nA_n^T+H_n^{-1/2}\Lambda_nH_n^{-1/2}=I,\qquad
 \|A_n\|_{\rm op}\le1,\qquad \sum_i\omega_i h_i\le d_n.
 \label{eq:v14-glm-frame}
\end{equation}
The cubic tensor, its trace and variance components are
\begin{equation}
 \begin{gathered}
 \kappa_n=-\sum_i b'''(\widehat\eta_i)a_i^{\otimes3},\qquad
 D_n=-\sum_i b'''(\widehat\eta_i)h_i a_i,\\
 T_n=C_{1n}+C_{3n},\quad C_{1n}(G)=D_n^TG/2,\quad
 V_{1n}=\|D_n\|^2/4,\quad V_{3n}=\|\kappa_n\|_F^2/6,\quad
 v_n^2=V_{1n}+V_{3n}.
 \end{gathered}
 \label{eq:v8-app-variances}
\end{equation}

\subsection{Reference and conditional limits}

\begin{lemma}[Weighted-frame and Sobolev bounds]
\label{lem:v14-glm-frame-remainder}
\label{lem:v15-glm-sobolev}
For the exact centred remainder $r_n=S_n-T_n$, if $h_*\le h_0<\infty$,
then, for every fixed $p\ge2$,
\begin{equation}
 \begin{split}
 \lambda_{\max}(M_n)&\le C_3^2h_*,\\
 \|r_n\|_2^2+\|\nabla r_n\|_p^2+\|\nabla^2r_n\|_{p,F}^2
 &\le C_p\sum_i\omega_i h_i^3\le C_ph_*^2d_n.
 \end{split}
 \label{eq:v14-glm-remainder-bound}
\end{equation}
The derivatives are whitened Gaussian Sobolev derivatives; constants
depend only on $p,h_0,C_3,C_4$.
\end{lemma}
\begin{proof}
Write $\zeta_i=b'''(\widehat\eta_i)/\omega_i$. For a unit vector $u$,
$\kappa_n[u,\cdot,\cdot]=-A_n\operatorname{diag}(\zeta_i a_i^Tu)A_n^T$,
whose squared Frobenius norm is at most
$\sum_i\omega_i h_i\zeta_i^2(a_i^Tu)^2\le C_3^2h_*$.
For $t_i=a_i^TG$, let $u_i(t)$ and $v_i(t)$ be the Taylor remainders
of $b'(\widehat\eta_i+t)$ through degree two and
$b''(\widehat\eta_i+t)$ through degree one, respectively, divided by
$\omega_i$. The relative derivative bounds give
\[
 \begin{gathered}
 |u_i(t)|\le C_4|t|^3e^{C_3|t|}/6,\qquad
 |v_i(t)|\le C_4t^2e^{C_3|t|}/2,\\
 \nabla r_n=-\sum_i\omega_i a_i u_i(t_i),\qquad
 \nabla^2r_n=-A_n\operatorname{diag}(v_i(t_i))A_n^T.
 \end{gathered}
\]
The frame inequality bounds their squared norms by
$\sum_i\omega_i u_i(t_i)^2$ and
$\sum_i\omega_i h_i v_i(t_i)^2$. Since $t_i\sim\N(0,h_i)$,
$\|u_i(t_i)\|_p\le C_p'h_i^{3/2}$ and
$\|v_i(t_i)\|_p\le C_p'h_i$ uniformly for $h_i\le h_0$.
Minkowski in $L^{p/2}$ proves the derivative bounds; Gaussian
Poincar\'e proves the centred remainder bound. These Gaussian
integrability bounds also justify the Sobolev derivatives.
\end{proof}

\begin{proposition}[Gaussian-prior GLM reference limit]
\label{prop:v14-glm-reference}
If $v_n>0$ eventually, $h_*$ is bounded,
$h_*/v_n^2\to0$ and $v_n^{-2}\sum_i\omega_i h_i^3\to0$, then
$\sigma_n/v_n\to1$ and $(Z_n'-m_n)/\sigma_n\Rightarrow\N(0,1)$.
For $d_n\to\infty$, $d_n/n\to0$, $h_*=O(d_n/n)$ and
$v_n^2\asymp d_n^2/n$, the $1$-Wasserstein error is
$O\{d_n^{-1/2}+\sqrt{d_n/n}\}$.
\end{proposition}
\begin{proof}
The lemma verifies the no-dominance and centred-remainder conditions;
apply Theorem~\ref{thm:v8-reference-clt} and
\eqref{eq:v14-reference-error}.
\end{proof}
The same bounds give $\|\nabla r_n\|_2+\|\nabla^2r_n\|_2=o(v_n)$.
They supply the reference and Sobolev hypotheses of the general
Section~\ref{sec:v10-rho-log-error} results; their remaining bounded-scale,
overlap and, where required, variance-share hypotheses are unchanged.
No trace dominance is needed for the general correlated experiment.
The nonzero cubic scale is essential: at a symmetric logistic mode it
can vanish, while Gaussian linear regression is exactly Gaussian.

\subsection{Overlap and fixed-block loading}

\begin{lemma}[Convex-core overlap]
\label{lem:v14-convex-core-overlap}
Let $d_n\to\infty$ and $\pi_n^G=c_n\phi_{d_n}e^{R_n}$ be proper,
where $R_n(u)=\|u\|^2/2-\mathcal V_n(u)$,
$\mathcal V_n$ is globally convex and $\mathcal V_n(0)=0$.
For fixed $L>1$, suppose differentiability near
$B_n=\{\|u\|\le L\sqrt{d_n}\}$ and
$\sup_{B_n}\|\nabla R_n\|\le K<\infty$.
Then $\pi_n^G(B_n^c)\to0$ and $\pi_n^G/\phi_{d_n}$ is uniformly
integrable under $\phi_{d_n}$.
\end{lemma}
\begin{proof}
Lemma~\ref{lem:v24-convex-radial} gives both conclusions under exactly
these hypotheses, through its radial moment bound and H\"older's
inequality; no Gaussian-weight moment assumption is required.
\end{proof}

\begin{proposition}[Sufficient conditions for overlap in GLMs]
\label{prop:v14-glm-overlap}
If $d_n\to\infty$, $d_n^2/n=O(1)$, $h_*=O(d_n/n)$ and
\begin{equation}
 D_{3,n}^{\rm abs}:=\sup_{\|v\|=1}\sum_i\omega_i|a_i^Tv|^3
 =O(n^{-1/2}),
 \label{eq:v14-glm-D3}
\end{equation}
then stationary-scale overlap holds. Adding
$v_n^2\asymp d_n^2/n$ verifies the bounded-scale reference and
stationary experiments without trace dominance.
\end{proposition}
\begin{proof}
The whitened negative log posterior is convex. Weighted H\"older
and integration of its Hessian give
\[
 \|\nabla R_n(u)\|\le
 \tfrac12C_3D_{3,n}^{\rm abs}\|u\|^2
                     e^{C_3\sqrt{h_*}\|u\|}.
\]
This is bounded on $B_n$; apply the preceding lemma and reference
proposition. The Gaussian prior also supplies the finite-$n$ Gaussian
envelope required by Assumption~\ref{ass:v16-convex-core}.
\end{proof}
A sufficient raw-design condition is $H_n\succeq cnI$ and
$\sup_{\|u\|=1}n^{-1}\sum_i\omega_i|x_i^Tu|^3=O(1)$, with fixed
$c>0$. Logistic weights are bounded; Poisson requires these weights
or a bound on them. Balanced leverage alone does not establish
\eqref{eq:v14-glm-D3}.

\begin{remark}[Trace dominance under the same design conditions]
\label{rem:glm-overlap-trace}
Under Proposition~\ref{prop:v14-glm-overlap}, $V_{3n}=O(d_n^{3/2}/n)$.
If $v_n^2\asymp d_n^2/n$, or if $\liminf_n\sigma_n>0$, then
$1-\omega_n=O(d_n^{-1/2})$ and $\beta_n(\rho)\to\rho$ uniformly on $[0,1)$.
\end{remark}
\begin{proof}
Expand the tensor norm in \eqref{eq:v8-app-variances}. Since
$|\zeta_i|\le C_3$, applying \eqref{eq:v14-glm-D3} in each direction
$a_i/\|a_i\|$ with $a_i\ne0$ gives
\[
 6V_{3n}\le C_3^2\sum_{i,j}\omega_i\omega_j|c_{ij}|^3
 \le C_3^2 D_{3,n}^{\rm abs}\sum_i\omega_i h_i^{3/2}
 \le C_3^2 D_{3,n}^{\rm abs}\sqrt{h_*}\,d_n
 =O(d_n^{3/2}/n).
\]
Dividing by $v_n^2\asymp d_n^2/n$ gives the stated rate.
Alternatively, \eqref{eq:v14-glm-remainder-bound} gives
$|\sigma_n-v_n|\le\|r_n\|_2=O(d_n^{3/2}/n)=O(d_n^{-1/2})$,
since $d_n^2/n=O(1)$. Thus $\liminf_n\sigma_n>0$ bounds $v_n$ away
from zero and gives the same rate for $V_{3n}/v_n^2=1-\omega_n$.
Finally, $\rho-\beta_n(\rho)=(\rho-\rho^3)(1-\omega_n)$.
\end{proof}

\paragraph{Fixed-block loading.}
\label{app:v12-block-glm}
For the block matrix $C_n$, the separate condition is
$\|C_nD_n\|/(2\sigma_n)\to0$, using the explicit $D_n$ above.
Neither fixed block dimension, balanced leverage nor trace dominance
implies it. Under the other hypotheses of the safeguarded IACT transfer
in Appendix~\ref{app:v16-safe-transfer}, uniformly bounded fourth moments
of $\pi_n/s_n$ under $s_n$ and of the centred summaries under $\pi_n$
suffice to give a summable bound on the stationary autocovariances.

\subsection{Checking trace dominance from the fitted design}
\label{app:v21-glm-trace-design}

Put $\mathsf F_n=A_nA_n^T$, $t_n=\operatorname{tr}(\mathsf F_n)$ and
$\mu_n=\max_{i\ne j}|c_{ij}|$.
\begin{proposition}[Fitted-design sufficient conditions]
\label{prop:v21-glm-trace-design}
Suppose $d_n\to\infty$, $d_n/n\to0$, $\max_i|\zeta_i|\le K$,
and, for fixed constants and $\varepsilon_n\to0$,
\begin{equation}
 \begin{gathered}
 t_n\asymp d_n,\quad h_*=O(d_n/n),\quad
 \sum_i\omega_i^2=O(n),\quad
 \mu_n=O\{(d_n/n)\varepsilon_n\},\\
 (v_n^\star)^TH_nv_n^\star=O(n),\qquad
 \left|\sum_i\omega_i\zeta_i h_i x_i^Tv_n^\star\right|\ge cd_n
 \quad\text{for some }v_n^\star\ne0,\ c>0.
 \end{gathered}
 \label{eq:v21-trace-design-rates}
\end{equation}
Then $V_{1n}\asymp v_n^2\asymp d_n^2/n$ and
$V_{3n}/V_{1n}=O(d_n/n+\varepsilon_n)\to0$.
\end{proposition}
\begin{proof}
Expand the cubic tensor norm, separating diagonal terms and using
$|c_{ij}|^3\le\mu_nc_{ij}^2$ off the diagonal. Since
$\sum_{ij}\omega_i\omega_jc_{ij}^2
=\operatorname{tr}(\mathsf F_n^2)\le t_n$,
\[
 \|\kappa_n\|_F^2\le K^2\{h_*^3\sum_i\omega_i^2+\mu_nt_n\},
 \qquad
 \|D_n\|^2\ge
 \frac{\{\sum_i\omega_i\zeta_i h_i x_i^Tv_n^\star\}^2}
 {(v_n^\star)^TH_nv_n^\star}.
\]
The frame bound also gives $\|D_n\|^2\le K^2h_*t_n$.
The displayed rates and \eqref{eq:v8-app-variances} prove the result.
\end{proof}

\paragraph{Poisson with an intercept.}
Retain all the geometric rates above. Here $\zeta_i=1$; if
$x_i^Te_0=1$ and $(\Lambda_n)_{00}=O(n)$, take $v_n^\star=e_0$.
The numerator before squaring is $t_n\asymp d_n$, and
$e_0^TH_ne_0=\sum_i\omega_i+(\Lambda_n)_{00}=O(n)$ by the
squared-weight bound. Fitted means need not be bounded.

\paragraph{Logistic with a fitted signal.}
Retain the geometric rates, assume no offsets and a centred Gaussian
prior. For Bernoulli logistic regression,
$\zeta_i=-\tanh(\widehat\eta_i/2)$ and
$\sum_i\omega_i^2\le n/16$.
If fixed $a,b>0$ satisfy
$\sum_{i:|\widehat\eta_i|\ge a}\omega_i h_i\ge bt_n$,
take $v_n^\star=\widehat\theta_n$. The absolute numerator is at least
$bt_na\tanh(a/2)$, while the score equation and
$|s|e^{-|s|}\le1/e$, $s^2e^{-|s|}\le4/e^2$ give
$\widehat\theta_n^TH_n\widehat\theta_n\le(1/e+4/e^2)n$.
This requires a nonvanishing fitted signal, not a common predictor sign.
For example, a fitted design with $\mu_n=O\{\sqrt{d_n\log n}/n\}$
gives the ratio bound $O\{d_n/n+\sqrt{\log n/d_n}\}$.

For random data or design, the same proofs give conditional limits in
probability when the fitted-design conditions hold in probability, with
the upper constants and the reciprocals of the positive lower constants
bounded in probability. Uniformity permits tuning based on the data and
fixed before the chain is run. At shrinking scales, conditional locations
retain the exact $m_n$ unless separate calibration is available.

\section{Proofs and computations for Section~\ref{sec:v12-jump-iact}}
\label{app:v12-section4-proofs}

The fixed-block and Gaussian jump-chain arguments are given first.
The radial tail bounds then give the moment estimates for weights and block summaries
used in the coupling proof of actual IACT convergence. The final
subsection gives endpoint and continuity checks for the safeguarded bounds.

For the proofs, write $\gamma_c=\mathcal N_c(0,I_c)$ and
$\mathsf G_\omega=\mathcal N_2(0,\Omega_\omega)$, where
$\Omega_\omega=\operatorname{diag}(\omega,1-\omega)$. The variance-share
vector is $\mathbf p_\omega=(\omega,1-\omega)^T$. Gaussian laws are
understood on their support, including at $\omega=0$ or $1$. For a
probability measure $\nu$, write $\nu(f)=\int f\,d\nu$.

\subsection{Fixed blocks and full-state transitions}
\label{app:v12-block-proof}

Retain the coordinates in \eqref{eq:v12-block-definition} and
\eqref{eq:v23-error-coordinates}.  For $\sigma\geq0$ define
\begin{equation}
 R_{\rho,\sigma,\omega}(u,\cdot)
 =\N_2\{D_\rho u-\sigma(I_2-D_\rho)\mathbf p_\omega,
                      \Omega_\omega(I_2-D_\rho^2)\}.
 \label{eq:v23-general-error-transition}
\end{equation}
Singular Gaussian laws are understood on their support.

\begin{proposition}[Block and full-state proposal limits]
\label{prop:v12-block-limit}
Under Assumption~\ref{ass:v12-block-regime},
\begin{equation}
 d_{\rm BL}\{\mathcal L_{\pi_n}(B_n,\mathbf U_n),
                   \gamma_c\otimes\mathsf G_{\omega_n}\}\longrightarrow0.
 \label{eq:v12-block-joint}
\end{equation}
For $B_n'=C_nG'_{n,\rho}$ and
$\mathbf U_n'=\mathbf U_n(\Theta'_{n,\rho})$, put
$\mathcal K^*_{n,\rho}(\theta)
=\N_c\{\rho B_n(\theta),(1-\rho^2)I_c\}
 \otimes R_{\rho,v_n,\omega_n}\{\mathbf U_n(\theta),\cdot\}$.
Then
\begin{equation}
 \sup_{0\leq\rho\leq1}\int d_{\rm BL}\!\left[
 \mathcal L\{(B_n',\mathbf U_n')\mid\Theta_n=\theta\},
 \mathcal K^*_{n,\rho}(\theta)\right]\pi_n(d\theta)\longrightarrow0.
 \label{eq:v12-block-kernel}
\end{equation}
Replacing $W_{n,\rho}$ by $v_n\mathbf1^T(\mathbf U_n'-\mathbf U_n)$
in the acceptance probability gives a vanishing stationary mean absolute
error, uniformly in $\rho$. These assertions allow moving $\omega_n$
and include the identity proposal at $\rho=1$.
\end{proposition}

\begin{proof}
Put $a_n=D_n/2$, $r_n=S_n-T_n$ and
$\mathbf A_n=(C_{1n},C_{3n})^T/v_n$.
The remainder condition gives $\|r_n\|_2=o(v_n)$,
$\sigma_n/v_n\to1$ and $\mathbf U_n=\mathbf A_n-v_n\mathbf p_{\omega_n}$.
Under $q_n$, $B_n\sim\gamma_c$ and
\begin{equation}
 \Var(\mathbf A_n)=\Omega_{\omega_n},\qquad
 \Cov(B_n,\mathbf A_n)=(C_na_n/v_n,\ 0).
 \label{eq:v12-block-reference-covariance}
\end{equation}
Block loading and Lemma~\ref{lem:v24-finite-chaos} give the joint
reference approximation $\gamma_c\otimes\mathsf G_{\omega_n}$,
including vanishing variance shares. The exact tilt is
$L_n=\exp\{m_n+v_n\mathbf1^T\mathbf A_n+r_n\}$.
Since $v_n$ is bounded and $r_n=o_{q_n}(1)$, overlap and
Lemma~\ref{lem:v24-gaussian-tilt} shift $\mathbf A_n$ by
$v_n\mathbf p_{\omega_n}$ and leave the block unchanged. They also give
$m_n+\sigma_n^2/2\to0$, with no calibration after division by
$\sigma_n$. This proves \eqref{eq:v12-block-joint}.

\label{app:v12-block-kernel-proof}
For the conditional assertion, draw independent
$\varepsilon_1,\varepsilon_2\sim\gamma_{d_n}$ given $G$ and put
$G'_j=\rho G+\sqrt{1-\rho^2}\varepsilon_j$. The residuals
\begin{equation}
 \mathcal R_{n,j}=
 \begin{pmatrix}
 C_n(G'_j-\rho G)\\
 \{C_{1n}(G'_j)-\rho C_{1n}(G)\}/v_n\\
 \{C_{3n}(G'_j)-\rho^3C_{3n}(G)\}/v_n
 \end{pmatrix},\qquad j=1,2,
 \label{eq:v12-block-proposal-decomposition}
\end{equation}
are conditionally iid with mean zero by the OU Hermite eigenvalues,
so their cross-replica covariance is zero. Within each replica the
only block--error covariance is $(1-\rho^2)C_na_n/v_n=o(1)$.
The diagonal blocks give $\Xi_{\rho,\omega_n}$, where
$\Xi_{\rho,\omega}=\diag\{(1-\rho^2)I_c,\Omega_\omega(I_2-D_\rho^2)\}$.

For any convergent sequence $(\rho_n,\omega_n)\to(r,\omega)$,
Lemma~\ref{lem:v24-finite-chaos} on the threefold Gaussian space
gives independent limiting residuals
$\N_{c+2}(0,\Xi_{r,\omega})$. Their second moments are at most $c+1$.
Lemma~\ref{lem:v24-replica-conditional}, Gaussian covariance continuity
and compactness therefore give
\begin{equation}
 \sup_{\rho\in[0,1]}E_{q_n}
 d_{\rm BL}\{\mathcal L(\mathcal R_{n,1}\mid G),
                       \N_{c+2}(0,\Xi_{\rho,\omega_n})\}\to0.
 \label{eq:v12-block-reference-kernel-bound}
\end{equation}
Translate by the predictable part and use
the bound~\eqref{eq:v24-bounded-transfer} to obtain
\eqref{eq:v12-block-kernel}. This includes singular boundaries
without dividing by $\sqrt{1-\rho^2}$.

Exactly,
$W_{n,\rho}=v_n\mathbf1^T(\mathbf U_n'-\mathbf U_n)
+r_n(G'_\rho)-r_n(G)$.
Since $a(x)=1\wedge e^x$ is $1$-Lipschitz and both proposal endpoints
have law $q_n$ under the reference, the reference expectation of
$|a(W_{n,\rho})-a\{v_n\mathbf1^T(\mathbf U_n'-\mathbf U_n)\}|$
is at most $2\|r_n\|_2=o(1)$, uniformly in $\rho$.
The discrepancy is bounded by one, so the same overlap transfer gives
\begin{equation}
 \sup_{\rho\in[0,1]}E_{\pi_nK_{n,\rho}}
 |a(W_{n,\rho})-a\{v_n\mathbf1^T(\mathbf U_n'-\mathbf U_n)\}|
 \longrightarrow0.
 \label{eq:v23-block-acceptance-error}
\end{equation}
Both errors vanish at $\rho=1$.
\end{proof}

\subsection{Shrinking error and path approximation}
\label{app:v12-block-subcritical}

If $\sigma_n\to0$, Appendix~\ref{app:v9-proof-independent-experiment}
gives $\|\pi_n-q_n\|_{\rm TV}=E_{q_n}(1-L_n)_+\to0$.
Reference reversibility then gives, uniformly in $\rho$,
\begin{equation}
 E_{\pi_nK_{n,\rho}}(1-\alpha)
 =\|\pi_nK_{n,\rho}-(\pi_nK_{n,\rho})^{\rm R}\|_{\rm TV}
 \le2\|\pi_n-q_n\|_{\rm TV}\to0.
 \label{eq:v12-subcritical-rejection}
\end{equation}
\label{app:v12-block-finite-horizons}
For $k$ steps, couple the initial $\pi_n$ and $q_n$ draws maximally
and share the Gaussian proposals until the first rejection. The stationary
path and its accept-all counterpart then differ with probability at most
$(1+2k)\|\pi_n-q_n\|_{\rm TV}$. With a refresh, first replace $J_n^s$
by Gaussian independence MH. Lemma~\ref{lem:v24-imh-perturbation} and
stationarity give a path total variation cost at most
$4k\eta\|s_n-q_n\|_{\rm TV}$. The same rejection bound applies to the
Gaussian mixture with common branch choices. Thus every fixed block path
has the accept-all approximation without the loading condition. Loading
is still needed for independence from the normalised error.
The uniform moment and covariance bounds in
Appendix~\ref{app:v16-safe-transfer} then give the block-only IACT limit
for the safeguarded chain and the summaries of Theorem~\ref{thm:v16-safe-iact}.

\subsection{The Gaussian jump experiment and its bound hierarchy}
\label{app:v21-jump-statements}

Consider the unrefreshed Gaussian kernel \eqref{eq:v21-standard-experiment}
with target $\gamma_c\otimes\mathsf G_\omega$ and proposal
$Q_\rho\otimes R_{\rho,\sigma,\omega}$. Take $\sigma>0$, $0\le\rho<1$ and
$0\le\omega\le1$, working on the error support when $\omega=0$ or $1$.
Under $\mathsf G_\omega$, $z(u)=\sigma^2/2+\sigma\mathbf1^Tu$ has law
$\pi_Z=\N(\sigma^2/2,\sigma^2)$. Both blocks are accepted with probability
$\alpha(u,u')=1\wedge e^{z(u')-z(u)}$. Define
\begin{equation}
 a(u)=\int R_{\rho,\sigma,\omega}(u,du')\alpha(u,u'),\qquad
 P_A=\mathsf G_\omega(a)=2\Phi(-\sqrt{\kappa/2}),
 \label{eq:v12-acceptance-definitions}
\end{equation}
where $\kappa$ is given in \eqref{eq:v23-conditional-W}. At accepted moves
the kernel is $Q_\rho\otimes J$ and its stationary law is
$\gamma_c\otimes\widetilde{\mathsf G}_\omega$, where
\begin{equation}
 J(u,du')=\frac{R_{\rho,\sigma,\omega}(u,du')\alpha(u,u')}{a(u)},\qquad
 \widetilde{\mathsf G}_\omega(du)=\frac{a(u)}{P_A}\mathsf G_\omega(du).
 \label{eq:v12-jump-factorisation}
\end{equation}
Use $r=1/a$, $A=\mathsf G_\omega(r)$ and $\phi_k$ as in
\eqref{eq:v21-main-jump-identity}. For nonzero $h\in L_0^2(\gamma_c)$,
$c_{h,k}=\langle h,Q_\rho^k h\rangle_{\gamma_c}/\gamma_c(h^2)$
is the block correlation after $k$ accepted moves.

\begin{theorem}[Gaussian jump-chain representation]
\label{thm:v12-jump-iact}
For finite $\sigma>0$, $0\leq\rho<1$ and every $\omega\in[0,1]$,
$A$ and the attempted-chain
IACT are finite, and
\begin{equation}
 \operatorname{IACT}_h
 =2A\left(1+\sum_{k\geq1}c_{h,k}\phi_k\right)-1,\qquad
 0\leq c_{h,k}\leq\rho^k.
 \label{eq:v12-iact-identity}
\end{equation}
Linear contrasts have $c_{h,k}=\rho^k$ and maximise IACT over these
block summaries.  The jump kernel $J$ is positive and reversible, and
there is a probability measure $e_r$ on $[0,1]$ such that
\begin{equation}
 \phi_k=\int\lambda^ke_r(d\lambda)\downarrow\frac1{P_AA},\qquad
 \operatorname{IACT}_{\rm lin}
 =2A\int\frac{e_r(d\lambda)}{1-\rho\lambda}-1.
 \label{eq:v12-spectral-identity}
\end{equation}
\end{theorem}

\begin{corollary}[Independence case and bound hierarchy]
\label{cor:v12-iact-bounds}
At $\rho=0$, every nonzero $h\in L_0^2(\gamma_c)$ has
\begin{equation}
 \operatorname{IACT}_h(0,\sigma)=2A_{0,\sigma}-1.
 \label{eq:v12-imh-exact}
\end{equation}
For $0\leq\rho<1$, define
\begin{align}
 \mathcal B_0(\rho,\sigma,\omega)&=\frac{2A}{1-\rho}-1,\nonumber\\
 \mathcal B_m(\rho,\sigma,\omega)
 &=2A\left\{\sum_{k=0}^{m-1}\rho^k\phi_k
       +\frac{\rho^m\phi_m}{1-\rho}\right\}-1,\qquad m\geq1.
 \label{eq:v12-bound-hierarchy}
\end{align}
Then
\begin{equation}
 \operatorname{IACT}_h\leq\operatorname{IACT}_{\rm lin}
 \leq\mathcal B_m\leq\mathcal B_{m-1}\leq\mathcal B_0,\qquad
 \mathcal B_m\downarrow\operatorname{IACT}_{\rm lin}.
 \label{eq:v12-bound-order}
\end{equation}
All bounds are exact at $\rho=0$.  At $\sigma=0$, their continuous
extensions are $\mathcal B_m(\rho,0,\omega)=(1+\rho)/(1-\rho)$.
\end{corollary}

Two-argument quantities denote the scalar case $\omega=1$;
$A_{0,\sigma,\omega}=A_{0,\sigma}$ for every $\omega$.

\subsection{A product-kernel lemma}
\label{app:v12-jump-properties}

The argument also applies to pseudo-marginal errors. General jump-chain
variance identities are given by \citet[Proposition~2]{doucetetal2015} and
\citet[Theorem~1]{deligiannidislee2018}.
Take an error reference $g$, target $\nu(dx)=L(x)g(dx)$ with $L>0$,
and positive $g$-reversible proposal $R$. Write
\[
 \begin{gathered}
 \alpha(x,y)=1\wedge\frac{L(y)}{L(x)},\quad
 \mathsf C(x,dy)=R(x,dy)\alpha(x,y),\\
 a=\mathsf C1,\quad J=\mathsf C/a,\quad
 P_A=\nu(a),\quad \widetilde\nu(dx)=\frac{\nu(dx)a(x)}{P_A}.
 \end{gathered}
\]
Assume $a>0$ $\nu$-almost surely and $A=\nu(a^{-1})<\infty$.
With $Q_\rho$ proposed independently of the error transition, the full
Metropolis kernel on $\gamma_c\otimes\nu$ is
\begin{equation}
 P=Q_\rho\otimes\mathsf C+M_{1-a},\qquad
 \widetilde P=Q_\rho\otimes J,\qquad r=a^{-1},
 \label{eq:v12-product-P-proof}
\end{equation}
where $M_f$ denotes multiplication by $f$ on the error coordinate.

\begin{lemma}[Product-kernel bounds]
\label{lem:v24-product-bounds}
The kernel $J$ is positive and reversible on $L^2(\widetilde\nu)$.
For $0\leq\lambda<1$, set
\begin{equation}
 T_\lambda=M_{1-a}+\lambda\mathsf C,\qquad
 S_\lambda=\sum_{k\geq0}\langle1,T_\lambda^k1\rangle_\nu.
 \label{eq:v12-Tlambda}
\end{equation}
Then, without presupposing IACT finiteness,
\begin{equation}
 S_\lambda=P_A\sum_{j\geq0}\lambda^j
                   \langle r,J^jr\rangle_{\widetilde\nu}
 \leq\frac{A}{1-\lambda}<\infty.
 \label{eq:v12-sector-resolvent}
\end{equation}
For $0\leq\rho<1$ and a nonzero $h\in L_0^2(\gamma_c)$ with normalised Hermite weights
$w_\ell=\|h_\ell\|_{\gamma_c}^2/\|h\|_{\gamma_c}^2$,
\begin{equation}
 \operatorname{IACT}(h,P)
 =2\sum_{\ell\geq1}w_\ell S_{\rho^\ell}-1
 =2A\sum_{k\geq0}c_{h,k}\phi_k-1
 \leq\frac{2A}{1-\rho}-1,
 \label{eq:v12-finite-IF-first}
\end{equation}
where $c_{h,k}=\sum_{\ell\geq1}w_\ell\rho^{\ell k}$ and
$\phi_k=\langle r,J^kr\rangle_{\widetilde\nu}/\widetilde\nu(r^2)$.

Suppose a second accepted sub-Markov kernel $\mathsf C_0$, symmetric
for the same error target, has $0<a_0=\mathsf C_01\leq1$ and
$\nu(a_0^{-1})<\infty$. Mix $P$ with
$P_0=Q_0\otimes\mathsf C_0+M_{1-a_0}$, with probability $\eta$ for
$P_0$. For $0<\eta\leq1$ and $0\leq\rho\leq1$,
\begin{equation}
 \operatorname{IACT}\{h,(1-\eta)P+\eta P_0\}
 \leq2\nu\!\left[\{(1-\eta)(1-\rho)a+\eta a_0\}^{-1}\right]-1.
 \label{eq:v24-generic-mixed-bound}
\end{equation}
For $\rho<1$ and $\eta<1$, it also satisfies
\begin{equation}
 \operatorname{IACT}\{h,(1-\eta)P+\eta P_0\}
 \leq\frac{\operatorname{IACT}(h,P)+\eta}{1-\eta}.
 \label{eq:v24-generic-affine-bound}
\end{equation}
At $\eta=0$, \eqref{eq:v24-generic-mixed-bound} holds for $\rho<1$.
\end{lemma}

\begin{proof}
The accepted flow
\begin{equation}
 \nu(dx)\mathsf C(x,dy)
 =g(dx)R(x,dy)\min\{L(x),L(y)\}
 \label{eq:v12-accepted-flow-proof}
\end{equation}
is symmetric. Layer-cake gives, for bounded $f$,
\[
 P_A\langle f,Jf\rangle_{\widetilde\nu}
 =\int_0^\infty
 \langle f\mathbf1_{\{L>t\}},R(f\mathbf1_{\{L>t\}})\rangle_g\,dt\ge0.
\]
Absolute integrability follows from the bound $\|f\|_\infty^2P_A$.
By density $J$ and $\mathsf C$ are positive on their respective $L^2$
spaces, so $T_\lambda$ is a positive self-adjoint contraction.

Start at an ordinary stationary iteration, $X_0\sim\nu$, and let $N_t$
count acceptances in the first $t$ proposals ($N_0=0$, $0^0=1$).
Weighting each acceptance by $\lambda$ gives
$E_\nu[\lambda^{N_t}]=\langle1,T_\lambda^t1\rangle_\nu$.
The error $X_j$ after $j$ acceptances follows the jump kernel $J$;
the next holding time is geometric with mean $r(X_j)$. Grouping by $N_t$
and applying Tonelli gives
\[
 S_\lambda=\sum_{j\geq0}\lambda^j\nu(J^jr),\qquad
 \nu(J^jr)=P_A\langle r,J^jr\rangle_{\widetilde\nu}\le A.
\]
The inequality uses Markov contraction and $\widetilde\nu(r^2)=A/P_A$.
This proves \eqref{eq:v12-sector-resolvent}, including finiteness.

Given the acceptance history, the block has taken $N_t$ steps of
$Q_\rho$ with independent Gaussian innovations. Its conditional correlation
on Hermite degree $\ell$ is $(\rho^\ell)^{N_t}$, so orthogonality gives
\begin{equation}
 \frac{\langle h,P^th\rangle_{\gamma_c\otimes\nu}}{\gamma_c(h^2)}
 =\sum_{\ell\ge1}w_\ell E_\nu[(\rho^\ell)^{N_t}]
 =\sum_{\ell\ge1}w_\ell\langle1,T_{\rho^\ell}^t1\rangle_\nu.
 \label{eq:v12-sector-covariance}
\end{equation}
Sum the nonnegative terms over $t$ and apply \eqref{eq:v12-sector-resolvent}
to obtain \eqref{eq:v12-finite-IF-first}.

In the mixture an accepted independent block draw annihilates every
nonconstant Hermite degree. Its sector operator, also allowing $\lambda=1$, is
\begin{equation}
 \begin{split}
 T_{\eta,\lambda}&=M_{1-(1-\eta)a-\eta a_0}+(1-\eta)\lambda\mathsf C,\\
 d_{\eta,\lambda}&=(1-\eta)(1-\lambda)a+\eta a_0.
 \end{split}
 \label{eq:v16-safe-sector}
\end{equation}
This is a positive self-adjoint contraction. For any such $T$, the spectral
theorem applied to $(I-T+\epsilon I)^{-1}$ as $\epsilon\downarrow0$ gives
\begin{equation}
 \sum_{k\ge0}\langle\psi,T^k\psi\rangle
 =\sup_f\{2\langle\psi,f\rangle-\langle f,(I-T)f\rangle\}.
 \label{eq:v12-variational-resolvent}
\end{equation}
Symmetry of the accepted flow gives
\[
 \langle f,(M_a-\mathsf C)f\rangle_\nu
 =\tfrac12\int\nu(dx)\mathsf C(x,dy)\{f(x)-f(y)\}^2\ge0 .
\]
It follows that
\begin{equation}
 I-T_{\eta,\lambda}
 =M_{d_{\eta,\lambda}}+(1-\eta)\lambda(M_a-\mathsf C)
 \ge M_{d_{\eta,\lambda}}.
 \label{eq:v16-safe-sector-form}
\end{equation}
Pointwise completion of the square in
\eqref{eq:v12-variational-resolvent} gives
\begin{equation}
 S_{\eta,\lambda}:=\sum_{k\ge0}\langle1,T_{\eta,\lambda}^k1\rangle_\nu
 \le\nu(d_{\eta,\lambda}^{-1})<\infty.
 \label{eq:v16-safe-sector-resolvent}
\end{equation}
Indeed $d_{\eta,\lambda}^{-1}\le(\eta a_0)^{-1}$ for $\eta>0$,
and $d_{0,\lambda}^{-1}=r/(1-\lambda)$ for $\lambda<1$.
Summing over degrees with $\rho^\ell\le\rho$ gives \eqref{eq:v24-generic-mixed-bound}.
Also $I-T_{\eta,\lambda}=(1-\eta)(I-T_\lambda)+\eta M_{a_0}
\ge(1-\eta)(I-T_\lambda)$. Rescaling the variational test gives
$S_{\eta,\lambda}\le S_\lambda/(1-\eta)$ for $\eta,\lambda<1$ and hence
\eqref{eq:v24-generic-affine-bound}.
\end{proof}

\subsection{Proofs of the Gaussian representation and hierarchy}
\label{app:v12-iact-proof}
\label{app:v12-bound-proof}

Apply Lemma~\ref{lem:v24-product-bounds} with
$g=\nu_{\sigma,\omega}$, $\nu=\mathsf G_\omega$ and $L=e^z$.
Here $R_\rho=R_{\sqrt\rho}^2$ is positive, and the positive accepted
density on the error support makes $J$ irreducible. Write
$d_\rho=(1-\rho,1-\rho^3)^T$. Restricting the standard Gaussian
innovation in $W=-\kappa-\sigma d_\rho^Tu+\tau\varepsilon$ to
$\varepsilon\ge0$ gives
\begin{equation}
 a(u)\ge\tfrac12e^{-(\kappa+\sigma d_\rho^Tu)_+},\qquad
 a(u)^{-p}\le2^pe^{p(\kappa+\sigma d_\rho^Tu)_+},\quad p>0.
 \label{eq:v12-inverse-a-envelope}
\end{equation}
For $\sigma\le M$ and $u=\Omega_\omega^{1/2}v$, $v\sim\N_2(0,I_2)$,
the last bound is at most $2^pe^{pM^2+pM(|v_1|+|v_3|)}$. Thus all
inverse-acceptance moments are finite uniformly in $\rho,\omega$, and
\eqref{eq:v12-finite-IF-first} gives \eqref{eq:v12-iact-identity}.
The normal marginal of $W$ gives \eqref{eq:v12-acceptance-definitions}.
The spectral measure $e_r$ of the uncentred $r$, normalised to mass one,
is supported on $[0,1]$. Only constants have eigenvalue one, hence
\begin{equation}
 \phi_k=\int t^ke_r(dt)\downarrow e_r(\{1\})
 =\frac{\widetilde{\mathsf G}_\omega(r)^2}
        {\widetilde{\mathsf G}_\omega(r^2)}
 =\frac1{P_AA}.
 \label{eq:v12-spectral-atom-proof}
\end{equation}
Sum the geometric series for \eqref{eq:v12-spectral-identity}.
Linear contrasts attain the largest $c_{h,k}=\rho^k$. Monotonicity gives
\begin{align}
 \mathcal B_{m-1}-\mathcal B_m
 &=\frac{2A\rho^m}{1-\rho}(\phi_{m-1}-\phi_m)\ge0,
 \label{eq:v12-bound-monotonicity-proof}\\
 0\le\mathcal B_m-\operatorname{IACT}_{\rm lin}
 &\le\frac{2A\rho^{m+1}\phi_m}{1-\rho}\longrightarrow0.
 \label{eq:v12-bound-tail-proof}
\end{align}
At $\rho=0$ only the zero lag contributes. As $\sigma\downarrow0$,
the envelope gives $A,P_A\to1$ and $\|r-1\|_{L^2(\widetilde{\mathsf G}_\omega)}\to0$.
Markov contraction then gives $\phi_k\to1$, completing
Corollary~\ref{cor:v12-iact-bounds}.

For computation let $f_k=J^k r$. Using
$P_A\widetilde{\mathsf G}_\omega(rf)=\mathsf G_\omega(f)$ and reversibility,
\begin{equation}
 \mathcal D_k:=A\phi_k=\mathsf G_\omega(f_k)\downarrow P_A^{-1},
 \qquad \mathcal D_{j+k}=\mathsf G_\omega(af_jf_k).
 \label{eq:v12-D-recursion-proof}
\end{equation}
In particular, the even and odd terms are
$\mathcal D_{2j}=\mathsf G_\omega(af_j^2)$ and
$\mathcal D_{2j+1}=\mathsf G_\omega(af_jf_{j+1})$.

\subsection{Scalar evaluation and an envelope without the trace fraction}
\label{app:v23-mixture-envelope}

The envelope \eqref{eq:v12-inverse-a-envelope} gives continuity of
\eqref{eq:v23-general-A-integral}, with $A=1$ at $\sigma=0$.

\begin{proposition}[A trace-fraction-free conservative bound]
\label{prop:v23-mixture-envelope}
For $\sigma\geq0$, $0\leq\rho<1$ and $\omega\in[0,1]$,
\begin{equation}
 A_{\rho,\sigma}\leq A_{\rho,\sigma,\omega}
       \leq A_{\rho^3,\sigma}.
 \label{eq:v23-mixture-A-envelope}
\end{equation}
The two-argument terms are the scalar $\omega=1$ integrals.
In particular every nonzero $h\in L_0^2(\gamma_c)$ satisfies
\begin{equation}
 \operatorname{IACT}(h,P_{\rho,\sigma,\omega}^G)
 \leq\mathcal B_0(\rho,\sigma,\omega)
 \leq\frac{2A_{\rho^3,\sigma}}{1-\rho}-1.
 \label{eq:v23-mixture-worst-bound}
\end{equation}
For $\beta_\rho=\omega\rho+(1-\omega)\rho^3$, the acceptance given $Z=z(\mathbf U)$
is that of the scalar model (Section~\ref{sec:v10-rho-log-error}), giving
\begin{equation}
 A_{\beta_\rho,\sigma}=E[\{E(a(\mathbf U)\mid Z)\}^{-1}]
 \le A_{\rho,\sigma,\omega}.
 \label{eq:v23-beta-understatement}
\end{equation}
The inequality is strict for $\sigma>0$, $0<\rho<1$ and $0<\omega<1$.
\end{proposition}

\begin{proof}
Regard \eqref{eq:v23-general-A-integral} as $\mathcal A(\kappa,\upsilon)$
on $0\le \upsilon\le2\kappa$. For Brownian motion $(\mathsf W_t)$ define
\[
 M_\upsilon=E\{\min(1,e^{-\kappa+\mathsf W_{2\kappa}})\mid\mathcal F_\upsilon\},
 \qquad \mathcal A(\kappa,\upsilon)=E(M_\upsilon^{-1}).
\]
For fixed $\kappa$, conditional Jensen makes this nondecreasing in $\upsilon$.
For fixed $\upsilon$, write the exponential inside the minimum as
$e^{\mathsf W_\upsilon-\upsilon/2}e^{\widetilde{\mathsf W}_t-t/2}$ with
$t=2\kappa-\upsilon$ and independent Brownian motion $\widetilde{\mathsf W}$.
The second factor is a martingale, so concavity of $x\mapsto\min(1,x)$
makes $M_\upsilon$ nonincreasing in $t$ and $\mathcal A$ nondecreasing
in $\kappa$.

Write $\delta_1=1-\rho$ and $\delta_3=1-\rho^3$.  Since
$0\leq\delta_1\leq\delta_3\leq1$,
\[
 \sigma^2\delta_1\leq\kappa\leq\sigma^2\delta_3,\qquad
 \sigma^2\delta_1^2\leq \upsilon\leq\sigma^2\delta_3^2.
\]
Increasing first $\kappa$ and then $\upsilon$ keeps the intermediate points in
$0\le \upsilon\le2\kappa$, proving \eqref{eq:v23-mixture-A-envelope}.
The coarse bound gives \eqref{eq:v23-mixture-worst-bound}.

The scalar model with persistence $\beta_\rho$ has the same $\kappa$ and
$\upsilon_\beta=\sigma^2(1-\beta_\rho)^2$, where
$\upsilon-\upsilon_\beta=\sigma^2\omega(1-\omega)(\rho-\rho^3)^2$.
In the stated interior case $\upsilon_\beta<\upsilon<2\kappa$.
Then $M_\upsilon$ is strictly increasing in $\mathsf W_\upsilon$, since
the remaining Gaussian increment can put the likelihood ratio below one.
Conditional Jensen for $x\mapsto1/x$ given $\mathcal F_{\upsilon_\beta}$
is therefore strict. At the boundaries $\upsilon=\upsilon_\beta$.
\end{proof}

\subsection{Evaluation of the bounds and trace-based numerical results}
\label{app:v12-computation}

The coarse integral \eqref{eq:v23-general-A-integral} is scalar for
all $\omega$; jump refinements and the refresh-aware integral use at most
two error coordinates, independently of the lag. The numerical tables
use the trace approximation $\omega=1$.
Whole-line quadrature is important: in the scalar case, with
$a=(1-\rho)\sigma$, completing the square centres the inverse-acceptance
weight at $u=a$. For large-$\sigma$ IMH, truncating near zero can therefore
miss most of $A$. Logarithmic normal tails and log-sum-exp evaluation
avoid underflow. Jensen gives $A\ge1/P_A$; the marginal law of $W$
alone does not determine $A$. Refinements follow
\eqref{eq:v12-D-recursion-proof}.

\paragraph{Existence and numerical validation.}
\label{app:v12-numerical-baseline}
For fixed $k$, start $\mathbf U_0\sim\mathsf G_\omega$ and draw the Gaussian
proposals $\mathbf U_{i+1}\sim R_{\rho,\sigma,\omega}(\mathbf U_i,\cdot)$ without an
accept/reject step. Then
\[
 \mathcal D_k=E\!\left[a(\mathbf U_k)^{-1}
       \prod_{i=0}^{k-1}\frac{\alpha(\mathbf U_i,\mathbf U_{i+1})}{a(\mathbf U_i)}\right].
\]
Using common standard Gaussian draws $\xi_0,\ldots,\xi_k$ for the start
and innovations makes the integrand continuous in the parameters. On bounded
scale intervals, \eqref{eq:v12-inverse-a-envelope} and the affine recursion
bound it by $\exp\{C_{k,M}(1+\sum_{i=0}^k\|\xi_i\|)\}$ for a finite constant
$C_{k,M}$. Dominated convergence gives continuity of $A=\mathcal D_0$
and of each finite $\mathcal B_m$ on $0\le\rho<1$. For fixed $\sigma>0$ and
$\omega$, the spectral atom gives
\[
 \mathcal B_m\ge\operatorname{IACT}_{\rm lin}
 \ge\frac{2}{P_A(1-\rho)}-1\longrightarrow\infty\quad(\rho\uparrow1),
\]
so the Gaussian criterion attains its minimum. The table uses whole-line
adaptive quadrature, checked against direct integration, varied tolerances
and Gauss--Hermite rules, with relative discrepancies below $2\times10^{-14}$ at
reported optima and independence cases. Minimisation includes $\rho=0$;
exact marginal-acceptance and endpoint formulas provide further checks.
The discrepancies measure agreement between numerical methods and do
not bound the integration error.

\subsection{Large log-error scales in the Gaussian experiment}
\label{app:v21-large-sigma}

Work in the trace-dominant Gaussian experiment ($\omega=1$) and let
$\sigma\to\infty$. The transfer theorem concerns bounded $\sigma_n$.

At $\rho=0$, the block proposal is independent and the Gaussian log error
is independent of the block. Thus \citet[Lemma~5(ii)]{pittetal2012} gives
\begin{equation}
 \operatorname{IACT}_{\rm IMH}(\sigma)\sim2e^{\sigma^2}.
 \label{eq:v21-imh-large-sigma}
\end{equation}
In particular, $A_{0,\sigma}\sim e^{\sigma^2}$ by \eqref{eq:v12-imh-exact}.

For $t=(1-\rho)\sigma^2>0$, marginal acceptance is exactly
$p(t)=2\Phi(-\sqrt{t/2})$. Given the standardised current error $u$,
\[
 W=-t-tu/\sigma+\sqrt{2t-t^2/\sigma^2}\,\varepsilon,\qquad
 \varepsilon\sim\N(0,1).
\]
For each $u$, conditional acceptance therefore tends to $p(t)$ uniformly
on compact $t$-intervals in $(0,\infty)$. On such an interval with upper
endpoint $t_+$, \eqref{eq:v12-inverse-a-envelope} bounds its reciprocal by
$2\exp\{t_+(1+|u|)\}$ for all sufficiently large $\sigma$. Gaussian integration gives,
uniformly on these intervals,
\begin{equation}
 A_{1-t/\sigma^2,\sigma}\longrightarrow\frac1{p(t)},\qquad
 \frac{\mathcal B_0(1-t/\sigma^2,\sigma)}{\sigma^2}
 \longrightarrow H(t):=\frac2{t\,p(t)}.
 \label{eq:v21-large-sigma-bound}
\end{equation}

To minimise $H$, put $x=\sqrt{t/2}$. The stationary equation is
$x r(x)=2$, where the inverse Mills ratio $r(x)=\varphi(x)/\Phi(-x)$
satisfies $r'(x)=r(x)\{r(x)-x\}>0$ for $x>0$. Thus $xr(x)$ increases
from zero to infinity. The unique minimiser gives
\begin{equation}
 t^\star=2.835062665\ldots,\qquad p(t^\star)=0.233810161\ldots,\qquad
 H(t^\star)=3.017198973\ldots.
 \label{eq:v21-large-sigma-optima}
\end{equation}
For any minimiser $\rho_0^\star$ of $\mathcal B_0(\cdot,\sigma)$, put
$t_\sigma=(1-\rho_0^\star)\sigma^2$. Jensen's inequality $A\ge1/p(t)$
and evaluation at $t^\star$ give, for all sufficiently large $\sigma$,
\[
 H(t^\star)\le H(t_\sigma)\le
 \frac{\mathcal B_0(\rho_0^\star,\sigma)+1}{\sigma^2}\le
 \frac{\mathcal B_0(1-t^\star/\sigma^2,\sigma)+1}{\sigma^2}
 \longrightarrow H(t^\star).
\]
Since $H$ diverges at zero and infinity, uniqueness gives $t_\sigma\to t^\star$.
Consequently
\begin{equation}
 1-\rho_0^\star\sim\frac{t^\star}{\sigma^2},\qquad
 \mathcal B_0(\rho_0^\star,\sigma)\sim H(t^\star)\sigma^2,\qquad
 P_A(\rho_0^\star,\sigma)\longrightarrow p(t^\star).
 \label{eq:v21-large-sigma-rho}
\end{equation}
For a linear block contrast, the atom in
 \eqref{eq:v12-spectral-identity} and $A\geq1/P_A$ give
\begin{equation}
 \frac{2}{(1-\rho)P_A}-1
 \leq\operatorname{IACT}_{\rm lin}(\rho,\sigma)
 \leq\mathcal B_0(\rho,\sigma).
 \label{eq:v21-large-sigma-sandwich}
\end{equation}
Here $P_A=p(t)$ exactly, so both sides have limit $H(t)$ after division
 by $\sigma^2$. In particular, the linear-contrast IACT at
 $\rho_0^\star(\sigma)$ is asymptotic to $H(t^\star)\sigma^2$.
 For fixed $0\leq\eta<1$, the affine safeguarded bound has leading
 coefficient $H(t^\star)/(1-\eta)$ and the same minimising persistence.

\subsection{A radial tail safeguard}
\label{app:v16-radial-proof}

\begin{lemma}[Convex-core and radial comparison]
\label{lem:v24-convex-radial}
Let $d_n\to\infty$ and $\pi_n^G(g)=c_n\phi_{d_n}(g)e^{R_n(g)}$
be proper, where $R_n(g)=\|g\|^2/2-\mathcal V_n(g)$,
$\mathcal V_n$ is globally convex and $\mathcal V_n(0)=0$.
For fixed $L>1$ and $K<\infty$, suppose $\mathcal V_n$ is
differentiable near $\mathcal C_n=\{\|g\|\le L\sqrt{d_n}\}$ and
$\sup_{\mathcal C_n}\|\nabla R_n\|\le K$.
For the radial reference \eqref{eq:v16-radial-reference},
$\|s_n-q_n\|_{\rm TV}\to0$, both $q_n(\mathcal C_n)$ and
$\pi_n(\mathcal C_n)$ tend to one, and, for each fixed $p>1$,
\[
 \limsup_{n\to\infty}E_{s_n}(\pi_n/s_n)^p<\infty.
\]
Moreover, $\pi_n$ is contiguous with respect to $q_n$, so
$\{\pi_n/q_n\}$ is uniformly integrable under $q_n$.
No Gaussian envelope or moment bound for every initial $n$ is required.
\end{lemma}

\begin{proof}
Suppress $n$ and set $d=d_n$, $R=L\sqrt d$, $\mathcal C=\{\|g\|\le R\}$,
$\mathcal Z=\mathcal Z_{d,R}$. Write
$C_d=(2\pi)^{-d/2}2\pi^{d/2}/\Gamma(d/2)$.
We shall reuse the radial estimate, valid for $b\ge0$ and $\alpha R>d+b-1$,
\begin{equation}
 J_b(\alpha):=\int_0^\infty(R+t)^{d+b-1}e^{-\alpha t}\,dt
 \le\frac{R^{d+b}}{\alpha R-d-b+1}.
 \label{eq:v25-radial-integral}
\end{equation}
It follows from $(1+t/R)^{d+b-1}\le e^{(d+b-1)t/R}$.

Since the unnormalised radial reference dominates $\phi_d$,
\begin{equation}
 0\le\mathcal Z-1\le C_de^{-R^2/2}J_0(R)
 \le\exp\{-dI(L)+O(\log d)\},\qquad
 I(L)=\tfrac12(L^2-1-\log L^2)>0,
 \label{eq:v16-radial-normalizer-bound}
\end{equation}
by Stirling's formula. The same bound controls $\phi_d(\mathcal C^c)$.
The reference is a mixture with Gaussian weight $1/\mathcal Z$ and
extra mass outside $\mathcal C$, so
$\|s_n-q_n\|_{\rm TV}\le1-1/\mathcal Z\to0$;
on $\mathcal C$, $s^G/\phi_d=1/\mathcal Z$ exactly.

Extend $R_n|_{\mathcal C}$ to a globally $K$-Lipschitz
$\overline R$ with $\overline R(0)=0$. For
$a=\mathbb E_\phi\overline R$, Gaussian concentration gives
\[
 |a|\le K\sqrt d,\qquad
 E_\phi e^{t(\overline R-a)}\le e^{t^2K^2/2},\qquad
 ce^a\le\{1-e^{K^2}\phi_d(\mathcal C^c)^{1/2}\}^{-1}\le2
\]
eventually. The last bound follows by restricting the posterior
normalizer to $\mathcal C$, then applying Jensen and Cauchy--Schwarz.
Consequently, for each fixed $p>1$,
\begin{equation}
 \int_{\mathcal C}\frac{(\pi^G)^p}{(s^G)^{p-1}}\,dg
 \le2^p\mathcal Z^{p-1}e^{p^2K^2/2}.
 \label{eq:v16-radial-core-moment}
\end{equation}
No dimension-uniform bound on $a$ or on the Laplace normalizing error
is required.

For a unit vector $v$, the core gradient bound gives
$\mathcal V_n(Rv)\ge R^2/2-KR$ and radial derivative at least $R-K$.
Convexity and $\psi_R(R+t)=R^2/2+Rt$ therefore give
\[
 -p\mathcal V_n((R+t)v)+(p-1)\psi_R(R+t)
 \le -R^2/2+pKR-(R-pK)t.
\]
Using $c\le2e^{K\sqrt d}$ and \eqref{eq:v25-radial-integral}, for
fixed $p,b\ge0$ we obtain
\begin{equation}
 \begin{split}
 \int_{\mathcal C^c}\|g\|^b\frac{(\pi^G)^p}{(s^G)^{p-1}}\,dg
 &\le2^p\mathcal Z^{p-1}C_de^{-R^2/2+pK(R+\sqrt d)}J_b(R-pK)\\
 &\le\exp\{-dI(L)+pK(L+1)\sqrt d+O_{p,b}(\log d)\}\longrightarrow0.
 \end{split}
 \label{eq:v16-radial-tail-moment}
\end{equation}
\label{eq:v14-convex-tail-bound}
With $b=0$, this gives $\pi_n(\mathcal C_n^c)\to0$ at $p=1$ and,
together with \eqref{eq:v16-radial-core-moment}, the stated weight moments.
H\"older now gives
$\pi_n(A_n)\le C_p^{1/p}
\{q_n(A_n)+\|s_n-q_n\|_{\rm TV}\}^{1-1/p}$,
proving contiguity and uniform integrability of $\pi_n/q_n$.
Individual integrability handles the finitely many initial indices.
\end{proof}

\begin{proposition}[Radial safeguard]
\label{prop:v16-radial-certificate}
Under Assumption~\ref{ass:v16-convex-core}, all conclusions of
Lemma~\ref{lem:v24-convex-radial} hold and, for every fixed $p>1$,
\begin{equation}
 \sup_n\E_{s_n}(\pi_n/s_n)^p<\infty.
 \label{eq:v16-safe-weight-moments}
\end{equation}
On $\mathcal C_n$, $s_n/q_n=\mathcal Z_{d_n,R_{*,n}}^{-1}\to1$ uniformly.
Every continuous polynomially bounded block summary has uniformly
bounded posterior moments of each fixed order. For each finite $n$,
$\sup_\theta\pi_n(\theta)/s_n(\theta)<\infty$, so the safeguarded chain
is uniformly ergodic and every nonconstant $L^2(\pi_n)$ summary has finite IACT.
\end{proposition}

\begin{proof}
Lemma~\ref{lem:v24-convex-radial} supplies the asymptotic assertions.
For finite $n$, put $\lambda_n=\lambda_{\min}(F_n)>0$.
Since $\psi_R(r)\le Rr$, the Gaussian envelope gives
\[
 M_n^{\rm env}:=\sup_g\frac{\pi_n^G(g)}{s_n^G(g)}
 \le C_n^{\rm env}\mathcal Z(2\pi)^{d/2}
                    e^{R^2/(2\lambda_n)}<\infty.
\]
This handles every fixed-order importance moment at the finitely many
initial $n$. The minorisation
$P_{n,\rho}^{\rm safe}(\theta,A)\ge\eta\pi_n(A)/M_n^{\rm env}$
proves finite-$n$ uniform ergodicity and finite IACT for $L^2$ summaries;
$M_n^{\rm env}$ need not be dimension-uniform.

For a concave log likelihood and Gaussian prior $\N(\mu_0,P_0^{-1})$,
the likelihood tangent and mode equation cancel the linear term, giving
the envelope with $F_n=H_n^{-1/2}P_0H_n^{-1/2}$ and
$C_n^{\rm env}=\pi_n^G(0)$. No uniform eigenvalue bound is required;
uniform moments instead use the convex-core argument.

For each $b>0$, \eqref{eq:v16-radial-tail-moment} at $p=1$ bounds
the contribution to $E_{\pi_n}\|B_n\|^b$ outside the core, since
$\|C_ng\|\le\|g\|$. On the core, Cauchy--Schwarz with
\eqref{eq:v16-radial-core-moment} at $p=2$ and $s_n^G\le\phi_d$ bounds
the contribution by a constant times
$\{E_{\gamma_c}\|B\|^{2b}\}^{1/2}$. The Gaussian envelope handles the
finitely many initial $n$. This proves the assertion for polynomially bounded
summaries. The same tail bound at $p=0$ gives the corresponding block
moments under $s_n$, whose radial tail is exponential at every $n$.
\end{proof}

\subsubsection{Exact independent sampling}
\label{app:v16-radial-sampling}

For the radial Huber reference \citep{mohlinetal2021}, put
\begin{equation}
 \begin{gathered}
 I_{\rm in}=2^{d/2-1}\gamma(d/2,R^2/2),\qquad
 I_{\rm out}=e^{R^2/2}R^{-d}\Gamma(d,R^2),\\
 \mathcal Z=(2\pi)^{-d/2}\mathsf S_d(I_{\rm in}+I_{\rm out}),
 \qquad \mathsf S_d=2\pi^{d/2}/\Gamma(d/2).
 \end{gathered}
 \label{eq:v16-radial-sampling-masses}
\end{equation}
Draw the inner radius, a $\chi_d$ variable truncated above at $R$, with
probability $I_{\rm in}/(I_{\rm in}+I_{\rm out})$; otherwise draw a
shape-$d$, rate-$R$ gamma variable truncated below at $R$
\citep{devroye1986}. Independently draw a uniform direction $V$ and
return $\widehat\theta_n+H_n^{-1/2}rV$. Upper-tail inversion and sufficient
random-bit precision must preserve every nonzero outer mass.

\subsection{Refresh comparison and IACT transfer}
\label{app:v16-safe-transfer}

We first compare the two refresh kernels, then bound the stationary covariance
tail uniformly in the baseline kernel.

\begin{lemma}[Stability of an independence-MH refresh]
\label{lem:v24-imh-perturbation}
Let $J_s,J_q$ be independence-MH kernels with common target $\pi$ and
proposal densities $s,q$.  Then
\begin{equation}
 \int\pi(dx)\|J_s(x,\cdot)-J_q(x,\cdot)\|_{\rm TV}
 \le4\|s-q\|_{\rm TV}.
 \label{eq:v24-imh-perturbation}
\end{equation}
\end{lemma}
\begin{proof}
The stationary accepted-flow density is
$b_s(x,y)=\min\{\pi(x)s(y),\pi(y)s(x)\}$.
Including the balancing rejection mass bounds the integrated kernel
difference by $\iint|b_s-b_q|$.  Since
$|\min(a,b)-\min(c,d)|\le|a-c|+|b-d|$, this is at most
$2\int|s-q|=4\|s-q\|_{\rm TV}$.
\end{proof}

\begin{lemma}[A uniform covariance bound from independent refreshes]
\label{lem:v16-refresh-coupling}
Let $P_n=(1-\eta)A_n+\eta J_n$, where $0<\eta<1$ is fixed,
$A_n$ is any $\pi_n$-invariant kernel, and $J_n$ is independent MH
with proposal $s_n$.  Suppose $\pi_n\ll s_n$, $w_n=d\pi_n/ds_n$, and
for some $p>1$, $q>2$,
\begin{equation}
 \sup_nE_{s_n}w_n^p\le C<\infty,\qquad
 \sup_nE_{\pi_n}|h_n|^q\le H<\infty,\qquad \pi_n(h_n)=0.
 \label{eq:v16-refresh-moments}
\end{equation}
For the stationary chain, independently of the baseline kernels $A_n$,
\begin{equation}
 |\Cov\{h_n(X_0),h_n(X_k)\}|
 \le C_*(1+k)^{-\zeta},\qquad
 \zeta=(p-1)(1-2/q).
 \label{eq:v16-refresh-covariance}
\end{equation}
Thus $\zeta>1$ gives uniform absolute summability.  In particular,
fourth moments of the weights and summaries give $\zeta=3/2$.
\end{lemma}

\begin{proof}
Start $X_0,Y_0$ independently from $\pi_n$. Use common branch choices, refresh proposals and acceptance uniforms.
On the other branch couple the two $A_n$ updates, keeping the chains
together after they meet. Each marginal transition given the joint past
is $P_n$, so the $Y$-path is independent of $X_0$.
Let $s_k=\Pr(T>k)$ for the meeting time $T$, and put $r=p-1$.
For $s_k>0$, set $u=(4C/s_k)^{1/r}$. Since $E_{\pi_n}w_n^r\le C$,
stationarity gives probability at least $s_k-2C/u^r=s_k/2$ that the
chains are still apart and both weights are at most $u$. On this event
a refresh accepts the same proposal in both chains with probability at least
\[
 \frac{1}{u}\int_{\{w_n\le u\}} w_n\,ds_n
 \ge \frac{1-C/u^r}{u}\ge\frac{3}{4u}.
\]
Hence, with $b=3\eta/\{8(4C)^{1/r}\}$,
\begin{equation}
 s_{k+1}\le s_k-b s_k^{1+1/r}.
 \label{eq:v16-refresh-recurrence}
\end{equation}
Iterating $(1-x)^{-1/r}\ge1+x/r$ gives
\begin{equation}
 \Pr(T>k)\le(1+bk/r)^{-r}.
 \label{eq:v16-refresh-meeting-tail}
\end{equation}
Finally,
\[
 \Cov\{h_n(X_0),h_n(X_k)\}
 =E[h_n(X_0)\{h_n(X_k)-h_n(Y_k)\}1_{\{T>k\}}],
\]
and H\"older with exponents $q,q,q/(q-2)$ bounds its absolute value by
$2H^{2/q}\Pr(T>k)^{1-2/q}$.
\end{proof}

\paragraph{The transfer criterion.}
\label{app:v12-iact-transfer}
For stationary correlations $C_{n,k}$, fixed-lag convergence $C_{n,k}\to C_k$ and
\begin{equation}
 \lim_{K\to\infty}\sup_n\sum_{k>K}|C_{n,k}|=0
 \label{eq:v12-uniform-correlation-tail}
\end{equation}
give convergence of the IACTs by truncating the sums at $K$ and applying
Fatou's lemma to the limiting tail. The same argument is uniform when
both premises are uniform. Lemma~\ref{lem:v16-refresh-coupling} supplies
\eqref{eq:v12-uniform-correlation-tail} for $\zeta>1$ and variances bounded below.

\begin{proof}[Proof of Theorem~\ref{thm:v16-safe-iact}]
Work on $[0,1]\times[0,2M]\times[0,1]$ for $(\rho,\sigma,\omega)$,
enlarging the scale interval because $v_n/\sigma_n\to1$.
Set $P_{n,1}^L=P_{1,\sigma,\omega}^G=I$ at the auxiliary endpoint;
the closed interval is used below to prove uniformity for $\rho<1$.

\emph{Uniform moments.}
Proposition~\ref{prop:v16-radial-certificate} supplies uniform fourth
moments of the actual safe weights and $f(B_n)$.
For the Gaussian target $\mu_\omega=\gamma_c\otimes\mathsf G_\omega$
and independent reference
$\bar\nu_{\sigma,\omega}=\gamma_c\otimes\nu_{\sigma,\omega}$,
\[
 w_{\sigma,\omega}(b,u)=e^{\sigma\mathbf1^Tu+\sigma^2/2},
 \qquad E_{\bar\nu_{\sigma,\omega}}w_{\sigma,\omega}^p
            =e^{p(p-1)\sigma^2/2}.
\]
This holds also on the singular supports at $\omega=0,1$. Together with
the parameter-independent Gaussian block moments, it permits
Lemma~\ref{lem:v16-refresh-coupling} with $p=q=4$, uniformly for both chains
and all boundary parameters.

\emph{Fixed lags.}
Write $\Phi_n=(B_n,\mathbf U_n)$, $T_ng=g\circ\Phi_n$,
$P=P_{n,\rho}^{\rm safe}$ and $K=P_{\rho,v_n,\omega_n}^{G,\eta}$.
Lemma~\ref{lem:v24-imh-perturbation} gives
\begin{equation}
 \int\pi_n(d\theta)
 \|J_n^s(\theta,\cdot)-P_{n,0}^L(\theta,\cdot)\|_{\rm TV}
 \le4\|s_n-q_n\|_{\rm TV}\longrightarrow0.
 \label{eq:v16-refresh-replacement}
\end{equation}
After this replacement, Proposition~\ref{prop:v12-block-limit} applies
to both Gaussian proposal branches, including $\rho=0$. At a current
reduced state $x=(b,u)$, the accepted increment of a test $g$ is approximated
by testing the proposal $y=(b',u')$ against
$(1\wedge e^{v_n\mathbf1^T(u'-u)})\{g(y)-g(x)\}$.
Its bounded-Lipschitz norm as a function of $y$ is uniformly bounded for
$\|g\|_{\rm BL}:=\|g\|_\infty+\operatorname{Lip}(g)\le1$.
Consequently, \eqref{eq:v12-block-kernel},
\eqref{eq:v23-block-acceptance-error} and \eqref{eq:v16-refresh-replacement} give
\[
 \epsilon_n:=\sup_{\rho,\,\|g\|_{\rm BL}\le1}
       \|PT_ng-T_nKg\|_{L^1(\pi_n)}\longrightarrow0.
\]
Coupling Gaussian proposals from two starting states with the same
innovations contracts their separation. The Lipschitz acceptance
function therefore gives $\|Kg\|_{\rm BL}\le C_M\|g\|_{\rm BL}$ uniformly.
Since $P$ is an $L^1(\pi_n)$ contraction by stationarity, telescoping yields
\[
 \|P^kT_ng-T_nK^kg\|_{L^1(\pi_n)}
 \le\epsilon_n\sum_{j=0}^{k-1}\|K^jg\|_{\rm BL}
 \qquad(k\ \text{fixed}).
\]
Multiplying by a bounded Lipschitz test at time zero and applying the
initial-law limit \eqref{eq:v12-block-joint} to its product with $K^kg$
gives convergence of the two-time expectations, uniformly in $\rho$.
For any fixed path length, backward iteration with a bounded Lipschitz test
at each time gives convergence of product expectations, and tightness extends
this to bounded continuous path tests.

For the stated continuous $f$, uniform fourth moments permit truncation
and Lipschitz approximation on compact sets, both for $f(B_n)$ in
$L^2$ and for the Gaussian block. The centring constants and variances
converge to $\gamma_c(f)$ and $\operatorname{Var}_{\gamma_c}f>0$.
Cauchy--Schwarz for the two-time products now gives
\begin{equation}
 \sup_{\rho\in[0,1]}
 |C_{n,k}(\rho)-C_k^{G,\eta}(\rho,v_n,\omega_n)|
 \longrightarrow0\qquad\text{for every fixed }k.
 \label{eq:v16-safe-fixed-lag}
\end{equation}
The common $C(1+k)^{-3/2}$ covariance envelope and transfer criterion give
uniform IACT approximation at $(v_n,\omega_n)$.

\emph{Moving parameters and boundaries.}
Couple Gaussian stationary starts as $(B,\Omega_\omega^{1/2}E)$, using
common branches, Gaussian innovations and acceptance uniforms.
Affine proposals and acceptance probabilities are continuous, including
at singular boundaries; equality of an acceptance uniform to a limiting
threshold has probability zero.  Finite paths therefore converge almost
surely along converging parameter sequences.  Gaussian moments give
uniform integrability and fixed-lag correlation continuity.  The common
summable envelope gives IACT continuity, hence uniform continuity on the
compact parameter set.  Since $|v_n-\sigma_n|\to0$,
\begin{equation}
 \sup_{\rho\in[0,1]}
 \left|\operatorname{IACT}(h_n,P_{n,\rho}^{\rm safe})
 -\operatorname{IACT}(h,P_{\rho,\sigma_n,\omega_n}^{G,\eta})\right|
 \longrightarrow0.
 \label{eq:v16-safe-uniform-transfer}
\end{equation}
Continuity also gives the stated limit when
$(\sigma_n,\omega_n)\to(\sigma,\omega)$.
\end{proof}

The same argument applies to other refresh densities with
$\|s_n-q_n\|_{\rm TV}\to0$ and the uniform moments of
\eqref{eq:v16-refresh-moments}, provided $(p-1)(1-2/q)>1$.
The refresh probability must remain bounded away from zero; a vanishing
probability requires additional rates.

\subsection{Proof and endpoints of the safeguarded bounds}
\label{app:v16-safe-bound-proof}

\begin{proof}[Proof of Corollary~\ref{cor:v16-refresh-bound}]
Apply Lemma~\ref{lem:v24-product-bounds} with $\nu=\mathsf G_\omega$.
The envelope \eqref{eq:v12-inverse-a-envelope} supplies the required
inverse-acceptance moments. The mixed bound of the lemma gives
\eqref{eq:v16-refresh-aware-bound}. Dropping $\eta a_0$ from its
denominator gives $\mathcal B_{\rm mix}\le\mathcal B_0^{\rm safe}$.
The affine comparison in the lemma and Corollary~\ref{cor:v12-iact-bounds}
give \eqref{eq:v16-safe-bound} for each finite refinement when $\eta<1$.
For each summary satisfying Theorem~\ref{thm:v16-safe-iact}, the
uniform approximation in \eqref{eq:v21-moving-iact} transfers both
Gaussian upper bounds to the actual chain with a common additive $o(1)$,
uniformly in $\rho$.

For the endpoint calculations allow $0<\eta\le1$, abbreviate
$a_\rho=a_{\rho,\sigma,\omega}$ and use $a_1=1$, $P^G_{1,\sigma,\omega}=I$.
At $\rho=0$ or $\eta=1$, \eqref{eq:v16-safe-sector} is
$M_{1-a_0}$, giving exact IACT $2A_{0,\sigma}-1$ for every block summary.
At $\rho=1$, it is $M_{1-\eta a_0}$, so
\[
 \operatorname{IACT}(h,P^{G,\eta}_{1,\sigma,\omega})
 =2A_{0,\sigma}/\eta-1.
\]
This lazy-IMH identity does not apply when extra error variables are
still proposed at $\rho=1$, as in PMH with nonzero estimator noise.

When $\sigma=0$, the block kernel is
$(1-\eta)Q_\rho+\eta\Pi_{\gamma_c}$, with Hermite eigenvalues
$(1-\eta)\rho^\ell$. With the Hermite weights $w_\ell$ of
Lemma~\ref{lem:v24-product-bounds},
\begin{equation}
 \operatorname{IACT}(h,P^{G,\eta}_{\rho,0,\omega})
 =\sum_{\ell\ge1}w_\ell
       \frac{1+(1-\eta)\rho^\ell}{1-(1-\eta)\rho^\ell}
 \le\frac{1+(1-\eta)\rho}{1-(1-\eta)\rho}
 =\mathcal B_{\rm mix}(\rho,0,\omega,\eta).
 \label{eq:v21-zero-error-iact}
\end{equation}
Equality holds for linear contrasts. At $\eta=0$, $\rho<1$, this gives
$\mathcal B_m(\rho,0,\omega)=(1+\rho)/(1-\rho)$.
\end{proof}

Common innovations with $u=\Omega_\omega^{1/2}v$ make
$a_{\rho,\sigma,\omega}(u)$ continuous on
$[0,1]\times[0,M]\times[0,1]$, including $a_1=1$.
The denominator in \eqref{eq:v16-refresh-aware-bound} is at least
$\eta a_{0,\sigma,\omega}(u)$; the Gaussian-integrable envelope
\eqref{eq:v12-inverse-a-envelope} therefore proves joint continuity of
$\mathcal B_{\rm mix}$ and existence of a minimum over $\rho\in[0,1]$.
Proposition~\ref{prop:v23-mixture-envelope} and the affine bound give
the conservative refreshed comparison.

\section{Pseudo-marginal proofs and computations}
\label{app:v13-pmh}

We use the compact Gaussian-law notation defined at the start of
Appendix~\ref{app:v12-section4-proofs}.

\subsection{Extended target and estimator-error independence}

Write $\pi(d\theta)=f(\theta)d\theta/\int f$ and let
$Z_P(\theta,u)$ be as in \eqref{eq:v13-pf-error}. Positive unbiasedness gives
the probability measure
\begin{equation}
 \Pi_N(d\theta,du)
 =\pi(d\theta)e^{Z_P(\theta,u)}m_{\theta,N}(du),
 \label{eq:v13-extended-target}
\end{equation}
whose parameter marginal is exactly $\pi$. If $K_\rho$ is
$q$-reversible, proposing $\theta'$ with $K_\rho$ and drawing a fresh
$U'$ from $m_{\theta',N}$ gives a proposal reversible for the reference
measure $q(d\theta)m_{\theta,N}(du)$. The likelihood ratio of the
extended target relative to this reference measure is
$\exp\{Z(\theta)+Z_P(\theta,u)\}$, with $Z=\log\pi-\log q$.
Cancellation therefore gives \eqref{eq:v13-pmh-ratio}, without requiring
parameter independence of the estimator error for this exact identity.
The support and strict-positivity assumptions ensure finite log ratios
almost surely. An estimator equal to zero with positive probability
requires separate treatment of these log-error identities.

Under Assumption~\ref{ass:v13-pf-noise}, the pushforward of
$m_{\theta,N}$ under $Z_P$ is the common measure $q_P$. Pushing forward
\eqref{eq:v13-extended-target} thus gives
$\pi(d\theta)e^{z_P}q_P(dz_P)$. Completing the square shows that
$e^{z_P}q_P(dz_P)=\pi_P(dz_P)$, a probability measure with law
$\N(\sigma_P^2/2,\sigma_P^2)$. This proves stationary independence from
the parameter, hence from its fixed block and both chaos coordinates.
Fresh auxiliary
generation establishes the product proposal in
\eqref{eq:v13-pmh-experiment}. Shared rejection events do not preserve
independence between the resulting MCMC coordinate processes.

For random-effects models of fixed parameter dimension,
\citet[Theorem~3]{schmonetal2021} establish a conditional Gaussian
approximation to the log-likelihood error under moment and continuity
conditions when the likelihood is estimated by a product of independent
importance-sampling estimates.

\subsection{Gaussian acceptance and the scalar integral}

Conditional on the current errors, $Z_P'-Z_P$ is independent of $W$ and
has law $\N(-z_P-\sigma_P^2/2,\sigma_P^2)$. Adding it to
\eqref{eq:v23-conditional-W} gives \eqref{eq:v13-pmh-conditional}.
Under $\nu=\mathsf G_\omega\otimes\pi_P$, the conditional mean
$\mu_P(\mathbf U,Z_P)$ has law $\N(-\kappa_P,\upsilon_P)$. The independent
Gaussian innovation adds variance $\tau_P^2=2\kappa_P-\upsilon_P$, so
$W_P\sim\N(-\kappa_P,2\kappa_P)$. Its mean acceptance is
$F(-\kappa_P,\sqrt{2\kappa_P})$, giving \eqref{eq:v13-pmh-marginal}.
The identity $\E e^{W_P}=1$ also holds for the exact ratio since a
reference $g$, a $g$-invariant proposal $R$ and a positive target density
$L$ relative to $g$ satisfy $\int g(dx)L(x)R(x,dy)L(y)/L(x)=1$.
Integrating $1/F(\mu_P,\tau_P)$ over the
conditional mean gives the scalar integral \eqref{eq:v13-pmh-A}.
The accepted error chain still uses $(U_1,U_3,Z_P)$, omitting any
zero-variance coordinates.

\subsection{Proof of Theorem~\ref{thm:v13-pmh-bound}}
\label{app:v13-pmh-bound-proof}

For the error state $x=(u,z_P)$, the reference is
$g=\nu_{\sigma,\omega}\otimes q_P$, the target is $\nu$, and
$d\nu/dg=\exp\{\sigma^2/2+\sigma\mathbf1^Tu+z_P\}$.
The proposal $R_{\rho,\sigma,\omega}\otimes q_P$ is positive and
$g$-reversible since the Gaussian autoregression has nonnegative
eigenvalues and the fresh-noise kernel projects onto constants.
Writing $W_P=\mu_P(x)+\tau_P\xi$ with $\xi\sim\N(0,1)$ and restricting
to $\xi\geq0$ gives, for every $p>0$,
\begin{equation}
 a_P(x)^{-p}\leq 2^p\exp\{p(-\mu_P(x))_+\},\qquad
 \nu(a_P^{-p})<\infty .
 \label{eq:v13-pmh-envelope}
\end{equation}
Lemma~\ref{lem:v24-product-bounds} therefore applies with $A=A_P$.
In its accepted-move identity \eqref{eq:v12-finite-IF-first},
linear contrasts attain $c_{h,k}=\rho^k$ and every centred block
summary satisfies $0\leq c_{h,k}\leq\rho^k$. This proves both bounds.

For $0<\rho<1$ and $\sigma_P^2>0$, $r_P=1/a_P$ is nonconstant since
$\upsilon_P>0$ and $F(\cdot,\tau_P)$ is strictly increasing. The accepted
error kernel $J_P$ has positive density on the Gaussian support. Thus, for
a stationary accepted pair $(X_0,X_1)$,
$\E[(r_P(X_1)-r_P(X_0))^2]>0$. In the notation of
\eqref{eq:v12-finite-IF-first} this gives $\phi_1<1$, so the first
accepted lag makes the coarse bound strict for linear contrasts.

At $\rho=0$, $c_{h,k}=0$ for $k\geq1$ and every nonzero centred block
summary has IACT $2A_P-1$. The independent reference proposes $Z+Z_P$
with variance $\sigma^2+\sigma_P^2$, giving
$A_P=A_{0,\sqrt{\sigma^2+\sigma_P^2}}$. At $\sigma_P^2=0$ the estimator
coordinate drops out and the Section~\ref{sec:v12-jump-iact} bound is
recovered continuously by dominated convergence in \eqref{eq:v13-pmh-A},
using \eqref{eq:v13-pmh-envelope} with a common standard normal draw.
When both variances vanish, the block follows $Q_\rho$ and its linear
IACT is $(1+\rho)/(1-\rho)$, attained only by first-degree Hermite
observables for $0<\rho<1$.

\subsection{IACT convergence for the safeguarded PMH chain}
\label{app:v21-pmh-safe-transfer}

Write $m_{\theta,n}=m_{\theta,N_n}$ and let $\Pi_n$ be the extended
target \eqref{eq:v13-extended-target}. With fixed refresh probability
$\eta$, the safeguarded kernel is
\begin{equation}
 P_{n,\rho}^{P,\mathrm{safe}}
 =(1-\eta)P_{n,\rho}^{P}+\eta J_n^{P,s},\qquad 0<\eta<1.
 \label{eq:v21-pmh-safe-kernel}
\end{equation}
The first branch is ordinary Gaussian-reference PMH. The second draws
$(\theta',u')\sim s_n(d\theta')m_{\theta',n}(du')$ independently and
accepts with probability
\[
 1\wedge
 \frac{\widehat f_{N_n}(\theta',u')s_n(\theta)}
      {\widehat f_{N_n}(\theta,u)s_n(\theta')}.
\]
Each branch is $\Pi_n$-reversible and retains $(\theta,u)$ on rejection.

\begin{lemma}[Moment-based PMH transfer]
\label{lem:v21-pmh-moment-transfer}
Suppose $\pi_n\ll s_n$, $\Pi_n(h_n)=0$, and
\begin{equation}
 \sup_n\E_{\mathsf Q_n^{s}}(w_n^P)^4<\infty,\qquad
 \sup_n\E_{\Pi_n}|h_n|^4<\infty.
 \label{eq:v21-pmh-transfer-moments}
\end{equation}
If the stationary covariances of $h_n$ under
\eqref{eq:v21-pmh-safe-kernel} converge at each fixed lag, including
zero, to those of a stationary summary $h$ with $\Var(h)>0$, then the
IACTs converge. The conclusion is uniform over baseline kernels when the
fixed-lag convergence and moment bounds are uniform and the limiting
variance is bounded away from zero.
\end{lemma}

\begin{proof}
Lemma~\ref{lem:v16-refresh-coupling} with $p=q=4$ on the extended
state gives a common summable covariance bound. Sum the fixed-lag
limits and divide by the lag-zero variance.
\end{proof}

For a general positive unbiased estimator the relevant weight moment is
\begin{equation}
 \E_{\mathsf Q_n^{s}}(w_n^P)^4
 =\int s_n(d\theta)\left\{\frac{\pi_n(\theta)}{s_n(\theta)}\right\}^4
       \E_{m_{\theta,n}}e^{4Z_{P,n}(\theta,U)}.
 \label{eq:v21-pmh-weight-factor}
\end{equation}
The radial safeguard controls the parameter weight. For the noise
marginal, if $Z_{P,n}\Rightarrow G$ under the fresh law and
$\E e^G=1$, unbiasedness gives $\E e^{Z_{P,n}}=1$. Hence
$e^{Z_{P,n}}$ is uniformly integrable, so tilting these same fresh
laws gives weak convergence to $e^z\mathcal L(G)(dz)$. Fixed-lag
transfer also requires control of
the noise along parameter transitions. The fourth moment in
\eqref{eq:v21-pmh-weight-factor} requires separate verification, even
when the log error has bounded variance or the unnormalised particle
weights are bounded.

\begin{proof}[Proof of Proposition~\ref{prop:v21-pmh-safe-transfer}]
Under the common Gaussian law,
$\E_{m_{\theta,n}}e^{4Z_{P,n}}=e^{6\sigma_{P,n}^2}$ for every $\theta$.
Since $\sigma_{P,n}^2$ is bounded and $\Pi_n$ has parameter marginal
$\pi_n$, the radial safeguard moment bounds give both conditions in
\eqref{eq:v21-pmh-transfer-moments}.

Under $\Pi_n$, the noise is independent of $(B_n,\mathbf U_n)$ and has
law $\N(\sigma_{P,n}^2/2,\sigma_{P,n}^2)$. Augment the proposal in the
finite-path proof of Appendix~\ref{app:v16-safe-transfer} by an
independent $\N(-\sigma_{P,n}^2/2,\sigma_{P,n}^2)$ draw. For
$g(w)=1\wedge e^w$ and any noise increment $s$,
$|g(w+s)-g(v+s)|\leq 1\wedge|w-v|$. Thus the log-ratio remainder
bound used in \eqref{eq:v23-block-acceptance-error} still applies.
The augmented Gaussian acceptance function is bounded and Lipschitz for
bounded $\sigma_n$, so the same iteration gives convergence on every
fixed time interval as the scales converge, including $\sigma=0$ and
$\omega\in\{0,1\}$.

The two independence proposals share the conditional law $m_{\theta,n}$,
so their total variation distance on the extended state is
$\|s_n-q_n\|_{\rm TV}$. By
Lemma~\ref{lem:v24-imh-perturbation} the stationary integrated
transition discrepancy is at most $4\|s_n-q_n\|_{\rm TV}\to0$.
The limiting kernel is $(1-\eta)P_\rho^{P,G}+\eta P_0^{P,G}$.
Continuity of $f$ and the uniform fourth moment give convergence of its
fixed-lag covariances, with limiting variance $\Var_{\gamma_c}f>0$.
Lemma~\ref{lem:v21-pmh-moment-transfer} gives the IACT limit, and
Appendix~\ref{app:v21-pmh-safe-bounds} gives the bound.
\end{proof}

The lognormal estimator weight is unbounded. Uniform ergodicity of the
parameter safeguard alone therefore gives no such guarantee on the
extended state.

\subsection{Bounds for the safeguarded Gaussian PMH experiment}
\label{app:v21-pmh-safe-bounds}

Write $\nu=\mathsf G_\omega\otimes\pi_P$ and $a_\rho^P=a_P$.
The independence branch has conditional acceptance
\[
 a_0^P(u,z_P)
 =F\left\{-\sigma\mathbf1^Tu-z_P-\sigma^2-\frac{\sigma_P^2}{2},
                        \sqrt{\sigma^2+\sigma_P^2}\right\}.
\]
For nonzero $h\in L_0^2(\gamma_c)$ and $0\leq\rho<1$,
\begin{equation}
 \begin{split}
 \operatorname{IACT}(h,P^{P,G,\eta})
 &\leq\mathcal B_{\rm mix}^P
 :=2\int\frac{\nu(du,dz_P)}
        {(1-\eta)(1-\rho)a_\rho^P(u,z_P)+\eta a_0^P(u,z_P)}-1\\
 &\leq\frac{\mathcal B_0^P+\eta}{1-\eta},
 \qquad 0\leq\eta<1.
 \end{split}
 \label{eq:v21-pmh-refresh-aware-bound}
\end{equation}
The first inequality follows from \eqref{eq:v24-generic-mixed-bound}
with $a=a_\rho^P$, $a_0=a_0^P$ and the integrability bound
\eqref{eq:v13-pmh-envelope}. Dropping $\eta a_0^P$ gives the second.
The first bound extends to $\eta=1$. There, and at $\rho=0$, each
accepted move refreshes the block independently, giving equality with
$2A_{0,\sqrt{\sigma^2+\sigma_P^2}}-1$.

With $0<\eta<1$, $\rho>0$ and both variances positive,
$a_\rho^P$ and $a_0^P$ generally depend on two distinct linear
combinations of the current error state. Thus $\mathcal B_{\rm mix}^P$
requires at most a two-dimensional Gaussian integral, while its affine
upper bound requires only the scalar integral for $A_P$. At $\rho=1$
the PMH branch still proposes fresh estimator noise, so the lazy-IMH
endpoint identity of Appendix~\ref{app:v16-safe-bound-proof} requires
$\sigma_P^2=0$.

\subsection{Cost, pilot calibration and numerical verification}
\label{app:v13-pmh-numerics}

Under the inverse-$N$ variance calibration, multiplying the Gaussian
IACT bounds by $1/\sigma_P^2$ gives \eqref{eq:v13-pmh-cost} and
\eqref{eq:v21-pmh-safe-cost}, up to the common cost factor.
At $\sigma=0$, $A_P$ is independent of $\rho$, so $\rho=0$ is optimal.
We then minimise the cost bound over $\sigma_P^2$.
At $\rho=0$ the two branches coincide and no affine penalty is needed.

For the pilot identity, write
\[
 \log\widehat f_N(\Theta,U)-\log q(\Theta)
 =Z(\Theta)+Z_P(\Theta,U)+\log\int f.
\]
Under the homogeneous-noise model the first two terms are independent,
with variances $\sigma^2$ and $\sigma_P^2$, proving
\eqref{eq:v13-pmh-pilot}. Repeated fixed-parameter likelihood estimates
can assess the noise variance and homogeneity; parameter-dependent
log-estimator bias invalidates simple variance subtraction.

To see that a minimiser exists, put $s=\sigma_P^2$. Since
$F(\mu_P,\tau_P)\leq e^{\mu_P+\tau_P^2/2}$ and
$\mu_P\sim\N(-\kappa_P,\upsilon_P)$ at stationarity,
$A_P\geq \E e^{-\mu_P-\tau_P^2/2}=e^{\upsilon_P}\geq e^s\geq1$.
It follows that
\begin{equation}
 \mathcal C_P
 =\frac{2A_P/(1-\rho)-1}{s}
 \geq\frac{1+\rho}{1-\rho}\,\frac{e^s}{s}.
 \label{eq:v13-pmh-search-bounds}
\end{equation}
The factor $e^s/s$ is at least $e$ and diverges at both ends of
$(0,\infty)$, while $(1+\rho)/(1-\rho)$ diverges as $\rho\uparrow1$.
Thus each finite sublevel set lies in a compact rectangle within the
tuning domain. Continuity follows from \eqref{eq:v13-pmh-envelope}
by dominated convergence on each such rectangle, so the minimum is attained.

For Table~\ref{tab:v13-pmh-optima} we use the trace approximation $\omega=1$.
Shifted and direct Gaussian quadrature, adaptive whole-line integration
and an independent two-dimensional check agreed to relative
discrepancies below $5\times10^{-14}$; numerical mean acceptance
also agreed with $P_{A,P}$. These are floating-point consistency
checks.

\clearpage
\begingroup
\makeatletter
\let\paperwidehat\widehat
\def\widehat{\@ifnextchar\func{\paperwidehatfunc}{\paperwidehat}}
\def\paperwidehatfunc\func#1{\paperwidehat{\func{#1}}}
\makeatother

\appendix\setcounter{section}{6}\numberwithin{figure}{subsection}%
\numberwithin{table}{subsection}

\section{Numerical illustrations}

\label{app:v18-numerical-illustrations}

\subsection{Synthetic logistic and Poisson regression}

\label{app:v18-synthetic-glms}

In this section, two GLM models are examined with Gaussian priors on the
regression parameters. The logistic model is examined in depth and some
results are also provided for the Poisson model. The original size
comparison uses three levels of $n=1000,4000$ and $16000$, for both models.
Dimension ($d$) includes the intercept and is proportional to $\sqrt{n}$
within each model, see Table~\ref{tab:v18-synthetic-calibration}. Both
fitted models use weak independent $\mathcal{N}(0,1000)$ priors and the
Laplace reference $q_{n}=\mathcal{N}(\widehat{\theta }_{n},H_{n}^{-1})$ for
the proposal both for IMH ($\rho =0$) and $\rho >0$.

\paragraph{Data generation.}

For each synthetic logistic dataset, the non-intercept covariates are
generated independently from $\mathcal{N}(0,0.3^2)$, and the generating
slopes $\beta_j$ are drawn independently from $\mathcal{N}(0,0.2^2)$,
independently of the covariates.

The intercept $\beta_0$ is calibrated so
that $n^{-1}\sum_{i=1}^n\operatorname{logit}^{-1}
(\beta_0+x_i^\top\beta)=0.12$. Independent perturbations
$\varepsilon_i\sim\mathcal{N}(0,0.3^2)$ are then added to the linear
predictor, and responses are generated independently, conditional on the
covariates, coefficients and perturbations, as
\begin{equation*}
 Y_i\sim\operatorname{Bernoulli}
 \left\{\operatorname{logit}^{-1}
 (\beta_0+x_i^\top\beta+\varepsilon_i)\right\}.
\end{equation*}
Thus, the intercept calibration applies before adding the perturbations;
the resulting design-average response probability is not constrained to
equal $0.12$. Inference uses an ordinary logistic likelihood that omits
these additional perturbations, so the fitted likelihood is a working
model for the generated data.

For the Poisson regression, covariates are independent $%
\mathcal{N}(0,0.5^{2})$. Gaussian generating slopes are rescaled to give an
empirical predictor standard deviation of $0.5$, and the intercept makes the
design-average conditional mean count one (so small counts on average).
Responses are then independent Poisson draws.

\paragraph{Gaussian Laplace reference.}

We maximise the exact log posterior to obtain $\widehat{\theta }_{n}$ and
set $q_{n}=\mathcal{N}(\widehat{\theta }_{n},H_{n}^{-1})$, where $%
H_{n}=-\nabla ^{2}\log \pi _{n}(\widehat{\theta }_{n})$ is the full
posterior precision. The Gaussian prior makes both GLM log posteriors
strictly concave. The implementation uses BFGS followed by up to 12 Newton
refinements, with backtracking and a final maximum whitened score below $%
10^{-7}$. The correlated proposal is $\theta ^{\prime }=\widehat{\theta }%
_{n}+\rho (\theta -\widehat{\theta }_{n})+\sqrt{1-\rho ^{2}}\,L_{n}\xi $,
where $L_{n}L_{n}^{\mathsf{T}}=H_{n}^{-1}$ and $\xi \sim \mathcal{N}(0,I)$.
For IMH $\rho =0$.

\paragraph{Sampling and calibration.}

Write $z_n(\theta)=\log\{\pi_n(\theta)/q_n(\theta)\}$ and let
$Z_n^q$ and $Z_n^\pi$ denote its values at draws from $q_n$ and
$\pi_n$, respectively. An unknown normalising constant affects neither
variances nor log acceptance ratios. For each fitted model, an independent
pilot of $M=20{,}000$ proposal draws estimates $\sigma _{n}$ from the
standard deviation of $Z_{n}^{q}$, where $\sigma _{n}^{2}=\func{Var}%
_{q_{n}}(Z_{n})$. The posterior sample used here consists of $N=100{,}000$
retained states, including repeats, from a $\rho =0.75$ Gaussian-reference
MH chain after $20,000$ burn-in attempts.

Let $T_{n}$ be the cubic Taylor term in the log-density discrepancy,
expressed in Gaussian reference coordinates. Under the conditions in
Sections~2--3 of the main paper, this term dominates the centred discrepancy
as $d,n\rightarrow \infty $. Its variance and first-Hermite fraction are 
\begin{equation*}
v_{n}^{2}=\func{Var}_{q_{n}}(T_{n})=V_{1n}+V_{3n},\qquad \omega _{n}=\frac{%
V_{1n}}{V_{1n}+V_{3n}},\qquad r_{n}=\frac{\func{sd}_{q_{n}}(Z_{n}-T_{n})}{%
\sigma _{n}}.
\end{equation*}%
Here $V_{1n}$ and $V_{3n}$ are the first and third Hermite variance
components of the cubic term, as in Section~3. As $\omega _{n}$ increases
towards one, the cubic-error correlation $\omega _{n}\rho +(1-\omega
_{n})\rho ^{3}$ approaches $\rho $. The remainder ratio $r_{n}$ measures the
error beyond the cubic approximation; its decline is consistent with
increasing cubic dominance in these examples.

Table~\ref{tab:v18-synthetic-calibration} reports $\widehat{\sigma}_n$,
$v_n^2$, $\omega_n$ and $\widehat r_n$ under $q_n$. We compute $v_n^2$
and $\omega_n$ by direct tensor contractions and estimate $\sigma_n$
and $r_n$ from the $20{,}000$ independent reference draws.

A few features are clear from ~Table \ref{tab:v18-synthetic-calibration}.
Firstly, the cubic Taylor term $T_{n}$ dominates the $\sigma _{n}^{2}=%
\func{Var}_{q_{n}}(Z_{n})$, particularly as $n$ and $d$ rise. For the large (%
$n=16000,d=320$) logistic dataset, $1-r_{n}^{2}$ $=0.993$ so the cubic
Taylor term explains $99.3\%$ of the variance. For the large ($%
n=16000,d=540$) Poisson dataset $1-r_{n}^{2}=0.983$ so the term explains $%
98.3\%$ of the variance of $Z.$ Secondly, upon examining the variance $%
v_{n}^{2}$ of the cubic Taylor term $T_{n}$, the first Hermite term $V_{1n}$
dominates the third Hermite term $V_{3n}$, particularly as $n$ and $d$ rise.
For the large logistic dataset, we can see $\omega _{n}$ rises to $0.98$,
whilst for the large Poisson synthetic dataset we obtain $0.97$.

\begin{table}[tbp]
\centering{\small 
\begin{tabular}{lrrrrrr}
\toprule Model & $n$ & $d_n$ & $\widehat\sigma_n$ & $v_n^2$ & $\omega_n$ & $%
\widehat r_n$ \\ 
\midrule Logistic & 1,000 & 80 & 3.2100 & 10.0411 & 0.9243 & 0.2457 \\ 
Logistic & 4,000 & 160 & 2.8082 & 8.0240 & 0.9611 & 0.1397 \\ 
Logistic & 16,000 & 320 & 2.7418 & 7.5450 & 0.9798 & 0.0844 \\ 
Poisson & 1,000 & 135 & 2.4752 & 5.3435 & 0.8898 & 0.2561 \\ 
Poisson & 4,000 & 270 & 2.2276 & 4.7498 & 0.9392 & 0.1793 \\ 
Poisson & 16,000 & 540 & 2.2080 & 4.6791 & 0.9684 & 0.1286 \\ 
\bottomrule &  &  &  &  &  & 
\end{tabular}
}
\caption{Reference-scale and Taylor diagnostics for the two synthetic
examples. Direct $v_n^2,\protect\omega_n$ values have no pilot Monte Carlo
error; $\protect\widehat\protect\sigma_n$ and $\protect\widehat r_n$ use the
independent reference pilot. All quantities are conditional on the realised
dataset.}
\label{tab:v18-synthetic-calibration}
\end{table}

\paragraph{The independent experiment: IMH.}

The focus is now on the acceptance probabilities for the IMH ($\rho =0$)
MCMC scheme. This is applied to the six datasets (3 of varying size for
Poisson, logistic models) already considered. The resulting theoretical
acceptance probabilities, using $\widehat{\sigma }_{n}^{2}$ calculated under
the Laplace proposal, are given in Table~\ref{tab:v18-synthetic-acceptance}.
The empirical acceptance probabilities are also displayed. As described
previously an efficient MCMC sampler (with $\rho =0.75$) was applied to
obtain $N$ draws of $Z_{n,i}^{\pi }$ under $\pi $. Then for each posterior
draw, $M$ draws $Z_{n,j}^{q}$ from the proposal were considered (with $\rho
=0$). We then estimate stationary acceptance for an independent proposal by%
\begin{equation}
\widehat{p}_{A}=\frac{1}{MN}\sum_{i=1}^{N}\sum_{j=1}^{M}\min \{1,\exp
(Z_{n,j}^{q}-Z_{n,i}^{\pi })\}.  \label{eq:IMHestprob}
\end{equation}%
Table~\ref{tab:v18-synthetic-acceptance} gives the acceptance rates together
with the theoretical marginal acceptance rate $\Pr (A|\widehat{\sigma }%
_{n})=2\Phi \left( -\widehat{\sigma }_{n}/\sqrt{2}\right) $. The acceptance
probabilities in all cases are close to what theory would predict. An
element of caution is that we are estimating $\widehat{\sigma }_{n}^{2}$
under $q$. For smaller datasets, it is found that $\func{Var}_{\pi
_{n}}(Z_{n})$ is generally a bit higher though the two become similar as $n$
increases. The distribution panels of Figure~1 (top and middle panel) of the
main paper display the results from the largest logistic example of Table~%
\ref{tab:v18-synthetic-acceptance}.

\begin{table}[tbp]
\centering{\small 
\begin{tabular}{lrrrrr}
\toprule Model & $n$ & $d_n$ & $\widehat p_A$ & MCSE & $2\Phi(-\widehat%
\sigma_n/\sqrt2)$ \\ 
\midrule Logistic & 1,000 & 80 & 0.02976 & 0.00187 & 0.02322 \\ 
Logistic & 4,000 & 160 & 0.05060 & 0.00223 & 0.04706 \\ 
Logistic & 16,000 & 320 & 0.05515 & 0.00179 & 0.05253 \\ 
Poisson & 1,000 & 135 & 0.10320 & 0.00248 & 0.08008 \\ 
Poisson & 4,000 & 270 & 0.12377 & 0.00296 & 0.11523 \\ 
Poisson & 16,000 & 540 & 0.12978 & 0.00274 & 0.11846 \\ 
\bottomrule &  &  &  &  & 
\end{tabular}
}
\caption{Stationary independent-proposal acceptance estimated from saved
reference and posterior samples. MCSE refers to $\protect\widehat{p}_{A}$,
not its difference from the fitted Gaussian reference. These are not
acceptance fractions from $\protect\rho =0$ trajectories. The additional
fixed-$n$ dimension grid is reported separately below.}
\label{tab:v18-synthetic-acceptance}
\end{table}
We now want to vary $\sigma _{n}$ to see how the IMH acceptance
probabilities $\Pr (A|\sigma _{n})$ change with $\sigma _{n}$. We fix $n=16{,%
}000$, for the logistic model, taking $d_{n}=40,80,120,160,200,240,280$ and
also the value of $320$ (already reported). Each $\widehat{\sigma }_{n}$ is
measured from under the proposal.

Table~\ref{tab:v19-logistic-sigma-grid} gives the eight empirical acceptance
points plotted in Figure~1 (bottom panel) of the main paper. The theoretical
marginal acceptance rate is evaluated at each measured $\widehat{\sigma }%
_{n} $. It is apparent that in this (large n) case the observed acceptance
probabilities are very similar to those predicted (in the column $p_{A}$).

\begin{table}[tbp]
\centering
\par
{\small 
\begin{tabular}{rrrrrr}
\toprule $d$ & $\widehat\sigma$ & MCSE($\widehat\sigma$) & $\widehat p_A$ & 
MCSE($\widehat p_A$) & Gaussian $p_A$ \\ 
\midrule 40 & 0.3632 & 0.0022 & 0.80105 & 0.00182 & 0.79733 \\ 
80 & 0.7059 & 0.0039 & 0.61181 & 0.00316 & 0.61767 \\ 
120 & 1.0342 & 0.0056 & 0.46608 & 0.00296 & 0.46461 \\ 
160 & 1.4019 & 0.0073 & 0.32955 & 0.00346 & 0.32155 \\ 
200 & 1.6938 & 0.0090 & 0.23414 & 0.00380 & 0.23103 \\ 
240 & 2.0402 & 0.0106 & 0.15045 & 0.00286 & 0.14913 \\ 
280 & 2.4153 & 0.0125 & 0.08680 & 0.00269 & 0.08766 \\ 
320 & 2.7418 & 0.0140 & 0.05515 & 0.00179 & 0.05253 \\ 
\bottomrule &  &  &  &  & 
\end{tabular}
}
\caption{Fixed-$n$ logistic independent-acceptance curve, $n=16{,}000$. All
eight rows are empirical estimates from 20,000 reference draws and 100,000
posterior states per dimension. The Gaussian acceptance is $2\Phi(-\protect%
\widehat\protect\sigma_n/\protect\sqrt2)$; MCSE denotes a diagnostic Monte
Carlo standard error conditional on the realised dataset.}
\label{tab:v19-logistic-sigma-grid}
\end{table}

\paragraph{Correlated-proposal acceptance.}

For the correlated proposals where $\rho >0$ Figure~2 of the main paper
complements Figure~1 by plotting acceptance against $\rho $ for the three
logistic datasets of Table~\ref{tab:v18-synthetic-calibration}. Each point
averages $\min \{1,\exp (Z^{\prime }-Z)\}$ over 100,000 retained attempts
after 20,000 warm-up attempts; proposals are recorded before the
accept/reject decision. Error bars are $\pm 2$ batch Monte Carlo standard
errors. The Gaussian prediction is $2\Phi \{-\widehat{\sigma }_{n}\sqrt{%
(1-\beta _{\rho })/2}\}$, with each dataset's $\widehat{\sigma }_{n}$ held
fixed across $\rho $. The results are shown in the bottom panel of Figure 2
(main paper) for the logistic dataset with three different sizes. For each
value of $\rho $ over a grid, the Gaussian theoretical probability is
plotted, based on $\beta _{\rho }=\rho $, $\beta _{\rho }=\omega _{n}\rho
+(1-\omega _{n})\rho ^{3}$ and the observed correlation between $Z^{\prime }$
and $Z$. The empirical marginal acceptance probability (for each $\rho $ and
each of the 3 datasets) is also plotted (as boxes). There is extremely
strong agreement in all cases. For small $n=1000$ ($d=80$), however, the
acceptance probability based upon $\beta _{\rho }=\rho $ is a little higher
than the other 3 curves.

The top row of Figure~2 shows the MCMC results for the large logistic
dataset ($n=16{,}000$, $d=320$). With $\widehat{\sigma}_n=2.74$, we
chose $\rho=0.75$ following Table~1. From left to right, the histograms
show the current $Z$, the proposed $Z^\prime$ and the difference
$W=Z^\prime-Z$. The Gaussian densities use $\widehat{\sigma}_n$ and
either $\beta_\rho=\rho$ (red) or the measured reference-pair
correlation (green). The sample mean and variance of $W$ were
$-1.984$ and $4.074$, respectively.

\subsubsection{IACT sensitivity to reference and posterior variance}

A full MCMC\ run over a grid of 14 values of $\rho $ from $0.35$ to $0.98$
is carried out. Prior to the MCMC\ run $\widehat{\sigma }_{q}^{2}$ is
evaluated to estimate $\sigma _{q}^{2}=\func{Var}_{q}(Z)$, where $q$ is the
Laplace proposal. This is done for the six datasets considered for the
logistic and Poisson models (considered earlier, 3 datasets for each model)
as seen in Table G.1.4. The variance of $Z$ under $\pi ,$ $\widehat{\sigma }%
_{\pi }^{2}$, is also evaluated for each of the six datasets (using the
optimal choice of $\rho $) based on the MCMC run. There is clearly quite a
lot of discrepancy between $\widehat{\sigma }_{q}^{2}$ and $\widehat{\sigma }%
_{\pi }^{2}$ for smaller samples in the logistic model. This does not
contradict the results of Section 2 which describe the limiting behaviour.

The full MCMC runs are carried out (for the six datasets and over the grid
of 14 values of $\rho $) for 100,000 iterations after a burn in of 20,000.
The resulting IACT\ estimates are displayed in Figure~\ref%
{fig:g1-iact-two-variances} together with the theoretical bound (of Section
4, main paper) 
\begin{equation*}
\mathcal{B}_{0}=2A/(1-\rho )-1,\text{ }A=\mathbb{E}_{\pi _{Z}}[1/a(Z)],
\end{equation*}%
where $a(z)$ is the probability of accepting a proposal conditional on the
current Gaussian log error $Z=z$. These bounds are displayed using $\widehat{%
\sigma }_{q}^{2}$ and also $\widehat{\sigma }_{\pi }^{2}$.

The median of the IACTs of three regression parameters, with indices $%
\lfloor d/3\rfloor $, $\lfloor d/2\rfloor $ and $\lfloor 2d/3\rfloor $, is
plotted in Figure~\ref{fig:g1-iact-two-variances}. The shaded region spans
the smallest and largest of the three coordinate IACT estimates at each
$\rho$. The median IACT generally lies between the
two curves $\mathcal{B}_{0}$, based upon $\widehat{\sigma }_{q}^{2}$ and $%
\widehat{\sigma }_{\pi }^{2}$. All curves flatten around the optimal value,
so for all the Poisson datasets the IACT is fairly flat between $\rho =0.5$
to $0.85$. These curves are less flat for the logistic datasets as $\widehat{%
\sigma }_{q}^{2}$ and $\widehat{\sigma }_{\pi }^{2}$ are larger. However,
for $n=16,000$ it can be seen from Figure ~\ref{fig:g1-iact-two-variances}
(top right) that there is not much difference in IACT over the range $\rho
=0.6$ to $0.8$.

\begin{table}[tbp]
\centering{\small 
\begin{tabular}{lrrrr}
\toprule Model & $n$ & $d$ & $\widehat\sigma_q^2$ & $\widehat\sigma_\pi^2$
\\ 
\midrule Logistic & 1,000 & 80 & 10.3040 & 18.2780 \\ 
Logistic & 4,000 & 160 & 7.8863 & 10.6196 \\ 
Logistic & 16,000 & 320 & 7.5173 & 8.7187 \\ 
Poisson & 1,000 & 135 & 6.1265 & 6.0151 \\ 
Poisson & 4,000 & 270 & 4.9621 & 4.9451 \\ 
Poisson & 16,000 & 540 & 4.8751 & 4.7466 \\ 
\bottomrule &  &  &  & 
\end{tabular}
}
\caption{Proposal and posterior log-error variance estimates.}
\end{table}

\begin{figure}[tbp]
\centering
\includegraphics[width=.80%
\textwidth]{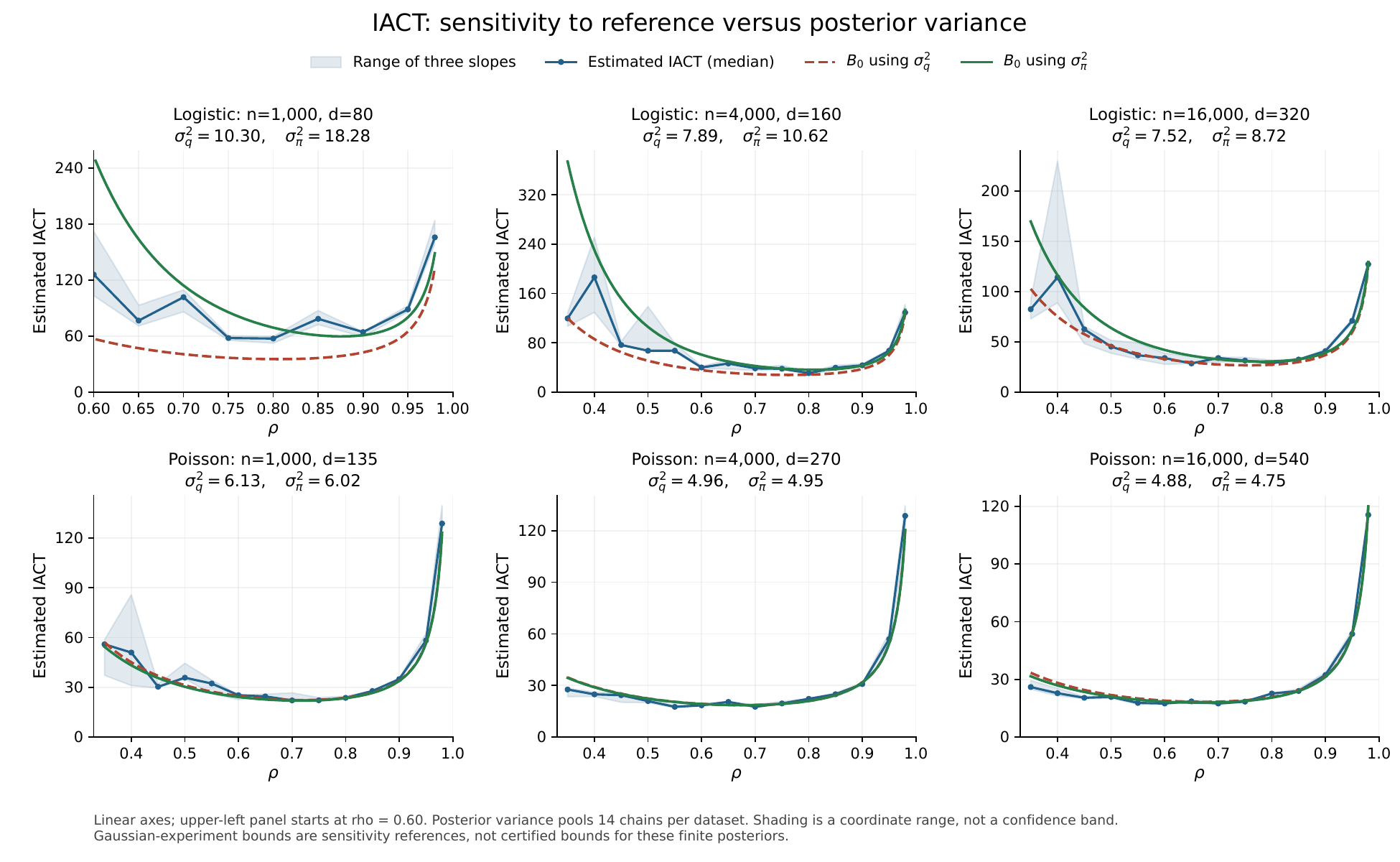}
\caption{Observed-likelihood logistic and Poisson IACTs, with Gaussian
comparators calibrated using proposal and posterior log-error variances. The
top-left panel starts at $\protect\rho =0.60$; other panels retain the full
grid.}
\label{fig:g1-iact-two-variances}
\end{figure}
Before looking at the two non-Gaussian state space models for which the
likelihood is unavailable, we will briefly describe the particular block
particle filter used for the likelihood estimation in Section \ref%
{sec:aux_fiter}. We will also look at the Laplace method for the
construction of the proposal of the parameters in Section \ref{sec:laplace}.

\clearpage

\subsection{Block auxiliary particle filtering\label{sec:aux_fiter}}

\label{app:g2-block-apf}

We evaluate state-space likelihoods by auxiliary particle filtering (APF) %
\citep{pittshephard1999} using a block proposal \citep{pittshephard2001},
treating a contiguous trajectory segment as one proposal. Unlike the
bootstrap filter \citep{gordonetal1993}, which propagates from the state
transition before weighting by the next observation, the block proposal uses
all observations in its segment. The construction below describes both
implementations, distinguishing their defensive components. The local
Gaussian block proposals follow the approach of \citet{shephardpitt1997},
who use quadratic observation expansions and Gaussian simulation smoothing.
Here the blocks enter a forward particle filter, conditional on their
incoming state, rather than a two-boundary MCMC update of the latent path.

Fix the static parameter $\theta $ and write $T$ for the series length. For
a block $s{:}t$ of length $b=t-s+1$, let $a_{j}=x_{s-1}^{(j)}$ be particles
with weights $w_{j}\geq 0$, $\sum_{j}w_{j}=1$, and write 
\begin{equation*}
\psi _{j}(x_{s:t})=p_{\theta }(x_{s:t}\mid a_{j})\prod_{u=s}^{t}p_{\theta
}(y_{u}\mid x_{u}).
\end{equation*}%
For the first block, the stationary initial distribution replaces
conditioning on $a_{j}$. Choose positive auxiliary weights $r_{j}$ and
proper block proposal densities $q_{j}=q(x_{s:t}|a_{j})$, which will depend
also on $y_{s:t}$. For each of the $N$ particles, select an ancestor
$A_i$ with probabilities proportional to $w_jr_j$ and draw a block
$X_i=x_{s:t}^{(i)}$ from $q_{A_i}$. Set
\begin{equation*}
W_{i}=\frac{\psi _{A_{i}}(X_{i})}{r_{A_{i}}q_{A_{i}}(X_{i})},\qquad \widehat{%
L}_{s:t}=\left( \sum_{j}w_{j}r_{j}\right) \frac{1}{N}\sum_{i=1}^{N}W_{i}.
\end{equation*}%
For the next block we retain the terminal states $x_t^{(i)}$ with
normalised weights $W_i/\sum_{\ell=1}^N W_\ell$.
Conditional on the incoming particle cloud,
the increment has expectation $\sum_{j}w_{j}\int \psi _{j}(x)\,dx$.
Multiplying the successive increments gives the standard nonnegative
unbiased likelihood estimator under unbiased ancestor resampling %
\citep{delmoral2004,pittetal2012}. With this setup for the block APF we now
describe how to choose the auxiliary weights $r_{j}$ and the proposal
densities $q_{j}=q(x_{s:t}|a_{j}).$

As \citet{carpenteretal1999} point out, a single resampling step
suffices in place of the two in the original APF of
\citet{pittshephard1999}. Here we resample when selecting ancestors
with probabilities proportional to $w_jr_j$. We choose $r_j$ and $q_j$
to control the variability of $W_i$ and, where possible, to bound it
from above.

\paragraph{Log-concave observation densities with a Gaussian state: a
common-centre Gaussian defence.}

Write $x=x_{s:t}$ for the states updated jointly. As in the dynamic
logistic model of Appendix~\ref{app:g3-dynamic-logistic}, suppose the
block log likelihood $\ell(x)=\sum_{u=s}^t\log p_\theta(y_u\mid x_u)$
is concave and the conditional state prior given $a_j$ is Gaussian with
mean $\mu_j$ and covariance $\Sigma$. Then
$\psi_j(x)=e^{\ell(x)}\varphi_\Sigma(x-\mu_j)$, where $\varphi_\Sigma$
is the centred Gaussian density with covariance $\Sigma$.
Put $J=\Sigma^{-1}\succ 0$ and, for this presentation, suppose the
local optimization has converged to the exact mode $h_{j}$ of $\psi _{j}$.
Then $\nabla \ell (h_{j})=J(h_{j}-\mu _{j})$; write $K_{j}=-\nabla ^{2}\ell
(h_{j})\succeq 0$. Concavity of $\ell $, followed by completing the square
using the mode equation, gives an envelope centred at the same point: 
\begin{equation*}
\psi _{j}(x)\leq c_{j}\varphi _{\Sigma }(x-h_{j}),\qquad c_{j}=\exp
\!\left\{ \ell (h_{j})-\tfrac{1}{2}(h_{j}-\mu _{j})^{\mathsf{T}}J(h_{j}-\mu
_{j})\right\} \leq 1.
\end{equation*}%
The last inequality uses the Bernoulli likelihood bound. Following %
\citet{hesterberg1995}, mix the local Gaussian approximation with a broader
Gaussian having the same centre: 
\begin{equation}
q_{j}(x)=(1-\varepsilon )\varphi _{(J+K_{j})^{-1}}(x-h_{j})+\varepsilon
\varphi _{\Sigma }(x-h_{j}),\qquad r_{j}=c_{j}\sqrt{\frac{\det J}{\det
(J+\delta _{j}K_{j})}}.  \label{eq:block_proposal}
\end{equation}%
Let $\varepsilon \in (0,1)$ be the mixture probability and $\kappa >0$ the
trace cap. Set $\delta _{j}=\min \{1,\kappa /\func{tr}(\Sigma K_{j})\}$,
taking $\delta _{j}=1$ when the trace is zero. Since $\log \det (I+A)\leq 
\func{tr}(A)$ for $A\succeq 0$, 
\begin{equation*}
W_{i}\leq \frac{c_{A_{i}}}{\varepsilon r_{A_{i}}}\leq \frac{\exp \{\delta
_{A_{i}}\func{tr}(\Sigma K_{A_{i}})/2\}}{\varepsilon }\leq \frac{e^{\kappa
/2}}{\varepsilon }.
\end{equation*}%
With $\kappa =1$ and $\varepsilon =.05$, the bound is $32.97$ uniformly in
ancestor and path. This argument uses concavity of $\ell $ and exact
stationarity at $h_{j}$, not unimodality alone. A simple way of thinking
about the proposal $q_{j}(x)$ is that if $\varepsilon =0$ it is a standard
second order approximation to $\ell (x)$ around the mode $h_{j}$ of $\psi
_{j}(x)$. If $\varepsilon =1,$we have a first order (so upper bounding)
approximation to $\ell (x)$ around the mode of $\psi _{j}(x)$.

The tuning parameter $\kappa $, which in turn drives $\delta _{j}$, only
enters the construction of the weights on the ancestor $r_{j}$. If $\delta
_{j}=0$ (by setting $\kappa =0$), we simply obtain $r_{j}=c_{j}$, the first
stage weight resulting from a first order approximating for $\ell (x)$
around $h_{j}$. This is typically very disperse. If $\delta _{j}=1$ (by
setting $\kappa $ very large), we simply obtain $r_{j}=c_{j}\sqrt{\det
J/\det (J+K_{j})}$, the Laplace approximation to the integral of $\psi
_{j}(x)$ wrt $x,$ around $h_{j}$.

\emph{Implementation.} The recorded logistic runs use three Newton updates.
At an approximate centre $\widetilde{h}_{j}$, the defensive Gaussian is
shifted to $\nu _{j}=\mu _{j}+\Sigma \nabla \ell (\widetilde{h}_{j})$, with
the tangent-envelope normalizer; the prior envelope is used instead if its
normalizer is smaller. The auxiliary weight uses that same envelope
normalizer. This retains the bound without exact convergence and reduces to
the common-centre construction at the mode.

We use $\varepsilon =0.05$ for both the logistic and the factor SV examples
considered. We also set $\kappa =1$ for the dynamic state logistic example.

\paragraph{Bounded observation densities with a Gaussian state: a joint
ancestor--path defence.}

For the factor SV model in Appendix~\ref{app:g4-factor-sv}, the block
log likelihood $\ell(x)$ need not be concave, but it is bounded above
for each fixed $\theta$. Write $p_j(x)=p_\theta(x_{s:t}\mid a_j)$ for
the conditional Gaussian state prior, so that
$\psi_j(x)=e^{\ell(x)}p_j(x)$.

We assume that $p_{\theta }(y_{u}\mid x_{u})\leq C_{u}(\theta )$ and so $%
\ell (x)\leq \log C_{s:t}(\theta )$, where $C_{s:t}(\theta
)=\prod_{u=s}^{t}C_{u}(\theta )$. For the factor SV model, the QR
observation calculation in Appendix~\ref{app:g4-factor-sv} supplies these
known, positive, state-independent constants.

For brevity we will denote $q_{j}^{G}(x)=\varphi _{(J+K_{j})^{-1}}(x-h_{j})$%
, the Laplace based proposal used in the previous section, and $d_{j}=c_{j}%
\sqrt{\det J/\det (J+K_{j})}$, the Laplace approximation to the integral of $%
\psi _{j}(x)$ wrt $x,$ around $h_{j}$. Note the requirement that $%
J+K_{j}\succ 0$ may need to be enforced. Define $\bar{d}=\sum_{j}w_{j}d_{j}$%
, and set 
\begin{equation*}
r_{j}=(1-\varepsilon )\frac{d_{j}}{\bar{d}}+\varepsilon ,\qquad q_{j}(x)=%
\frac{(1-\varepsilon )(d_{j}/\bar{d})q_{j}^{G}(x)+\varepsilon p_{j}(x)}{r_{j}%
}.
\end{equation*}%
These choices give $\sum_{j}w_{j}r_{j}=1$ and the joint proposal $%
w_{j}r_{j}q_{j}(x)$. The defensive component has total mass $\varepsilon $
and draws an ancestor from $w_{j}$, followed by its conditional state prior $%
p_{j}(x)$. Note the construction for the block proposal $q_{j}(x)$ is very
similar to (\ref{eq:block_proposal}) with the main difference being support
on the state prior $p_{j}(x)$ centred on $\mu _{j}$ rather than centring on $%
h_{j}$.

Substituting into the original APF correction gives 
\begin{equation*}
\frac{W_{i}}{C_{s:t}(\theta )}=\frac{\exp \{\ell (X_{i})\}}{C_{s:t}(\theta )}%
\frac{p_{A_{i}}(X_{i})}{(1-\varepsilon )(d_{A_{i}}/\bar{d}%
)q_{A_{i}}^{G}(X_{i})+\varepsilon p_{A_{i}}(X_{i})}\leq \frac{1}{\varepsilon 
}.
\end{equation*}%
Conditional on ancestor $j$, the defensive-branch probability is $%
\varepsilon /r_{j}$. This joint construction yields $r_{j}q_{j}(x)\geq
\varepsilon p_{j}(x)$, so no trace cap $\kappa $ is required. The
implementation computes these scaled corrections, then restores $\log
C_{s:t}(\theta )$ in the log-likelihood increment. At $\varepsilon =.05$ the
scaled-weight bound is 20.

\paragraph{Computational cost and resampling}

The Gaussian calculations use the precision (inverse variance) matrices:
tridiagonal for the scalar AR(1) model and block-tridiagonal for the
three-state SV model. Banded Cholesky factorization, solves, log
determinants and simulation avoid dense inversion. For fixed latent
dimension and a fixed number of local Newton steps, the work per particle is 
$O(b)$ per block and hence $O(NT)$ over the series, since block lengths sum
to $T$. Increasing block length therefore introduces no extra powers of $b$
into the leading cost. Memory, optimisation iterations and weight
variability can still change; SV uses adaptive local iterations. Logistic's
trace calculation is also linear in $b$, using only the prior marginal
variances and the diagonal of $K_{j}$. These derivatives are with respect to
the latent states, not the $d$ static parameters; no estimated
parameter-likelihood gradient is needed for the MCMC proposal.

The logistic block APF sorts incoming scalar boundary states and uses
independent stratified thresholds $(i+U_{i})/N$, $i=0,\ldots ,N-1$, where $%
U_{i}\overset{\mathrm{iid}}{\sim }\func{Unif}(0,1)$. The logistic bootstrap
comparisons instead use either sorted systematic thresholds $(i+U)/N$ with
one shared uniform, or ordinary multinomial resampling with $N$ independent
uniforms. These are distinct schemes \citep{carpenteretal1999,doucetal2005};
systematic sampling typically does better than multinomial sampling.

For the dynamic logistic model in Appendix~\ref{app:g3-dynamic-logistic},
the block APF requires over $100$ times fewer particles than the standard
bootstrap filter (SBF) with systematic resampling and over $200$ times fewer
than the SBF with multinomial resampling, at approximately the same
log-likelihood error variance.

For the factor-SV model in Appendix~\ref{app:g4-factor-sv}, the block APF at 
$N=400$ gives mean log-likelihood error variance 1.36 at six posterior
parameter draws, compared with $28.86$ and $38.95$ for the systematic and
multinomial SBFs at $N=1{,}000$. Assuming inverse-$N$ variance scaling,
these estimates suggest particle-count reductions of about $53$-fold and $72$%
-fold, respectively. These are extrapolations, not measured equal-variance
comparisons or CPU-speedup factors. Note that the size of the blocks\ in the
APF has little impact upon the computations due to the band structure of the
precision (inverse variance) matrices.

\subsubsection{Constructing the Gaussian parameter reference by nested
Laplace approximation\label{sec:laplace}}

\label{app:g2-nested-laplace} The Gaussian parameter reference and the block
proposals above serve different purposes. The former is fitted once to
approximate the marginal parameter posterior; the particle filter supplies
the likelihood estimates used in PMH. The following construction applies
when accurate state quadrature is impractical.

Let $h=(h_1,\ldots,h_T)\in\mathbb{R}^{mT}$ be the full latent path, with $%
m=1 $ for dynamic logistic and $m=3$ for factor SV. Parameter derivatives
and prior densities are expressed in the sampled coordinates, including any
required prior Jacobians. Write $\ell(\theta,h)=\log p_\theta(y,h)$.

\begin{quote}
\textbf{Nested Laplace construction of $q(\theta)$.}
\end{quote}

\begin{enumerate}
\item Initialise a trial static parameter $\theta$ and a latent-path guess.

\item At this $\theta$, maximise $\ell(\theta,h)$ over $h$ to obtain $%
\widehat h(\theta)$. Compute the positive-definite negative Hessian $%
K_h(\theta)=-\nabla_h^2\ell(\theta,\widehat h(\theta))$, exploiting its
banded structure.

\item Evaluate the approximate marginal log posterior, up to a constant, 
\begin{equation*}
\widetilde\ell_{\mathrm{post}}(\theta) =\log p(\theta)+\ell(\theta,\widehat
h(\theta)) +\frac{mT}{2}\log(2\pi)-\frac12\log|K_h(\theta)|.
\end{equation*}

\item Update $\theta$ to increase this objective and repeat steps 2--3. For
numerical derivatives, refit the state mode and recompute the determinant at
every perturbed parameter value; do not hold the states fixed.

\item At the converged marginal mode $\widehat{\theta }$, compute $H_{\theta
}=-\nabla _{\theta }^{2}\widetilde{\ell }_{\mathrm{post}}(\widehat{\theta })$
and set $q(\theta )=\mathcal{N}(\widehat{\theta },H_{\theta }^{-1})$. Check
the score, positive curvature and sensitivity to derivative step size.
\end{enumerate}

The integration term is $3T\log (2\pi )/2$ for factor SV and $T\log (2\pi
)/2 $ for dynamic logistic. The determinant term distinguishes this
objective from maximising the joint state--parameter density.

The conditional state posterior is strictly log-concave for the dynamic
logistic model (Appendix~\ref{app:g3-dynamic-logistic}). We examined
the nested Laplace approximation separately for this model, using
quadrature to fit $q$ for the reported PMH runs. For factor SV
(Appendix~\ref{app:g4-factor-sv}) we used the nested Laplace
approximation. The previous state mode can be used to initialise each
inner optimisation. Here there may be several modes, and a single mode may account
for only part of the posterior mass.
One can check sensitivity to the starting values by varying both the
initial state path at fixed $\theta$ and the initial parameter vector.

\clearpage

\subsection{Dynamic-logistic state-space experiment}

\label{app:g3-dynamic-logistic}

\subsubsection{Model and computational design}

We consider a synthetic dynamic-logistic model with $T=4{,}000$
observations, one latent state and $d=160$ regression coefficients: 
\begin{equation*}
y_{t}\mid x_{t},\theta \sim \func{Bernoulli}\!\left[ \func{logit}%
^{-1}(z_{t}^{\mathsf{T}}\theta +x_{t})\right] ,\qquad
x_{t}=0.8x_{t-1}+0.6\epsilon _{t},
\end{equation*}%
where $\epsilon _{t}\overset{\mathrm{iid}}{\sim }\mathcal{N}(0,1)$ and $%
x_{1}\sim \mathcal{N}(0,1)$. The AR parameters are fixed. The design has an
intercept and $159$ independent standard-Normal covariates. The generating
intercept is zero and the observed sample contains $2,023$ ones, giving a
balanced response sample. Independent $\mathcal{N}(0,25)$ priors, with 25
denoting variance,
are assigned to the regression coefficients.

With a single latent state we can evaluate the marginal likelihood
numerically by sequential one-dimensional Gauss--Hermite quadrature
with 40 nodes. We use the resulting marginal posterior mode
$\widehat\theta$ and curvature $H=-\nabla^2\log\pi(\widehat\theta)$
to fit $q=\mathcal N_d(\widehat\theta,H^{-1})$.
In whitened coordinates $g=H^{1/2}(\theta -\widehat{%
\theta })$ the proposal is $g^{\prime }=\rho g+\sqrt{1-\rho ^{2}}\,\xi $,
with $\xi \sim \mathcal{N}_{d}(0,I)$. Likelihood estimates come from the
block auxiliary particle filter in Appendix~\ref{app:g2-block-apf}, with
bounded correction weights and exact importance corrections. The chosen
block size is $B=400$ after experimentation and each run of the filter has
initial block length $B+U$, where $U$ is uniform on $\{0,\ldots ,B-1\}$,
followed by length-$B$ blocks and a final remainder. Proposed likelihood
randomness is independent of the current realization. Rejections retain both
the likelihood estimate and partition.

Using the quadrature likelihood, we evaluated
$Z=\log\pi(\theta)-\log q(\theta)$ up to an additive constant at
$8{,}192$ independent draws from $q$. The sample variance was
$\widehat\sigma_q^2=4.3727$. A separate calculation using $1{,}024$
Gaussian probes of the third derivative gave
$\widehat\omega=\widehat V_1/(\widehat V_1+\widehat V_3)=0.9587$.

\textbf{MCMC runs.} At $N=3$, the measured PF log-noise variance is $\sigma
_{P}^{2}=0.981$. We varied $\rho $ over 15 settings from $0.35$ to $0.98$ at
this particle count. We also separately varied $N\in \{2,3,4,5,6,8,12,16\}$
at $\rho =0.658$, yielding different $\sigma _{P}^{2}$. There are two
repetitions (independent MCMC runs) per setting, normally $3,000$ warm-up
plus $12,000$ retained attempts, extended to $5,000$ and $30,000$ for $\rho
\geq 0.90$.

The MCMC chains were run in Ox. For each $N$ we estimated the conditional
variance of the log likelihood estimator at the mode and at eight
posterior draws. We report the average over the eight draws as
$\widehat\sigma_P^2$, using the mode as a separate check.

For the theoretical comparisons we take the midpoint of the reference
and posterior variance estimates, $4.3727$ and $5.7331$, giving
$\widehat\sigma_{\mathrm{eff}}^2=5.0529$. The predicted acceptance
probability is
\begin{equation*}
p_{A}\simeq 2\Phi \!\left[ -\sqrt{\{(1-\rho )\widehat{\sigma }_{\mathrm{eff}%
}^{2}+\sigma _{P}^{2}\}/2}\right] .
\end{equation*}%
The theoretical calculations in Table~\ref{tab:dyn_logistic_profile}
and Figure~\ref{fig:dyn_logistic_profile} use $\beta_\rho=\rho$.
We average the Metropolis acceptance probabilities over all retained
iterations of both runs for the table. The figure shows each run
separately with batch-means error bars. The Gaussian predictions are
close to the observed probabilities for both profiles.

\begin{table}[tbp]
\centering
\par
{\small 
\begin{tabular}{rrrrrrr}
\toprule $\rho$ & $N$ & $\sigma_P^2$ & Observed (\%) & Theory (\%) & IACT & $%
\mathcal{B}_0^P$ \\ 
\midrule 0.350 & 3 & 0.981 & 14.45 & 14.42 & 58.6 & 87.6 \\ 
0.640 & 3 & 0.981 & 24.68 & 23.67 & 33.7 & 42.9 \\ 
0.658 & 3 & 0.981 & 25.04 & 24.45 & 34.7 & 42.5 \\ 
0.800 & 3 & 0.981 & 32.15 & 31.84 & 38.6 & 47.7 \\ 
0.950 & 3 & 0.981 & 44.08 & 43.23 & 96.1 & 136.7 \\ 
0.980 & 3 & 0.981 & 47.43 & 46.20 & 217.1 & 325.0 \\ 
\midrule 0.658 & 2 & 1.511 & 21.21 & 20.32 & 43.2 & 67.2 \\ 
0.658 & 3 & 0.981 & 25.04 & 24.45 & 34.7 & 42.5 \\ 
0.658 & 4 & 0.767 & 26.56 & 26.40 & 35.7 & 35.4 \\ 
0.658 & 5 & 0.572 & 27.84 & 28.35 & 32.4 & 30.1 \\ 
0.658 & 6 & 0.470 & 28.77 & 29.45 & 32.1 & 27.7 \\ 
0.658 & 8 & 0.363 & 31.32 & 30.66 & 27.2 & 25.3 \\ 
0.658 & 12 & 0.237 & 31.72 & 32.15 & 25.7 & 22.9 \\ 
0.658 & 16 & 0.178 & 34.83 & 32.89 & 21.2 & 21.8 \\ 
\bottomrule &  &  &  &  &  & 
\end{tabular}
}
\caption{Latent logistic model ($T=4{,}000$, $d=160$).
The upper panel varies $\rho$ at $N=3$ and the lower panel varies $N$
at $\rho=0.658$. The observed IACT is the median of the 318 slope
IACT estimates (159 per run). The Gaussian upper bound is
$\mathcal B_0^P=2A_P/(1-\rho)-1$.}
\label{tab:dyn_logistic_profile}
\end{table}
\begin{figure}[tbp]
\centering
\includegraphics[width=.80%
\textwidth]{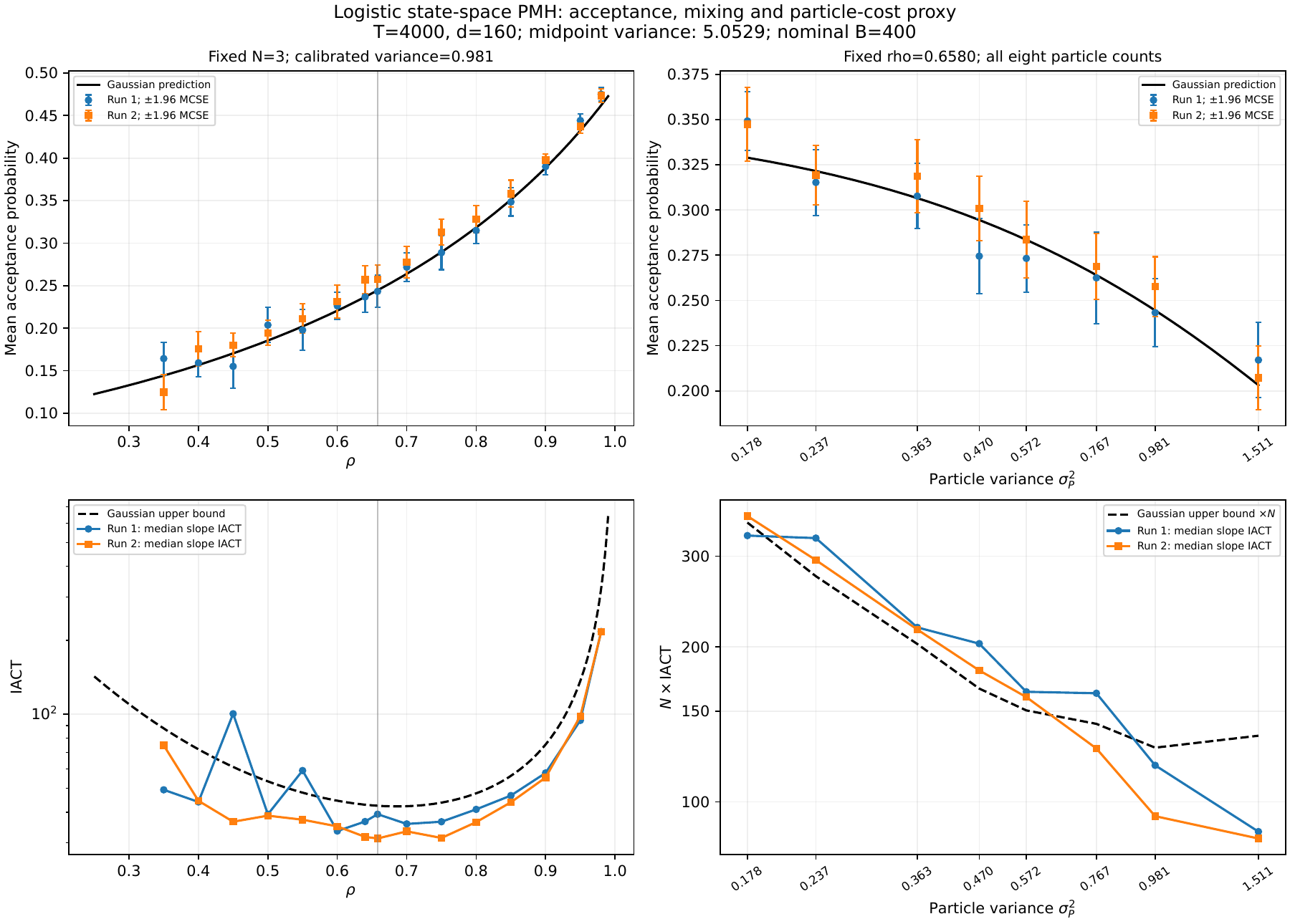}
\caption{Latent logistic model ($T=4{,}000$, $d=160$).
Acceptance and IACT profiles at nominal $B=400$. The left column
varies $\protect\rho $ at $N=3$; the right varies $N$ at $\protect\rho %
=0.658 $. Runs 1 and 2 are shown separately. Acceptance error bars are $\pm
1.96$ batch-mean MCSE for each run. In the lower panels, each point is a
run's median IACT across all slope parameters; the bottom-right panel
multiplies it by $N$. Dashed curves show the upper bound, using $\protect%
\sigma ^{2}=5.053$ and $\protect\beta _{\protect\rho }=\protect\rho $,
multiplied by $N$ in the bottom-right panel.}
\label{fig:dyn_logistic_profile}
\end{figure}
Let $a_P$ denote the acceptance probability conditional on the current
log errors $Z$ and $Z_P$. For a linear coordinate in the Gaussian model,
Section~5 gives
\[
 \mathrm{IACT}\leq \frac{2A_P}{1-\rho}-1,\qquad
 A_P=\mathbb E_{\pi_Z\otimes\pi_P}[1/a_P].
\]

We also estimated $\omega$ from the two runs at $\rho\simeq0.658$
and $N=3$. Evaluating both log likelihoods by quadrature excludes
particle noise and gives $\widehat{\operatorname{Var}}(Z^\prime-Z)=3.6354$.
With $\widehat\sigma_{\mathrm{eff}}^2=5.0529$ this gives
\[
 \widehat\beta_\rho
 =1-\frac{\widehat{\operatorname{Var}}(Z^\prime-Z)}
               {2\widehat\sigma_{\mathrm{eff}}^2}=0.6403,\qquad
 \widehat\omega=\frac{\widehat\beta_\rho-\rho^3}{\rho-\rho^3}=0.9525,
\]
close to the derivative estimate of $0.9587$.

\subsubsection{Bootstrap-filter particle requirements}

Table~\ref{tab:APF_dynlogistic} compares the block APF ($B=400$)
with a one-step bootstrap filter (SBF) using sorted systematic or
multinomial resampling. For each bootstrap scheme we computed $256$
independent likelihood estimates at each of the eight posterior draws
used to calibrate the APF.
\begin{table}[tbp]
\centering{\small 
\begin{tabular}{lrrr}
\toprule Filter & $N$ & Mean $\sigma_P^2$ & Conditional MCSE \\ 
\midrule Bootstrap, sorted systematic & 320 & 1.055 & 0.033 \\ 
Bootstrap, multinomial & 688 & 1.099 & 0.035 \\ 
Block APF, $B=400$ & 3 & 0.981 & --- \\ 
Block APF, $B=400$ & 2 & 1.511 & --- \\ 
\bottomrule &  &  & 
\end{tabular}
}
\caption{Latent logistic model ($T=4{,}000$, $d=160$).
Comparison of filters for log-likelihood estimation. The standard
one step bootstrap performance is compared to the performance of the block-APF
filter with block size $400$.}
\label{tab:APF_dynlogistic}
\end{table}
At broadly comparable log variance near one, the block APF uses
approximately $107$ times fewer particles than sorted systematic bootstrap
and $229$ times fewer than multinomial bootstrap, while attaining slightly
lower variance. These are clearly significant savings. It should be noted
that whilst the size of the block, $B$, does not really have any impact on
computation time (due to the banded precision matrices), the APF is more
expensive than the SBF by about a factor of $4$. The APF\ has not been fully
optimised.

\clearpage

\subsection{Factor stochastic-volatility experiment}

\label{app:g4-factor-sv}

\subsubsection{Data, model and inferential target}

The principal experiment uses $T=4{,}000$ daily observations on $S=49$
stocks, from 15 October 2010 to 11 September 2026. The stocks belong to
three main sectors: information technology, financials and health care.
For adjusted closing prices $P_{it}$, we calculate percentage log returns
$r_{it}=100\log(P_{it}/P_{i,t-1})$ and subtract each stock's mean over
the sample window, giving $y_{it}=r_{it}-T^{-1}\sum_{u=1}^T r_{iu}$.

\citet{jacquieretal1994} analyse univariate stochastic volatility.
For the vector of returns $y_t$ we use a factor stochastic volatility
model \citep{jacquieretal1995,pittshephard1999sv},
\begin{equation}
y_{t}\mid h_{t},\theta \sim \mathcal{N}_{S}\!\{0,\beta \func{diag}%
(e^{h_{t}})\beta ^{\mathsf{T}}+\Sigma _{\varepsilon }\},
\end{equation}%
where $\beta$ is an $S\times K$ matrix of factor loadings and
$\Sigma_\varepsilon$ is the diagonal covariance matrix of the
idiosyncratic errors. For $k=1,\ldots,K$,
\begin{equation*}
h_{kt}=\mu _{k}+\phi _{k}(h_{k,t-1}-\mu _{k})+\tau _{k}\epsilon _{kt},\qquad
\epsilon _{kt}\overset{\mathrm{iid}}{\sim }\mathcal{N}(0,1).
\end{equation*}%
The three volatility processes are independent a priori, with stationary
initial distributions $h_{k1}\sim \mathcal{N}(\mu _{k},\tau _{k}^{2}/(1-\phi
_{k}^{2}))$. The Gaussian factors themselves are integrated out
analytically. The first three rows of the loading matrix $\beta $ form a
unit lower triangular matrix for identification purposes. We choose $K=3$
factors for this model applied to this dataset. There are $3S-6=141$ free
parameters in $\beta $, $9$ SV parameters (3 for each log-volatility) and $%
S=49$ residual variances, the diagonal elements of $\Sigma _{\varepsilon }$.
Consequently the total number of parameters is $199$.

We assign independent priors, with the first applying only to the free
loadings,
\begin{eqnarray*}
\beta _{ik} &\sim &\mathcal{N}(0,2),\quad \log (\Sigma _{\varepsilon
,ii})\sim \mathcal{N}(0,2), \\
\mu _{k} &\sim &\mathcal{N}(0,1),\quad a_{k}\sim \mathcal{N}(4.37,1),\quad
b_{k}\sim \mathcal{N}(0,1),
\end{eqnarray*}%
where $a_{k}=\log \{(1+\phi _{k})/(1-\phi _{k})\}$ and $b_{k}=\log \{\tau
_{k}^{2}/(1-\phi _{k}^{2})\}$. We sample the intercept
$c_k=(1-\phi_k)\mu_k$ together with $a_k$ and $b_k$. Since
$\mu_k=c_k/(1-\phi_k)$, the log prior in the sampled coordinates
includes the log Jacobian $-\sum_k\log(1-\phi_k)$.
\begin{table}[tbp]
\centering{\small 
\begin{tabular}{ll}
\toprule Item & Settings \\ 
\midrule Data / static dimension & $T=4{,}000$, $S=49$, three factors, $%
d=199 $ \\ 
Chains / attempted iterations & Six independent chains, 10,000 each \\ 
Warm-up excluded / retained & 1,000 per chain / 54,000 occupied states \\ 
Parameter proposal / PF & $\rho=0.85$, $N=400$, $B=100$ \\ 
\bottomrule & 
\end{tabular}
}
\caption{Latent factor SV model ($T=4{,}000$, 49 stocks).
Factor SV MCMC data and setup for daily returns of 49 S\&P~500
stocks, 15 October 2010--11 September 2026.}
\label{tab:FSVsettings}
\end{table}

We construct $q(\theta)$ by the nested Laplace approximation in
Appendix~\ref{sec:laplace} and use the block APF of
Appendix~\ref{app:g2-block-apf} with $N=400$ particles and $40$ blocks
of length $B=100$ (Table~\ref{tab:FSVsettings}). The local Gaussian
precision is block tridiagonal and is regularised when necessary to
ensure positive definiteness.

\begin{samepage}
To obtain the observation bound in Appendix~\ref{app:g2-block-apf}, put
$z_t=\Sigma_\varepsilon^{-1/2}y_t$ and take the thin QR factorisation
$\Sigma_\varepsilon^{-1/2}\beta=QR$. The conditional covariance of $z_t$
is the identity on the orthogonal complement of the columns of $Q$
and has eigenvalues at least one on their span. Hence
\[
 p_\theta(y_t\mid h_t)\le C_t(\theta)
 =(2\pi)^{-S/2}|\Sigma_\varepsilon|^{-1/2}
 \exp\!\left\{-\tfrac12\|(I_S-QQ^{\mathsf T})z_t\|^2\right\}.
\]
With prior-branch probability $\varepsilon=0.05$ in the joint
ancestor--path mixture, the scaled correction weights
$W_i/C_{s:t}(\theta)$ are therefore bounded by $1/\varepsilon=20$.
\end{samepage}

\subsubsection{Separating proposal discrepancy from particle noise}

Write $Z=\log\pi(\theta)-\log q(\theta)$ for the normalized log
discrepancy and $Z_P=\log\widehat{\pi}_N(\theta,u)-\log\pi(\theta)$.
For $N=400$, 50 fresh PF estimates at each of 60 saved posterior
parameter states gave a mean conditional log-likelihood variance of 1.352.
A separate check at six posterior states gave 1.36. We use
$\widehat{\sigma}_P^2=1.36$ throughout the following theory comparisons.
Subtracting the PF variance from the variance of the retained
PF-inclusive log error gives $\widehat{\sigma}^2=13.369$.
This posterior-based estimate relies on the Gaussian approximation
and approximate independence of $Z$ and $Z_P$. We also estimate the
variance under $q$ separately below.

For the combined predecision difference
$D=Z_P^\prime+Z^\prime-(Z_P+Z)$, Section 5.2 gives
\[
D\simeq\mathcal N(-c,2c),\qquad
c=\sigma_P^2+(1-\beta_\rho)\sigma^2.
\]
At $\rho=0.85$, the measured mean and variance of $D$ are $-3.367$ and
$7.294$. Hence
\[
\widehat{\beta}_{.85}
=1-\frac{7.294-2(1.36)}{2(13.369)}=0.829,\qquad
\widehat{\omega}
=\frac{\widehat{\beta}_{.85}-.85^3}{.85-.85^3}=0.911.
\]
Using $\beta_\rho=\omega\rho+(1-\omega)\rho^3$, this suggests that the
linear component dominates. These indirect estimates are noisy; for
consistency with Table 2, all theoretical tables and curves below use
the approximation $\beta_\rho=\rho$.
For comparison, the earlier noise-corrected estimate
$\widehat{\sigma}_q^2=11.222$ used 512 independent draws from $q$, with
two fresh $N=200$ PF estimates per draw. We also show predictions using
this $q$-based calibration, retaining $\sigma_P^2=1.36$ for the $N=400$
main run in both comparisons.

\subsubsection{Main MCMC\ results }

Observed post-warm-up acceptance is \textbf{19.974\%}; the mean recorded
acceptance probability is \textbf{20.089\%}. Their small difference is the
ordinary randomness of the accept/reject uniforms.

The median parameter IACT is \textbf{87.1}; the 90th percentile is 105.8 and
the largest parameter median is 141.2. These summarize, for each parameter,
the median of six within-chain Geyer initial-monotone-sequence IACT
estimates, then summarize across the 199 parameters. They are not obtained
by dividing the pooled sample count by bulk ESS.

Rank-normalized split/folded diagnostics give maximum $\widehat R=1.0355$,
minimum bulk ESS 263.7 and median bulk ESS 568.1. Of 199 sampled
coordinates, 112 have $\widehat R>1.01$. The largest $\widehat R$ belongs to
the BMY loading on factor 3; the smallest bulk ESS belongs to the REGN
loading on factor 3.

\begin{table}[tbp]
\centering{\small 
\begin{tabular}{lrrrr}
\toprule Selected parameter & Median IACT & $\widehat R$ & Bulk ESS & $N_{%
\mathrm{MCMC}}/\mathrm{ESS}$ \\ 
\midrule TMO: loading on factor 2 & 110.4 & 1.014 & 467 & 115.6 \\ 
BMY: loading on factor 3 & 101.4 & 1.036 & 368 & 146.9 \\ 
Factor 1: $\mu_1$ & 95.0 & 1.012 & 515 & 104.8 \\ 
Factor 3: $\phi_3$ & 130.4 & 1.018 & 337 & 160.0 \\ 
MSFT: log residual variance & 84.3 & 1.007 & 518 & 104.2 \\ 
AMD: log residual variance & 74.0 & 1.004 & 682 & 79.2 \\ 
\bottomrule &  &  &  & 
\end{tabular}
}
\caption{Latent factor SV model ($T=4{,}000$, 49 stocks).
Selected parameter mixing diagnostics. Here $N_{\mathrm{MCMC}}=54{,}%
000$ is the total retained sample count across six chains, and ESS is pooled
bulk ESS. The ratio and median within-chain IACT use different estimators.}
\end{table}
The examples span loading, SV and residual-variance coordinates. BMY was
included because it has the worst final $\widehat R$; this is not a random
parameter sample. SV summaries below transform every retained draw before
averaging. Parentheses contain posterior standard deviations, not MCSEs.

\begin{table}[tbp]
\centering{\small 
\begin{tabular}{rrrr}
\toprule Factor & $\mu$ & $\phi$ & $\tau$ \\ 
\midrule 1 & -0.4512 (0.1122) & 0.9573 (0.0078) & 0.2744 (0.0237) \\ 
2 & -0.4171 (0.1226) & 0.9627 (0.0093) & 0.2595 (0.0336) \\ 
3 & -2.2548 (0.2249) & 0.9859 (0.0042) & 0.1811 (0.0229) \\ 
\bottomrule &  &  & 
\end{tabular}
}
\caption{Latent factor SV model ($T=4{,}000$, 49 stocks).
SV posterior means and standard deviations.}
\end{table}
Factor 3 is particularly persistent, with posterior mean $\phi_3=0.9859$.
Its lower $\mu_3$ is a statement about its identified log-volatility level;
economic importance also depends on its loadings. The posterior summaries
inherit the Monte Carlo limitations documented above.

\subsubsection{Trajectories and autocorrelation}

\begin{figure}[tbp]
\centering
\includegraphics[width=.80%
\textwidth]{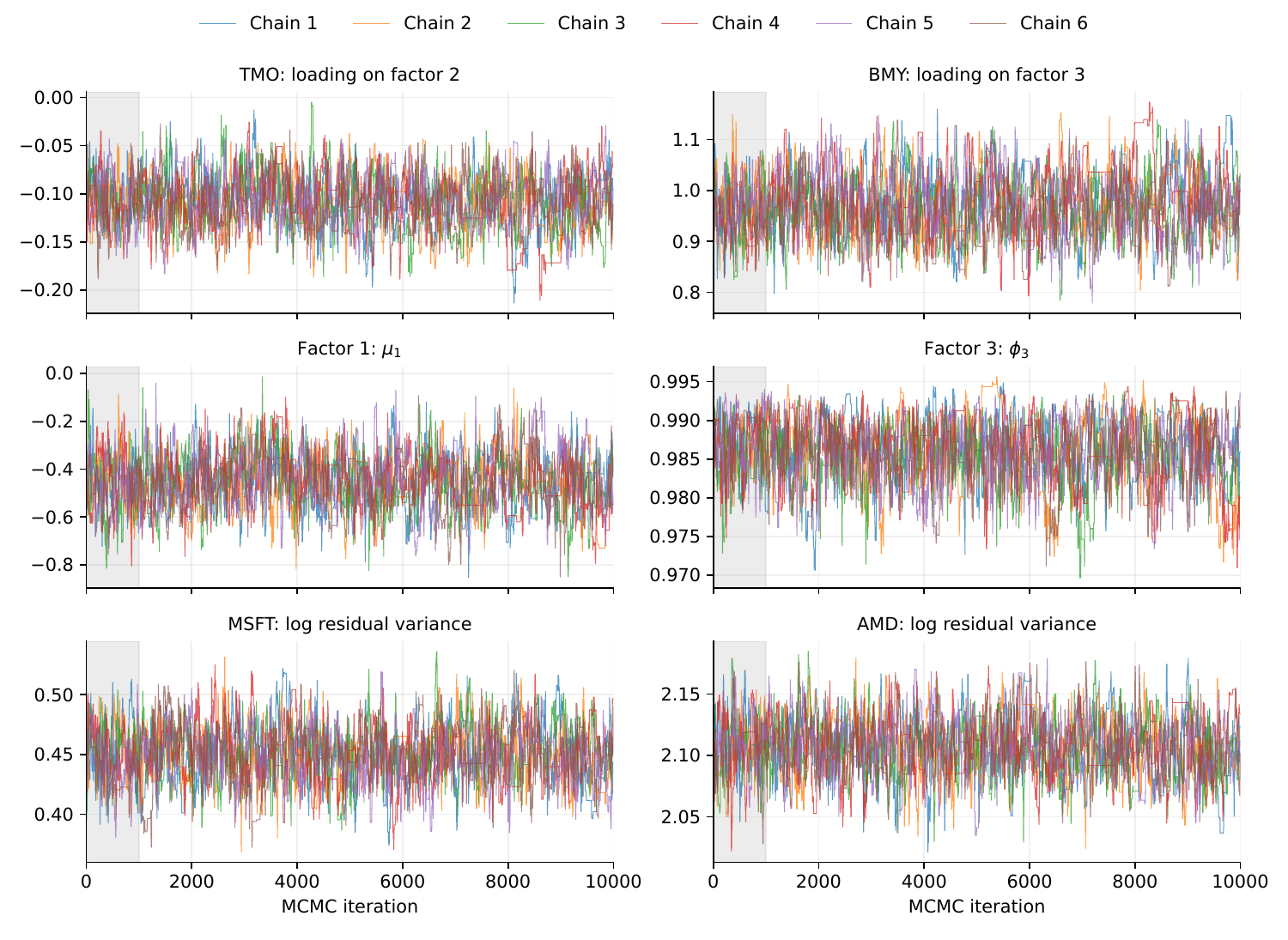}
\caption{Latent factor SV model ($T=4{,}000$, 49 stocks).
Six named parameter trajectories, with a different colour for each
independent chain. The shaded first 1,000 iterations are excluded from
summaries. Every fifth point is displayed for readability; diagnostic
calculations use every retained iteration.}
\end{figure}

The loading and persistence traces show variation both within and
between chains. Chain 4 has a long run of rejections, and some of the
loadings on the third factor mix slowly.

We calculate the autocorrelations separately for each chain, using every
post-warm-up iteration, including repeats after rejection. The IACT for
an individual parameter can differ appreciably from the median across
parameters.

\begin{figure}[tbp]
\centering
\includegraphics[width=.80%
\textwidth]{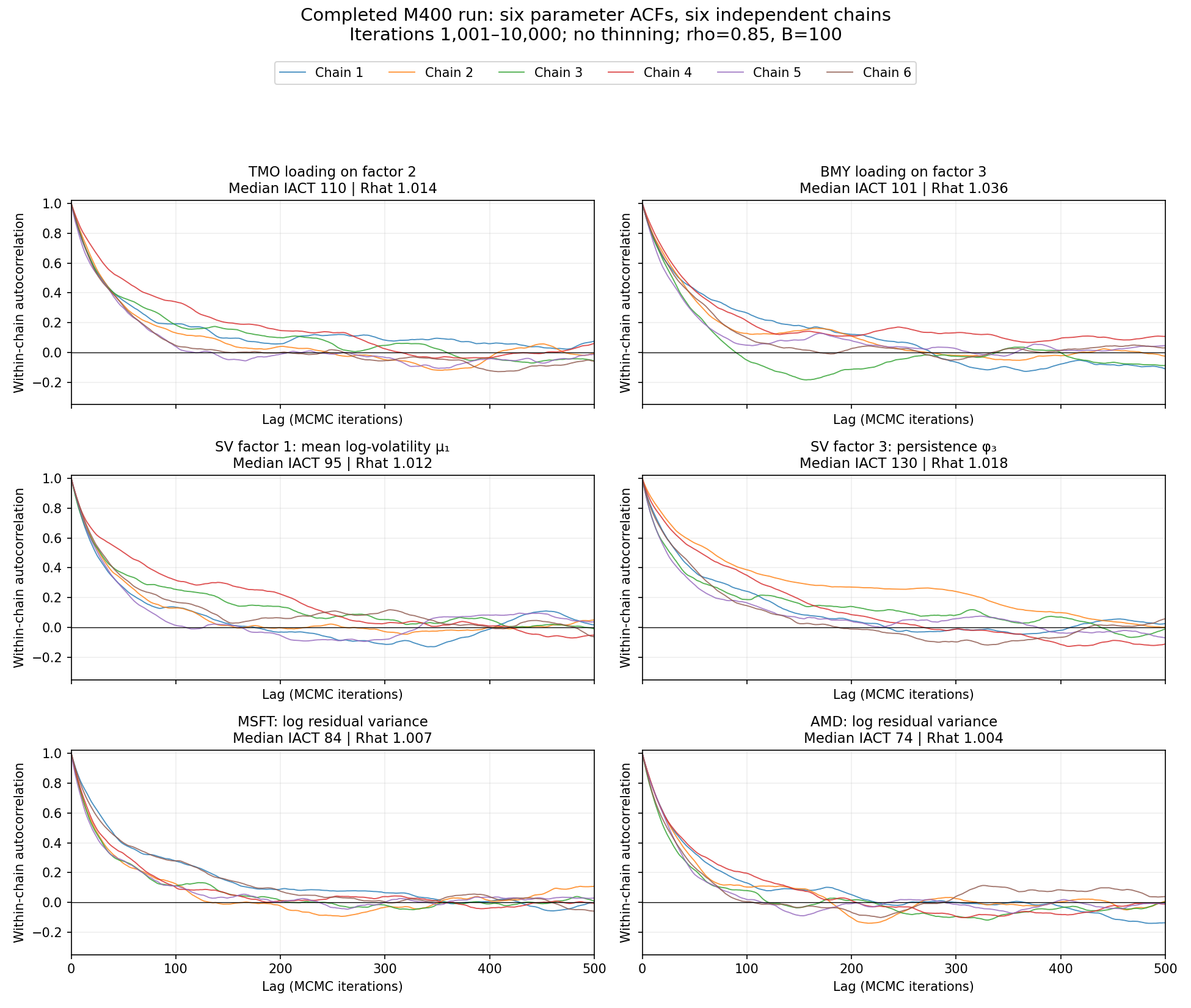}
\caption{Latent factor SV model ($T=4{,}000$, 49 stocks).
Within-chain autocorrelation functions for the six parameters in
Figure G.4.1, at lags up to 500. The original-scale transformations are used
for $\protect\mu_1$ and $\protect\phi_3$. Multiplying log residual variance
by $1/2$ to obtain log residual standard deviation would leave its ACF
unchanged.}
\end{figure}

\paragraph{Gaussian-theory comparison.}
Using $\sigma^2=13.369$, $\sigma_P^2=1.36$ and $\beta_\rho=\rho$,
the Gaussian model gives
\[
c=(1-\rho)\sigma^2+\sigma_P^2,\qquad
\Pr(A)\simeq 2\Phi\!\left(-\sqrt{c/2}\right).
\]
For the IACT bound in the main text, set
\[
s^2=\sigma_P^2+(1-\rho)^2\sigma^2,\qquad
t^2=\sigma_P^2+(1-\rho^2)\sigma^2,\qquad
M\sim\mathcal N(-c,s^2),
\]
and
\[
a_P(m)=\Phi(m/t)+e^{m+t^2/2}\Phi\{-(m+t^2)/t\},\qquad
A_P=\mathbb E[1/a_P(M)],\qquad
\mathcal B_0^P=\frac{2A_P}{1-\rho}-1.
\]
We evaluate $A_P$ by exponentially tilted Gauss--Hermite quadrature
with 256 nodes.

\begin{table}[tbp]
\centering{\small
\begin{tabular}{lrrrrr}
\toprule Calibration & $\rho$ & $\sigma^2$ & $\sigma_P^2$ &
$\Pr(A)$ (\%) & IACT bound $\mathcal B_0^P$ \\
\midrule Posterior-based & 0.85 & 13.369 & 1.36 & 19.46 & 124.2 \\
$q$-based & 0.85 & 11.222 & 1.36 & 21.74 & 110.4 \\
\bottomrule
\end{tabular}
}
\caption{Latent factor SV model ($T=4{,}000$, 49 stocks).
Gaussian-theory acceptance and IACT bounds for the main factor SV
run, using $\beta_\rho=\rho$ with the posterior-based and $q$-based variance
calibrations.}
\label{tab:sv-theory-main}
\end{table}

Observed acceptance is 19.97\%, compared with theoretical predictions of
19.46\% and 21.74\% under the posterior-based and $q$-based calibrations,
respectively. The median parameter IACT of 87.1 is below the corresponding
theoretical bounds of 124.2 and 110.4.
For comparison, Table 2 gives 134.7 at its optimized
$\sigma^2=16$, $\rho=0.854993$, $\sigma_P^2=1.281480$ setting.
These bounds hold for the Gaussian model and serve as approximations
for the factor SV chain. Particle noise prevents direct observation
of $\operatorname{Corr}(Z,Z^\prime)$.

\begin{figure}[tbp]
\centering
\includegraphics[width=.80%
\textwidth]{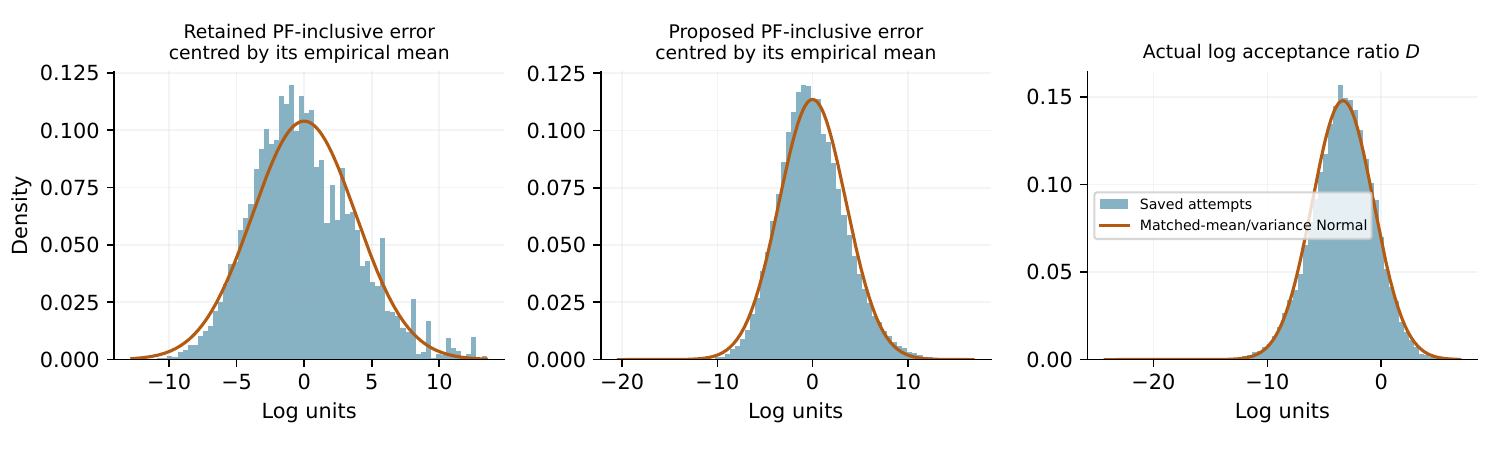}
\caption{Latent factor SV model ($T=4{,}000$, 49 stocks).
Current and proposed log errors including particle noise, and their
difference before the acceptance decision, for iterations 1,001--10,000.
Each proposal was generated conditionally on the current posterior draw.
The orange curves are Gaussian densities fitted to the empirical means
and variances.}
\end{figure}

\subsubsection{Acceptance as a function of proposal correlation}

We reused 600 occupied extended-target states, 100 sampled from each
retained chain, preserving each parameter's \emph{saved current PF likelihood%
}. At each of 14 values of $\rho $ from 0.20 to 0.95, one new parameter
proposal and one fresh $N=400$ PF estimate were generated per site: 8,400
new evaluations. Proposal innovations and PF seeds were shared across
settings to make paired comparisons. Averaging $\min (1,e^{D})$ estimates
one-step stationary acceptance provided the starting sample represents the
extended posterior. It does not require a new full chain at each $\rho $,
but cannot estimate those chains' IACTs. 
\begin{figure}[tbp]
\centering
\includegraphics[width=.80%
\textwidth]{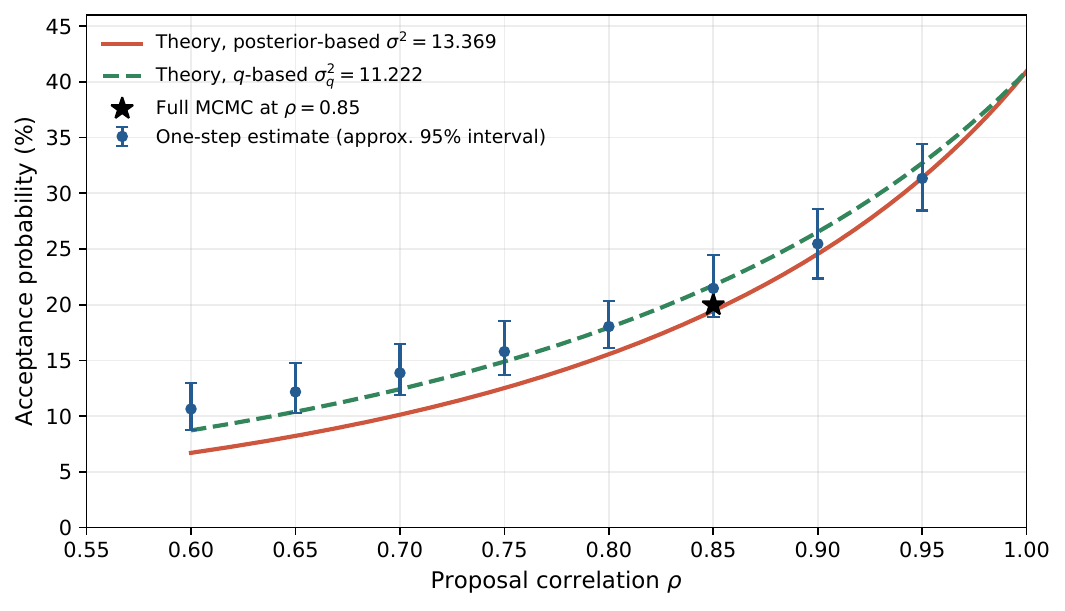}
\caption{Latent factor SV model ($T=4{,}000$, 49 stocks).
Results for $\protect\rho \geq 0.60$; the axis begins at 0.55 for
visibility. The solid curve uses the posterior-based calibration
$\protect\sigma^2=13.369$; the dashed curve uses
$\protect\sigma_q^2=11.222$. Both use $\protect\sigma_P^2=1.36$
and $\protect\beta_{\protect\rho}=\protect\rho$.
Error bars resample the six chain clusters (10,000 bootstrap draws); with
only six clusters and incomplete chain convergence, they are approximate
rather than guaranteed-coverage intervals. The curves at $\protect\rho =1$ are
a theoretical limit, not a sampled setting.}
\end{figure}
\begin{table}[tbp]
\centering{\small
\begin{tabular}{rrrrr}
\toprule $\rho$ & One-step & Approx. 95\% interval &
\multicolumn{2}{c}{Theory (\%)} \\
& (\%) & & $\sigma^2=13.369$ & $\sigma_q^2=11.222$ \\
\midrule
0.60 & 10.64 & [8.76, 13.01] & 6.71 & 8.72 \\
0.65 & 12.18 & [10.29, 14.74] & 8.23 & 10.39 \\
0.70 & 13.88 & [11.89, 16.47] & 10.13 & 12.42 \\
0.75 & 15.79 & [13.72, 18.51] & 12.52 & 14.90 \\
0.80 & 18.04 & [16.15, 20.32] & 15.56 & 17.94 \\
0.85 & 21.47 & [18.87, 24.47] & 19.46 & 21.74 \\
0.90 & 25.47 & [22.35, 28.59] & 24.55 & 26.53 \\
0.95 & 31.34 & [28.45, 34.43] & 31.39 & 32.70 \\
\bottomrule
\end{tabular}
}
\caption{Latent factor SV model ($T=4{,}000$, 49 stocks).
One-step acceptance and Gaussian-theory predictions using the
posterior-based and $q$-based variance calibrations. Both theoretical
columns use $\beta_\rho=\rho$ and $\sigma_P^2=1.36$.}
\end{table}
At $\rho =0.85$, the one-step estimate is 21.47\%, compared with 19.97\%
accepted in the full run. The Gaussian-theory predictions are 19.46\%
and 21.74\% under the posterior-based and $q$-based calibrations,
respectively. Finite
sampling, non-Gaussian tails and uncertain calibration matter, particularly
at lower $\rho $. Under stationarity and the correct reversible
construction, $\mathbb{E}[e^{D}]=1$ (and $\mathbb{E}[e^{W}]=1$ for the
noise-free analogue). Gaussianity together with this identity gives $\mathbb{%
E}[D]=-\func{Var}(D)/2$; the identity alone does not. Rare positive ratios
make empirical exponential-moment estimates unstable.

\subsubsection{Sensitivity to the sample period and dimension}

The original screen ranked 17 overlapping windows of 4,000 observations at
250-observation offsets using observed tail, volatility and drawdown
summaries. Six windows received mode and PF calibration, including the
first, middle and last windows. The earlier 1994--2010 window and the
later 2010--2026 window each
received four 10,000-step chains at $N=200$, $\rho=0.8$, $B=100$. Their
acceptances were 12.62\% and 9.80\%, respectively; maximum $\widehat R$
values were 1.135 and 1.313. For the main experiment we ran six chains
on the later window with $N=400$, $\rho=0.85$.
Improvements cannot be assigned solely to particle count because both
settings changed.

Nested reductions to 28 and 20 stocks at $T=4{,}000$ produced preliminary
PF-corrected log-discrepancy variance estimates around 6.1 and 5.8. Those
calibrations were stopped before completion and are not final comparable
estimates. A further 10-stock, $T=2{,}000$ fit ($d=43$) on the first half of
the later window produced a very poor Gaussian reference: paired-corrected
log-error variance about 415, versus PF variance about 1.50, with five of
512 points contributing about 79\% of the empirical variance. Its six short
chains accepted 7.05\% and had maximum $\widehat R=1.54$. Thus smaller $d$ and $T$ need not improve the Gaussian approximation.
The curvature at the mode alone can be misleading.

A subsequent initialisation check on this small example found that joint
state--parameter maximisation drove innovation scales towards zero and
worsened the marginal objective. Starting marginal Laplace optimisation from
an earlier candidate, after five joint-search steps, returned to the
original solution within $2.5\times 10^{-9}$ log-posterior units (maximum
scaled gradient $1.8\times 10^{-5}$). The agreement between the two fits does not
exclude other modes.

\subsubsection{Comparison with standard bootstrap filters}

At six retained posterior parameter draws, one randomly selected from each
chain after warm-up, we ran 50 independent likelihood estimates per draw
using each of two standard bootstrap filters (SBFs) with $N=1{,}000$. The
block-APF estimates below use the same six parameter draws and 50 fresh
replicates per draw, with $N=400$ and $B=100$. Each entry averages the six
within-draw sample variances of the log-likelihood estimates; the unknown
true log likelihood is constant within a draw and therefore cancels from the
variance.

\begin{table}[tbp]
\centering{\small 
\begin{tabular}{lrr}
\toprule Filter & Particles $N$ & Mean log-likelihood error variance \\ 
\midrule Block APF, $B=100$ & 400 & 1.36 \\ 
Systematic SBF & 1,000 & 28.86 \\ 
Multinomial SBF & 1,000 & 38.95 \\ 
\bottomrule &  & 
\end{tabular}
}
\caption{Latent factor SV model ($T=4{,}000$, 49 stocks).
Comparison of filters for log-likelihood estimation in the factor
SV model. The standard one-step bootstrap filters are compared with the
block APF with block size $100$.}
\label{tab:SVfact_filters}
\end{table}
Both SBFs initialise from
the stationary state law, propose from the state transition, and resample at
every subsequent observation. Systematic resampling uses one common uniform
offset per time step; multinomial resampling draws independent categorical
ancestors. All filters integrate the Gaussian observation factors
analytically and evaluate the same observation density.

Suppose the variance of the log-likelihood estimator is proportional to
$1/N$. Table~\ref{tab:SVfact_filters} then implies that, to match the variance of the
block APF with $B=100$, the bootstrap filters would require over 50
times as many particles with systematic resampling and over 70 times as
many with multinomial resampling. Computing times also depend on the
cost per particle.

\paragraph{Interpretation.}
For the 49 stocks, the observed acceptance rate and typical coordinate
IACTs agree broadly with the Gaussian predictions. The one-step experiment
estimates acceptance as $\rho$ varies at fixed $N$. It cannot determine
which settings minimise IACT. A comparison across particle counts would
also have to account for the change in the extended target. The accuracy
of the Gaussian approximation in the tails and the relative efficiency
of alternative proposals at matched computing cost remain open questions.

\endgroup


\clearpage
\begin{thebibliography}{99}

\bibitem[Devroye(1986)]{devroye1986}
Devroye, L. (1986).
\emph{Non-Uniform Random Variate Generation}.
Springer, New York.

\bibitem[Karuri et al.(2006)]{karurietal2006}
Karuri, S. W., Hudson-Curtis, B. and Monahan, J. (2006).
Importance sampling with the Huber and elliptical multivariate logistic distributions.
\emph{Joint Statistical Meetings Abstract Book}, Seattle,
\href{https://ww2.amstat.org/meetings/jsm/2006/pdfs/jsm06abstractbook.pdf\#page=432}{p.~430}.

\bibitem[Mohlin et al.(2021)]{mohlinetal2021}
Mohlin, D., Bianchi, G. and Sullivan, J. (2021).
Probabilistic regression with Huber distributions.
\emph{Proceedings of the British Machine Vision Conference}.
Also available as \emph{arXiv:2111.10296}.


\bibitem[Bally et al.(2019)]{ballyetal2019}
Bally, V., Caramellino, L. and Poly, G. (2019).
Regularization lemmas and convergence in total variation.
\emph{arXiv:1907.12328}.

\bibitem[Katsevich(2024)]{katsevich2024}
Katsevich, A. (2024).
The Laplace approximation accuracy in high dimensions: a refined analysis
and new skew adjustment.
\emph{arXiv:2306.07262}.

\bibitem[Katsevich(2025)]{katsevich2025}
Katsevich, A. (2025).
Improved dimension dependence in the Bernstein--von Mises theorem via a new
Laplace approximation bound.
\emph{Information and Inference}, \textbf{14}, iaaf020.

\bibitem[Katsevich and Katsevich(2026)]{katsevichkatsevich2026}
Katsevich, A. and Katsevich, A. (2026).
High-dimensional Laplace asymptotics up to the concentration threshold.
\emph{arXiv:2602.23151}.

\bibitem[Nourdin and Peccati(2012)]{nourdinpeccati2012}
Nourdin, I. and Peccati, G. (2012).
\emph{Normal Approximations with Malliavin Calculus: From Stein's Method to
Universality}.
Cambridge University Press.

\bibitem[Nualart and Peccati(2005)]{nualartpeccati2005}
Nualart, D. and Peccati, G. (2005).
Central limit theorems for sequences of multiple stochastic integrals.
\emph{Annals of Probability}, \textbf{33}, 177--193.

\bibitem[Peccati and Tudor(2005)]{peccatitudor2005}
Peccati, G. and Tudor, C. A. (2005).
Gaussian limits for vector-valued multiple stochastic integrals.
\emph{S\'eminaire de Probabilit\'es XXXVIII}, Lecture Notes in Mathematics
\textbf{1857}, 247--262.

\bibitem[Peccati(2007)]{peccati2007}
Peccati, G. (2007).
Gaussian approximations of multiple integrals.
\emph{Electronic Communications in Probability}, \textbf{12}, 350--364.
\href{https://doi.org/10.1214/ECP.v12-1322}{doi:10.1214/ECP.v12-1322}.

\bibitem[Lin et al.(2000)]{linetal2000}
Lin, L., Liu, K. F. and Sloan, J. (2000).
A noisy Monte Carlo algorithm.
\emph{Physical Review D}, \textbf{61}, 074505.
\href{https://doi.org/10.1103/PhysRevD.61.074505}{doi:10.1103/PhysRevD.61.074505}.

\bibitem[Beaumont(2003)]{beaumont2003}
Beaumont, M. A. (2003).
Estimation of population growth or decline in genetically monitored populations.
\emph{Genetics}, \textbf{164}, 1139--1160.
\href{https://doi.org/10.1093/genetics/164.3.1139}{doi:10.1093/genetics/164.3.1139}.

\bibitem[Andrieu and Roberts(2009)]{andrieuroberts2009}
Andrieu, C. and Roberts, G. O. (2009).
The pseudo-marginal approach for efficient Monte Carlo computations.
\emph{The Annals of Statistics}, \textbf{37}, 697--725.
\href{https://doi.org/10.1214/07-AOS574}{doi:10.1214/07-AOS574}.

\bibitem[Andrieu et al.(2010)]{andrieuetal2010}
Andrieu, C., Doucet, A. and Holenstein, R. (2010).
Particle Markov chain Monte Carlo methods.
\emph{Journal of the Royal Statistical Society: Series B}, \textbf{72}, 269--342.
\href{https://doi.org/10.1111/j.1467-9868.2009.00736.x}{doi:10.1111/j.1467-9868.2009.00736.x}.

\bibitem[Pitt et al.(2012)]{pittetal2012}
 Pitt, M. K., dos Santos Silva, R., Giordani, P. and Kohn, R. (2012).
On some properties of Markov chain Monte Carlo simulation methods based on
the particle filter.
\emph{Journal of Econometrics}, \textbf{171}, 134--151.

\bibitem[Doucet et al.(2015)]{doucetetal2015}
Doucet, A., Pitt, M. K., Deligiannidis, G. and Kohn, R. (2015).
Efficient implementation of Markov chain Monte Carlo when using an unbiased
likelihood estimator.
\emph{Biometrika}, \textbf{102}, 295--313.

\bibitem[Deligiannidis et al.(2018)]{deligiannidisetal2018}
Deligiannidis, G., Doucet, A. and Pitt, M. K. (2018).
The correlated pseudomarginal method.
\emph{Journal of the Royal Statistical Society: Series B}, \textbf{80},
839--870.

\bibitem[Deligiannidis and Lee(2018)]{deligiannidislee2018}
Deligiannidis, G. and Lee, A. (2018).
Which ergodic averages have finite asymptotic variance?
\emph{The Annals of Applied Probability}, \textbf{28}(4), 2309--2334.
\href{https://doi.org/10.1214/17-AAP1358}{doi:10.1214/17-AAP1358}.

\bibitem[Sherlock et al.(2015)]{sherlocketal2015}
Sherlock, C., Thiery, A. H., Roberts, G. O. and Rosenthal, J. S. (2015).
On the efficiency of pseudo-marginal random walk Metropolis algorithms.
\emph{The Annals of Statistics}, \textbf{43}(1), 238--275.
\href{https://doi.org/10.1214/14-AOS1278}{doi:10.1214/14-AOS1278}.

\bibitem[Schmon et al.(2021)]{schmonetal2021}
Schmon, S. M., Deligiannidis, G., Doucet, A. and Pitt, M. K. (2021).
Large-sample asymptotics of the pseudo-marginal method.
\emph{Biometrika}, \textbf{108}, 37--51.
Published online in 2020.

\bibitem[Shephard and Pitt(1997)]{shephardpitt1997}
Shephard, N. and Pitt, M. K. (1997).
Likelihood analysis of non-Gaussian measurement time series.
\emph{Biometrika}, \textbf{84}, 653--667.

\bibitem[Jacquier et al.(1994)]{jacquieretal1994}
Jacquier, E., Polson, N. G. and Rossi, P. E. (1994).
Bayesian analysis of stochastic volatility models (with discussion).
\emph{Journal of Business \& Economic Statistics}, \textbf{12}, 371--417.

\bibitem[Jacquier et al.(1995)]{jacquieretal1995}
Jacquier, E., Polson, N. G. and Rossi, P. E. (1995).
Models and prior distributions for multivariate stochastic volatility.
Unpublished manuscript, Graduate School of Business, University of Chicago.

\bibitem[Pitt and Shephard(1999a)]{pittshephard1999}
Pitt, M. K. and Shephard, N. (1999a).
Filtering via simulation: auxiliary particle filters.
\emph{Journal of the American Statistical Association}, \textbf{94}, 590--599.

\bibitem[Pitt and Shephard(1999b)]{pittshephard1999sv}
Pitt, M. K. and Shephard, N. (1999b).
Time-varying covariances: a factor stochastic volatility approach.
In J. M. Bernardo, J. O. Berger, A. P. Dawid and A. F. M. Smith (eds),
\emph{Bayesian Statistics 6}, pp. 547--570. Oxford University Press.

\bibitem[Gordon et al.(1993)]{gordonetal1993}
Gordon, N. J., Salmond, D. J. and Smith, A. F. M. (1993).
Novel approach to nonlinear/non-Gaussian Bayesian state estimation.
\emph{IEE Proceedings F}, \textbf{140}, 107--113.
\bibitem[Carpenter et al.(1999)]{carpenteretal1999}
Carpenter, J., Clifford, P. and Fearnhead, P. (1999).
An improved particle filter for non-linear problems.
\emph{IEE Proceedings: Radar, Sonar and Navigation}, \textbf{146}, 2--7.
\bibitem[Douc et al.(2005)]{doucetal2005}
Douc, R., Capp\'e, O. and Moulines, E. (2005).
Comparison of resampling schemes for particle filtering.
\emph{Proceedings of ISPA 2005}, 64--69. arXiv:cs/0507025.
\bibitem[Hesterberg(1995)]{hesterberg1995}
Hesterberg, T. (1995). Weighted average importance sampling and defensive
mixture distributions. \emph{Technometrics}, \textbf{37}, 185--194.

\bibitem[Del Moral(2004)]{delmoral2004}
Del Moral, P. (2004).
\emph{Feynman--Kac Formulae: Genealogical and Interacting Particle Systems
with Applications}. Springer, New York.

\bibitem[Pitt and Shephard(2001)]{pittshephard2001}
Pitt, M. K. and Shephard, N. (2001).
Auxiliary variable based particle filters.
In A. Doucet, N. de Freitas and N. Gordon (eds),
\emph{Sequential Monte Carlo Methods in Practice}, Chapter 13, pp.~273--293.
Springer, New York. \href{https://doi.org/10.1007/978-1-4757-3437-9_13}{doi:10.1007/978-1-4757-3437-9\_13}.
\bibitem[Cotter et al.(2013)]{cotteretal2013}
Cotter, S. L., Roberts, G. O., Stuart, A. M. and White, D. (2013).
MCMC methods for functions: modifying old algorithms to make them faster.
\emph{Statistical Science}, \textbf{28}, 424--446.

\bibitem[Nemeth et al.(2016)]{nemethetal2016}
Nemeth, C., Sherlock, C. and Fearnhead, P. (2016).
Particle Metropolis-adjusted Langevin algorithms.
\emph{Biometrika}, \textbf{103}(3), 701--717.
\href{https://doi.org/10.1093/biomet/asw020}{doi:10.1093/biomet/asw020}.
\end{thebibliography}
\end{document}